\DocumentMetadata{
pdfversion=2.0,
lang = en
}
\documentclass[acmsmall,nonacm]{acmart}
\AtBeginDocument{}

\usepackage{amsmath,amsthm,mathtools}
\usepackage{enumitem}
\usepackage{array}
\usepackage{booktabs}
\usepackage{algorithm}
\usepackage[noend]{algpseudocode}
\usepackage{aliascnt}
\usepackage[capitalise,nameinlink,noabbrev]{cleveref}

\theoremstyle{plain}
\newtheorem{theorem}{Theorem}[section]
\newaliascnt{lemma}{theorem}\newtheorem{lemma}[lemma]{Lemma}\aliascntresetthe{lemma}
\newaliascnt{corollary}{theorem}\newtheorem{corollary}[corollary]{Corollary}\aliascntresetthe{corollary}
\newaliascnt{fact}{theorem}\newtheorem{fact}[fact]{Fact}\aliascntresetthe{fact}
\theoremstyle{definition}
\newaliascnt{definition}{theorem}\newtheorem{definition}[definition]{Definition}\aliascntresetthe{definition}
\theoremstyle{remark}
\newaliascnt{remark}{theorem}\newtheorem{remark}[remark]{Remark}\aliascntresetthe{remark}
\crefname{algorithm}{Algorithm}{Algorithms}
\Crefname{algorithm}{Algorithm}{Algorithms}
\crefname{fact}{Fact}{Facts}
\makeatletter\def\theHALG@line{\thealgorithm.\arabic{ALG@line}}\makeatother

\newcommand{\eps}{\varepsilon}
\newcommand{\R}{\mathbb{R}}
\newcommand{\Z}{\mathbb{Z}}
\newcommand{\E}{\mathbb{E}}
\newcommand{\Ball}{\mathbb{B}}
\newcommand{\cost}{\mathrm{cost}}
\newcommand{\opt}{\mathrm{opt}}
\newcommand{\estopt}{\widehat{\opt}} \newcommand{\dist}{\mathrm{dist}}
\DeclareMathOperator{\polylog}{polylog}
\DeclareMathOperator{\poly}{poly}
\newcommand{\Lap}{\mathrm{Lap}}
\newcommand{\norm}[1]{\lVert #1\rVert}
\newcommand{\ins}{\mathrm{ins}}
\newcommand{\del}{\mathrm{del}}
\newcommand{\GameB}{\mathrm{Game}}
\newcommand{\STOP}{\textup{\textsc{stop}}}
\newcommand{\Anp}{\mathcal{A}_{\mathrm{np}}}
\newcommand{\Tnp}{T_{\mathrm{np}}}
\newcommand{\Lb}{L_{\mathrm{b}}}
\newcommand{\Rel}{\mathcal{R}}
\newcommand{\Win}{\mathcal{W}}
\newcommand{\Wmu}{\Win_{\mu}}
\newcommand{\Ad}{\mathsf{A}}
\newcommand{\pth}{p_\theta}
\newcommand{\qth}{q_\theta}
\newcommand{\calD}{\mathcal{D}}
\newcommand{\calC}{\mathcal{C}}
\newcommand{\calW}{\mathcal{W}}
\newcommand{\calA}{\mathcal{A}}
\newcommand{\calM}{\mathcal{M}}
\newcommand{\calE}{\mathcal{E}}
\newcommand{\calS}{\mathcal{S}}
\newcommand{\calI}{\mathcal{I}}
\newcommand{\serr}[1]{e_{#1}}
\theoremstyle{plain}
\newaliascnt{proposition}{theorem}\newtheorem{proposition}[proposition]{Proposition}\aliascntresetthe{proposition}
\newcommand{\Otilde}{\tilde{O}}
\newcommand{\EProj}{\mathcal{E}_{\mathrm{proj}}}
\newcommand{\EPart}{\mathcal{E}^{\mathrm{part}}_{\mathrm{MMR}}}
\newcommand{\ECenter}{\mathcal{E}^{\mathrm{center}}_{\mathrm{MMR}}}
\DeclareMathOperator*{\argmin}{arg\,min}
\newcommand{\cT}{\mathcal{T}}
\newcommand{\alive}[1]{I_{#1}}

\usepackage{tikz}

\begin{document}

\title{Differentially Private Fully-Dynamic $(k,z)$-Clustering with Near-Optimal Additive Error}

\author{Joel Daniel Andersson}
\orcid{0000-0003-2530-0520}
\email{joel.andersson@ist.ac.at}

\author{Bardiya Aryanfard}
\orcid{0009-0005-4121-4392}
\email{bardiya.aryanfard@ist.ac.at}

\author{Anamay Chaturvedi}
\orcid{0009-0006-2502-1221}
\email{anamay.chaturvedi@ist.ac.at}

\author{Monika Henzinger}
\orcid{0000-0002-5008-6530}
\email{monika.henzinger@ist.ac.at}

\affiliation{\institution{Institute of Science and Technology Austria (ISTA)}
  \city{Klosterneuburg}
  \country{Austria}}
\renewcommand{\shortauthors}{Andersson, Aryanfard, Chaturvedi and Henzinger}

\begin{abstract}
We design differentially private $(k,z)$-clustering algorithms on fully-dynamic streams of length at most $n$, where points from a ball of diameter 1 in $\R^d$ are inserted and deleted and a solution is released after every update.
Prior algorithms with a constant-factor approximation either handle only insertions, with additive error $\tilde{O}(k^{2.5}\sqrt d/\eps)$, or allow deletions at the price of an additive error polynomial in $k$ with a large exponent.
We give an $(\eps,\delta)$-DP algorithm with additive error $\tilde O(k\sqrt d/\eps)$ and an $\eps$-DP algorithm with additive error $\tilde O(kd/\eps)$, both of which are optimal for the batch setting up to polylogarithmic factors in $nkd/(\varepsilon \delta)$.
Given black-box access to a non-private polynomial-time $(k,z)$-clustering algorithm with approximation factor $w$, we achieve approximation factors arbitrarily close to $4w+1$ for $k$-means and $4w+4$ for $k$-median, and $2^{O(z)}w$ for general $z$.
All algorithms run in amortized expected time $\mathrm{poly}(\log n, k, d)$ per update.
Our new techniques include a reduction from fully-dynamic to deletion-only streams and a private subset-robust cover: a set of candidate centers that, once computed for a set of points, remain good for every subset of it.
\end{abstract} 


\maketitle
\hypersetup{pdftitle={{Differentially Private Fully-Dynamic (k,z)-Clustering with Near-Optimal Additive Error}}}

\section{Introduction}

Clustering is a fundamental primitive used in data analysis.
In \emph{$(k,z)$-clustering}, we are given a multiset $X$ of points in $\R^d$, an integer $k$ and an exponent $z\ge1$, and we seek a set $C$ of $k$ \emph{centers} (from all of $\R^d$) that minimizes the cost
\begin{equation}\label{eq:intro-cost}
    \cost^z_X(C)=\sum_{x\in X}\min_{c\in C}\norm{x-c}^z.
\end{equation}
We write $\opt^{k,z}_X$ for the corresponding minimum cost.
Note that this captures $k$-median for $z=1$ and $k$-means for $z=2$.
Even in the non-private setting, $(k,z)$-clustering is NP-hard to approximate within some constant factor, already for $k$-means~\cite{AwasthiCKS15,LeeSW17,CohenAddadS19}, while polynomial-time algorithms achieve constant-factor approximations for every fixed $z$~\cite{KanungoMNPSW04,GuptaT08,AhmadianNSW20}.
Throughout, $w$ denotes the best known approximation factor of such a non-private polynomial-time algorithm $\Anp$.\footnote{The polynomial-time assumption is only needed for our space and time bounds. Our privacy and accuracy guarantees also hold for superpolynomial-time algorithms with potentially smaller $w$.}

The data being clustered often describes sensitive information about human beings such as  locations or conversations with AI assistants~\cite{tamkin2024clio,liu2025urania}.
Differential Privacy (DP)~\cite{dwork2006calibrating,DworkKMMN06} provides a mathematical framework for limiting what a release of a statistic such as a clustering reveals about individual data items.
Formally, an algorithm $\calM$ is $(\eps,\delta)$-DP if for all inputs $X$ and $X'$ that differ in one data point, and every set $S$ of outputs,
\begin{equation*}
    \Pr[\calM(X)\in S]\le e^\eps\Pr[\calM(X')\in S]+\delta.
\end{equation*}
Under DP, some additive error is unavoidable.
A private clustering algorithm is therefore measured by both a (multiplicative) approximation factor $A$ \emph{and} an additive error $B$: its centers $C$ should satisfy
\begin{equation}\label{eq:intro-approx}
    \cost^z_X(C)\le A\cdot\opt^{k,z}_X+B.
\end{equation}
To make $B$ meaningful, we assume points lie in $U$, a unit-diameter ball in $\R^d$ centered at the origin.

In the \emph{batch} setting, where the dataset $X$ is given up front, there are two kinds of guarantees.
For $k$-means, there exist $(\eps,\delta)$-DP algorithms achieving errors\footnote{Throughout, $\Otilde$ suppresses polylogarithmic factors, and $O_c$ indicates that the hidden constant may depend on $c$.}
\begin{equation*}
    A=O(1),\ B=\Otilde(k\sqrt d/\eps)~\text{\cite{NguyenCX21}}\qquad\text{or}\qquad A=w(1+\alpha),\ B=\Otilde((k\sqrt d+k^{O_\alpha(1)})/\eps)~\text{\cite{GhaziKM20}},
\end{equation*}
where the latter holds for small $\alpha > 0$.
For constant $A$, and $d=\Omega(\log k)$, the additive error cannot be much smaller: every $(\eps,\delta)$-DP algorithm with $\eps\le1$ and $\delta=O(1/(nk))$ has $B=\tilde\Omega(k\sqrt d)$~\cite{PeterTU24}, and every $\eps$-DP algorithm with $\eps\le1$ has $B=\Omega(kd/\eps)$~\cite{NguyenCX21}.

\paragraph{Clustering under continual observation.}
Datasets may however change over time.
Users join and leave a service, and their data may have to be deleted either due to erasure requests or data retention policies.
We model this by a \emph{fully-dynamic} stream of $n$ updates, each of which inserts a point of $U$ or deletes a present one.
We write $X_t$ for the multiset of points present after step $t$.
Under \emph{continual observation} (CO)~\cite{DworkNPR10,ChanSS11}, the algorithm releases centers $C_t$ after every step $t$, and we ask for \eqref{eq:intro-approx} to hold at every step:
\begin{equation}\label{eq:intro-continual}
    \cost^z_{X_t}(C_t)\le A\cdot\opt^{k,z}_{X_t}+B\qquad\text{for all }t\in[n].
\end{equation}
Privacy now concerns the whole sequence of releases, and we write DP-CO for differential privacy under continual observation.
The DP inequality must hold for the sequence $(C_1,\dots,C_n)$ on any two streams that differ in one \emph{item}, that is, in the insertion of one point together with its deletion, if there is one.
\emph{Item-level} privacy thus protects the entire presence of a point in the stream, as we assume that the insertion of another point at the same location defines a new item.\footnote{\citet{TourHS24} use the same relation in their formal definition, and call it event-level privacy.}

Continual observation is more demanding than the batch setting as every release comes with the risk of revealing more information about points in the dataset.
A naive approach of solving continual observation problems by using a standard DP algorithm for the \emph{batch} (static) setting at each time-step, and then accounting for the privacy loss of multiple batch algorithm calls via composition laws, leads to additive error that scales polynomially with the length of the stream. 
Achieving less error requires new techniques specialized for the continual observation setting.
Such techniques can be designed either for datasets that only grow with time (insertion-only streams), or those whose size may fluctuate (fully-dynamic streams).
The latter case presents additional challenges.

\paragraph{Prior work.}
The continual setting has received less study.
\citet{TourHS24} give an algorithm for streams with insertions and deletions, as an application of a unified approach to private clustering.
For $k$-means and constant $\alpha\in (0, 1/4)$, it achieves $A=w(1+\alpha)$ with $B=\tilde{O}(k^{O_\alpha(1)}\sqrt d)$, and for general $(k,z)$ it achieves $A=w(2^z+\alpha)$, but only with probability $2/3$ at a single step, as their boosting of the success probability applies only to $k$-means.
There is no analysis of its time nor space in~\cite{TourHS24}, but as it maintains private sums over an $O(1/n)$-net in $O(\log k)$ dimensions, it is credited with time and space $n^{O(\log k)}$ in~\cite{CDGK26}.
For insertion-only streams, \citet{EMZ23} give an algorithm for $k$-means in sublinear space with $A=O(1)$ and $B=\Otilde(k^{2.5}d^{3.51})$.
\citet{CDGK26} give an efficient algorithm whose output is moreover consistent (see discussion in \Cref{sec:related}), with $A=O(1)$ and $B=\Otilde(k^{2.5}\sqrt d)$.
In particular, no continual algorithm with a constant multiplicative approximation achieves the batch additive error $\tilde O(k\sqrt d/\eps)$, even for insertion-only streams.
With deletions, no private algorithm running in time polynomial in $n$, $k$ and $d$ is known with additive error polylogarithmic in $n$.
\Cref{tab:intro} summarizes prior work and our results.
This leads to the question we study:
\begin{quote}
    \emph{Is there an efficient algorithm for private $(k,z)$-clustering on fully-dynamic streams under continual observation, with a constant multiplicative approximation and the additive error of the batch setting?}
\end{quote}

\subsection{Our contributions}\label{sec:contribs}

We answer this question affirmatively up to polylogarithmic factors. Combined with the lower bound for the batch setting it follows that our algorithm gets optimal additive error (up to polylogarithmic factors) for any mechanism with constant multiplicative error. More formally, we show the following result:

\begin{theorem}[Informal version of \cref{thm:fully-dynamic-clustering-main}]\label{thm:main}
There is an $(\eps,\delta)$-DP algorithm for $(k,z)$-clustering on fully-dynamic streams of length at most $n$, which, for every oblivious stream, with high probability, releases at every step $t$ a set $C_t$ of $k$ centers with
\begin{equation*}
    \cost^z_{X_t}(C_t)\le A\cdot\opt^{k,z}_{X_t}+\Otilde\Bigl(\frac{k\sqrt{d\log(1/\delta)}}{\eps}\Bigr),
    \quad\text{where}\quad
    A=
    \begin{cases}
        (1+\alpha)(4w+1) & \text{for $k$-means,}\\
        (1+\alpha)2^{3z-1}(1+w) & \text{in general.}
    \end{cases}
\end{equation*}
For $\delta=0$, the additive error is $\Otilde(kd/\eps)$.
The algorithm takes amortized expected time $\mathrm{poly}(k,d,\log n)$ per update, where the degree depends on $z$ and $\alpha$.
Here $\Otilde$ hides factors polylogarithmic in $nkd$, and factors depending only on $w$, $z$ and $\alpha$.
\end{theorem}

\begin{table}[tbp]
\caption{Private $(k,z)$-clustering under continual observation in the ball of diameter $1$ in $\R^d$, under $(\eps,\delta)$-DP with $\eps$ constant; $z=2$ is $k$-means.
The upper bounds hold with high probability at every step, except the one marked $^\dagger$, which holds only with probability $2/3$ at a single step.
Additive errors, time and space hide factors polylogarithmic in $nkd/\delta$ and factors depending on $w$, $z$ and $\alpha$.
Here $m\le n$ is the number of live points.
}\label{tab:intro}
\centering\small
\renewcommand{\arraystretch}{1.3}
\begin{tabular}{@{}lllllll@{}}
\toprule
Reference & Streams & $z$ & Multiplicative & Additive & Time per update & Space\\
\midrule
DHS24~\cite{TourHS24} & fully-dyn. & $2$ & $w(1+\alpha)$ & $k^{O_\alpha(1)}\sqrt d$ & $n^{O(\log k)}$ & $n^{O(\log k)}$\\
& & any & $w(2^z+\alpha)$\textsuperscript{$\dagger$} & $k^{O_\alpha(1)}\sqrt d$ & $n^{O(\log k)}$ & $n^{O(\log k)}$\\
EMZ26~\cite{EMZ23} & insert-only & $2$ & $O(1)$ & $k^{2.5}d^{3.51}$ & $\mathrm{poly}(k,d)$ & $k^{1.5}d^{4.51}$\\
CDGK+26~\cite{CDGK26} & insert-only & any & $O(1)$ & $k^{2.5}\sqrt d$ & $\mathrm{poly}(k,d)$ & $\mathrm{poly}(k,d)$\\
\textbf{This work} & fully-dyn. & $2$ & $(4w + 1)(1+\alpha)$ & $k\sqrt d$ & $\mathrm{poly}(k,d)$ & $m\cdot\mathrm{poly}(k,d)$\\
& & any & $2^{3z-1}(1+w)(1+\alpha)$ & $k\sqrt d$ & $\mathrm{poly}(k,d)$ & $m\cdot\mathrm{poly}(k,d)$\\
\midrule
PTU24~\cite{PeterTU24} & batch & any & any constant & $\tilde\Omega(k\sqrt d)$ & --- & ---\\
\bottomrule
\end{tabular}
\end{table}

Privacy holds with respect to item-level neighboring, also against adaptive adversaries that choose the next update based on past outputs, as in~\cite{CDGK26}.
Accuracy holds for oblivious streams, at all $n$ steps simultaneously; the accuracy guarantees of prior work are likewise for streams fixed in advance~\cite{TourHS24,EMZ23,CDGK26}.

\subsection{Technical overview}\label{sec:technical}
At a high level, most private $(k,z)$ clustering algorithms proceed in two steps: (1) construct a DP \emph{bicriteria} $(k,z)$ clustering solution for $X$ (explained below), and (2) use the bicriteria solution and DP counts of the number of data points of $X$ served by each bicriteria center to privately construct a proxy data set $\hat{X}$.
By the post-processing property of DP, $\hat{X}$ may be input to any non-private standard clustering algorithm $\Anp$, and $C\leftarrow \Anp (\hat{X})$ is the final DP $(k,z)$-clustering solution.

A bicriteria solution $R$ is a set $\{v_1,\dots,v_N\} \subset U$ that solves the $(k,z)$-clustering problem after relaxing two criteria: it allows some slack in the clustering objective i.e. $\cost_X^z (R) \leq \omega\cdot\opt^{k,z}_{X}+\psi$ for a constant $\omega > 1$ and an additive loss term $\psi > 0$, and it permits the allocation of some $N = \Otilde(k)$ centers, i.e. more than $k$.
Define $n_\ell$ to be the count of the points $x\in X$ for which $v_\ell \in R$ is the closest center, and let $\hat{n}_\ell$ be a DP estimate for $n_\ell$.
Then $\hat{X}$ is constructed as the multi-set which contains each $v_\ell \in R$ with multiplicity $\hat{n}_\ell$.

If for all $v_\ell\in R$, $|n_\ell - \hat{n}_\ell| \leq e$ for some error term $e>0$, then for $C \leftarrow \Anp (\hat{X})$ one can show
\begin{equation*}
    \cost^z_{X}(C)=O_z\bigl(w\,(\omega\cdot\opt^{k,z}_{X}+\psi+Ne)\bigr).
\end{equation*}
This approach works well in the static \emph{batch} setting of DP, but requires modification in the  CO setting.
Now instead of a static dataset $X$ we see a stream of datasets $(X_t)_{t\geq1}$, where the $t$-th dataset $X_t$ is constructed from the first $t$ updates (insertions and deletions) made to the clustering algorithm.
We must replace a static computation of $R$ with a stream of bicriteria solutions $(R_t)_{t\geq1}$, and static counts $\hat{n}_\ell$ with streams of counts $(\hat{n}_{\ell,t})_{t\geq0}$ for $v_\ell \in R_t$, all constructed in a DP-CO manner. 
If we can achieve this with good error guarantees, then we can construct a stream of proxy data sets $(\hat{X}_t)_{t\geq1}$ in the CO setting which can be used to generate the final output stream $(C_t)_{t\geq1}$ where $C_t \leftarrow \Anp (\hat{X}_t)$.

\cite{TourHS24} constructs $(k,z)$-clustering solutions directly in DP-CO by maintaining a large number of \emph{private continual counters}.
Private continual counters maintain an estimate of a running sum of sensitive values.
If for two neighboring data streams these values differ in at most one time-step by a constant magnitude then the sum can be released in the DP-CO setting with error scaling only polylogarithmically in the stream length.
The approach of \cite{TourHS24} is to apply a modification of the non-private Mettu-Plaxton algorithm~\cite{MettuP00} with a sufficiently rich family of continual counters to construct a $(k,z)$-clustering solution under CO.
\cite{TourHS24} consider a large family of overlapping balls that cover the data domain, and maintain one counter for each ball that estimates the \emph{value} of that ball under CO.
This value is a measure of how useful the ball is in constructing a $(k,z)$-clustering, and is used by the Mettu-Plaxton algorithm.
By the post-processing property of DP, these counts can be used arbitrarily and so the entire pipeline is DP-CO.

The drawbacks of this approach are that (1) to ensure that the continual counters retain enough information to implement the Mettu-Plaxton algorithm, the family of balls they use can have a large intersection, with a single data point simultaneously affecting the value of $2^{O(d)}$-many balls; and (2) the counters for some $(1/\alpha)^{O(d)}$-many balls (for some user-defined $\alpha<1$) are combined to compute certain clustering statistics.
These issues can be mitigated by prefacing an application of this algorithm with dimension reduction~\cite{MakarychevMR19} to replace $d$ with $O(\log k)$, but the error still scales as $k^{O (1)}\sqrt{d} \polylog n$.

\cite{CDGK26} avoid this issue by only initializing a small number of private continual counters, chosen adaptively based on the data set in a manner inspired by the non-private \emph{Meyerson sketch}~\cite{meyerson2001online}.
Starting with a fixed public center as the first bicriteria, they process the data stream and subsample points with probability that scales with how far they lie from the current bicriteria.
When a private continual counter tracking the number of subsampled points exceeds a threshold, they compute some additional $O(k\log n)$ candidate centers with a repeated application of the DP $1$-cluster algorithm of \cite{GhaziKM20}, and append them to the previous bicriteria solution for a new solution.
The key point here is that with an analysis similar to the Meyerson sketch, they can show that the bicriteria needs to be augmented only some $k \log n$ many times over a stream of length $n$, for a maximum bicriteria size of $O(k^2 \log^2 n)$.
For each bicriteria center they maintain a count of the points served, with a subtlety that the points served by a center at time-step $t$ are not the points for which it is the closest center at time-step $t$, but rather the points for which it was the closest center when that point was input to the mechanism.
This approach improves upon the additive error of \cite{TourHS24}, but works only in the insertion-only setting, and incurs additive error $\Otilde(k^{5/2} \sqrt{d}/\eps)$, as beyond the construction of the cover of size $\Otilde(k^2)$, the privacy budget $\eps$ must be split between some $\Otilde(k)$-many bicriteria constructions.\footnote{Epasto et al.~\cite{EMZ23} also construct a small bicriteria
solution for $k$-means under DP-CO on insertion-only streams.
Their focus is on achieving sublinear space, and their additive
error has a substantially worse dependence on the dimension $d$.
We therefore omit their techniques from this overview.}

Our goal is to construct a DP-CO $(k,z)$-clustering algorithm in the fully-dynamic setting with near-optimal additive error.
In the works described above, the additive error mainly scales with the number of counters influenced by any one data point in \cite{TourHS24}, and with the size of the bicriteria solution in \cite{CDGK26}.
To get better additive error, we look for an even smaller bicriteria solution than that of \cite{CDGK26}, with the goal of only maintaining continual counters for each bicriteria center.

In the static \emph{batch} setting, \cite{NguyenCX21} construct a $k$-means bicriteria solution of size $\Otilde(k)$.
They construct their solution by solving a sequence of maximum coverage problems using families of balls at a sequence of geometrically scaling radii.
They show that greedily picking balls maximizing the number of points covered, and then deleting those points before successive picks, allows one to achieve a bicriteria solution of size $k \log n$ and $O(1)$ multiplicative approximation with $O(k d \polylog n)$ additive error.
To avoid the poor dependence of the additive error on the dimension, they preface this method with dimension reduction, setting $d = O(\log n)$, and incur only a $k\sqrt{d}$ dependence when undoing the dimension reduction to compute $k$-means privately in the original space.
As both the bicriteria size and the additive error of the bicriteria clustering cost are $O(k \polylog n)$, following the outline above they achieve near-optimal additive error of $O(k \sqrt{d}\polylog n)$.

\paragraph{Binary-tree decomposition of the input stream.}
We can adapt the approach of \cite{NguyenCX21} to achieve DP $(k,z)$-clustering for insertion-only streams to the CO setting by using a \emph{binary tree} based construction.
We construct a binary tree with leaves equal to the individual time-steps, and dyadic nodes corresponding to contiguous sequences of length $2^\ell$ for $\ell \in \{0,\dots, \log n\}$. 
For each node $(\ell,j)$ corresponding to the dyadic interval $[j\cdot 2^{\ell} + 1,(j+1)\cdot 2^{\ell}]$, we can apply the bicriteria construction of \cite{NguyenCX21} to construct an interim solution $R(\ell,j)$, and we compute one-time private counts $\hat{n}(\ell,j,v)$ which estimate the number of data points served by each $v \in R(\ell,j)$; we can hence construct a proxy dataset $\hat{X}(\ell,j)$ as described above. 
Then, we construct a proxy data set $\hat{X}_t$ at time step $t$ by taking the union of all the proxy data sets computed at the nodes corresponding to the canonical dyadic decomposition of $t$.\footnote{The canonical dyadic decomposition of \([1,t]\) is its unique partition into maximal dyadic intervals \([j2^\ell+1,(j+1)2^\ell]\), for nonnegative integers $(j,\ell)$, for instance $\{1,\dots,7\} = \{1,\dots,4\} \cup \{5,6\} \cup \{7\}$. It contains at most \(\lfloor\log_2 t\rfloor+1\) intervals.}
This construction would achieve an $O(1)$ multiplicative approximation with $O(k\sqrt{d}\polylog n)$ additive error, thereby improving on the error guarantee of \cite{CDGK26}, but it cannot handle \emph{deletions}.

\paragraph{Subset-robust covers.}
The key challenge with handling deletions in this binary tree framework is that as points are deleted, we must revisit nodes and compute the proxy data sets $\hat{X}(\ell,j)$ again, which depend upon the bicriteria $R(\ell,j)$ and the counts $\hat{n}(\ell,j,v)$ for $v\in R(\ell,j)$.
We may potentially need to do this \emph{polynomially} many times in the course of the stream, which results in additive error scaling with $\poly(n)$.

Our first step towards resolving this challenge is constructing \emph{subset-robust covers}.
Let $P$ be the data set corresponding to the contiguous stream of some node in the binary tree.
Given a \emph{guess} $G$ for the optimum clustering cost $\opt_P^{k,z}$, we say $R$ is a $(\omega,\eta,\Gamma,V_{\max})$-subset-robust cover for $P$, if $|R| \leq V_{\max}$, and if for any subset $X \subseteq P$, it has the promise that
\[ \cost^z_{X} (R) \leq \omega\, \opt_X^{k,z} + \eta\, G + \Gamma.  \]

The important feature of this guarantee is that although $R$ is constructed on $P$, its cost on any subset $X\subseteq P$ is bounded in terms of the optimum of $X$, with an additional error of $\eta G + \Gamma$.
To see why this guarantee is useful, suppose that we use a family of private continual counters to track an estimate $\estopt_t$ of the clustering cost $\opt_{X_t}^{k,z}$ (we explain how to do this below). 
Start with a cover for $P = X_{t_1}$ and an upper bound $G$ on $\opt_P^{k,z}$.
As points are deleted from $P$ leaving sub-multisets $X_t$ for $t\geq t_1$, as long as $G \leq 2 \estopt_t$, the term $\eta G$ can be absorbed into the multiplicative approximation factor, giving an approximation factor of $\omega+O(\eta)$.
If at some point $G > 2 \estopt_t$ and $G>1$, we replace $G$ by $G/2$ and build a new cover on $X_t$.
The new guess is an upper bound on the optimum of $X_t$ and remains so under subsequent deletions.
Starting with $G=n$, a public upper bound on $\opt_P^{k,z}$ for $|P|\le n$, we need only $O(\log n)$ cover computations. 
Once $G\leq 1$, the term $\eta G$ is absorbed into the additive error and no more rebuilds are made.

We recall from our discussion above that the size of our cover that we use in this approach directly impacts the additive error of our final solution, and it is not clear why a \emph{small} subset robust cover should exist, even following the approach of \cite{NguyenCX21}.
In \Cref{sec:cover}, we show how to modify their approach and show the following:
\begin{theorem}[Informal version of \cref{thm:subset-robust-cover}]
There exists an $\eps$-DP algorithm that constructs an $(\omega,\eta,\Gamma,V_{\max})$-subset-robust cover with high probability, where
\[
    V_{\max}=O(k\log n),\qquad \Gamma=\Otilde(kd/\eps).
\]
\end{theorem}

\paragraph{Counting over groups.}
The subset-robust covers by themselves do not resolve the challenge of $(k,z)$-clustering under deletions.
We still need to track an estimate $\estopt_t$ of $\opt^{k,z}_{X_t}$ to trigger rebuilds when the guess $G$ fails to be a good approximate proxy for $\opt^{k,z}_{X_t}$, as well as to construct the proxy data sets $\hat{X}_t$ to pass as input to $\Anp$.
For the current cover $R=\{v_1,\dots,v_N\}$, let the \emph{group} $E_\ell$ denote the multiset of points of $X_t$ for which $v_\ell$ is the closest center in $R$, so that $n_\ell=|E_\ell|$, and let $\Win_\ell = \sum_{x\in E_\ell} \|x-v_\ell\|^z$ denote their contribution to the clustering cost, such that $\cost^z_{X_t}(R) = \sum_\ell \Win_\ell$.
Assume that we could produce estimates $\hat{\Win}_\ell, \hat{n}_\ell$ within additive error $e$, and let $\hat{X}_t$ be the proxy data set containing every $v_\ell$ with multiplicity $\hat{n}_\ell$.
With $C_t \gets \Anp(\hat{X}_t)$, we show that
\begin{equation*}
    \estopt_t=2^{z-1}\Bigl(\cost_{\hat{X}_t}^z(C_t)+\sum_{\ell} \hat\Win_\ell\Bigr)+2^zNe
\end{equation*}
serves as a good estimate of $\opt_{X_t}^{k,z}$, in the sense that
\begin{equation*}
    \opt^{k,z}_{X_t}\le\estopt_t=O_z\bigl(w\,(\opt^{k,z}_{X_t}+\cost^z_{X_t}(R)+Ne)\bigr).
\end{equation*}
Note that $\cost_{\hat{X}_t}^z(C_t)$ can be computed without any privacy loss as it is just a postprocessing step.

Recall that we trigger a rebuild when $G>2\estopt_t$.
Since $\estopt_t \geq \opt_{X_t}^{k,z}$, it follows that when a rebuild is triggered, $\opt_{X_t}^{k,z}\leq\estopt_t<G/2$, so the new guess $G/2$ remains an upper bound on the optimum.
When $G\leq 2\estopt_t$, combining the upper bound on $\estopt_t$ with the subset-robustness guarantee allows us to absorb $\eta G$ into the multiplicative approximation factor and additive error, for sufficiently small $\eta$.
The problem of rebuilding thus reduces to maintaining the estimates $\hat{\Win}_\ell,\hat{n}_\ell$ over time.

After a cover $R$ is output, we start two private continual counters per center $v_\ell\in R$, to maintain $\hat{\Win}_\ell$ and $\hat{n}_\ell$.
Their first input is $(\Win_\ell;n_\ell)$, the cost and size of the group $E_\ell$ at that time, and when a point $x\in E_\ell$ is later deleted, they receive the input $(-\|x-v_\ell\|^z;-1)$, while all other counters receive $(0;0)$.
Once a rebuild is triggered by $\estopt_t$, we stop these counters and repeat with the new cover.
Neighboring streams differ in a single point $x^*$, present in the initial multiset of only one of them, together with its deletion, if any.
If both runs output the same cover, then $x^*$ lies in a single group, and the inputs of the counters differ only in the first input of the counters of that group and at the deletion of $x^*$, each time by at most $1$ per coordinate, as $U$ has diameter $1$.

Our use of continual counters is however non-standard: which counter a point $x$ feeds, and the value $\|x-v_\ell\|^z$ that it feeds, are both functions of the privately output centers $(v_\ell)_\ell$.
This is however not a problem.
On neighboring streams, given the same output centers, every point that is identical in the two streams feeds the same counters the same values, so the counters only need to hide the inputs of the point in which the streams differ, while its effect on the centers is paid for by the privacy of the cover algorithm.\footnote{Formally, this relies on the composition results of \citet{HSV24} for continual mechanisms; see \Cref{sec:composition}.}
The upshot becomes that, if we can enforce that any point $x$ is assigned to at most $q$ centers over its lifetime, then it changes the inputs of the counters in at most $2q$ time steps, and the desired sums can be maintained with error at most $e=\tilde{O}(q/\eps)$.
We call this assignment of points to centers a \emph{$q$-stable grouping}.

We define a \emph{stable continual bicriteria clustering} with parameters $(N,q,\Omega,\psi)$ as follows (see \Cref{def:sobs} for the formal definition).
The clustering partitions the live points into at most $N$ groups, each with a fixed center throughout its lifetime, such that each item joins at most $q$ groups over its lifetime.
Further, at every time step $t$, the total cost of assigning points to the centers of their respective groups is at most $\Omega\cdot\opt_{X_t}^{k,z}+\psi$.
In \Cref{sec:core} we show the following result:
\begin{lemma}[Informal version of \cref{cor:queries}]
Given a $q$-stable grouping, under $(\eps,\delta)$-DP we can maintain sums of vectors of dimension $D$ of bounded $\ell_2$-norm with simultaneous error at most
\[
    e_D=
    \begin{cases}
        \Otilde(\sqrt{qD\log(1/\delta)}/\eps), & \delta>0,\\
        \Otilde(qD/\eps), & \delta=0.
    \end{cases}
\]
In particular, counts and within-group costs can be maintained with error $e_1$.
\end{lemma}

In the case of our deletion-only instance above, every live point $x$ is assigned to its closest center $v_\ell \in R$ when a new cover is output, and this happens $O(\log n)$ times, so $q=O(\log n)$.
With $e=\tilde{O}(q/\eps)$, the cover property for $X_t\subseteq P$ and the rebuilding rule, which keeps $G\le2\,\estopt_t$ as explained above, give
\[
    \cost^z_{X_t}(R)\le\omega\,\opt^{k,z}_{X_t}+\eta G+\Gamma\le(\omega+O(\eta))\,\opt^{k,z}_{X_t}+O(\Gamma+Ne)
\]
for the latest output cover $R$.
In \Cref{sec:deletion-only}, we show the following result:
\begin{theorem}[Informal version of \cref{thm:deletion-only}]
Given a private algorithm for constructing $(\omega,\eta,\Gamma,V_{\max})$-subset-robust covers, for sufficiently small $\eta$ we can construct a private deletion-only stable bicriteria clustering with parameters
\[
    N=V_{\max},\quad q=O(\log n),
    \quad \Omega=\omega+O(\eta),\quad
    \psi=O(\Gamma+\eta Ne_1+1).
\]
The algorithm makes $O(\log n)$ calls to the subset-robust cover algorithm and maintains private counts and costs over its groups.
\end{theorem}

\paragraph{Fully-dynamic bicriteria solutions.}
We return to the binary tree decomposition.
We now know how to maintain a bicriteria solution $R(\ell, j)$ for each canonical node $(\ell, j)$ under deletions.
Hence, to form our bicriteria $R_t$ at time $t$, we simply take the union over the $R(\ell, j)$ of the $O(\log n)$ nodes in the dyadic decomposition of $t$.
These nodes partition the live points by insertion time, so $\cost^z_{X_t}(R_t)$ is at most the sum over the nodes of the cost of their points to their own bicriteria solution $R(\ell,j)$, and the optima of the parts sum to at most $\opt^{k,z}_{X_t}$.
The multiplicative factor is thus preserved, and the additive errors add up over $O(\log n)$ nodes, yielding an $O(1)$ multiplicative approximation with additive error $\tilde{O}(\Gamma)$.

This leaves one last subtlety: how do we create proxy data sets from $R_t$?
We could again assign a counter to each center in $R_t$, and the naive solution would be to assign each $x\in X_t$ always to its closest center in $R_t$.
However, unlike before, we now have no promise of stability: at each step, new centers are added (and some may be removed), so points can potentially change closest center every step.
Therefore $q=\Theta(n)$ under this assignment, and the error $e$ becomes polynomial in $n$.
Fortunately, the dyadic decomposition helps.
At each step $t$, we can assign each live item $x_i$, added at step $i$, to its closest center in $R(\ell, j)$, where $(\ell, j)$ is the node of the dyadic decomposition of $t$ that contains $i$.
This is the assignment whose cost we summed above, so serving points by these centers still costs at most $O(1) \opt_{X_t}^{k,z} + \tilde{O}(\Gamma)$, and we get a good stability bound.
Each point is included in at most $O(\log n)$ node instances, each of which re-computes centers at most $O(\log n)$ times, hence $q = O(\log^2 n)$ and $e = \tilde{O}(1/\eps)$.
The guarantee for proxy data sets $\hat{X}_t$ above then holds with the cost of this assignment in place of that of the bicriteria solution, giving
    \[ \cost^z_{X_t}(C_t) = O_z\bigl(w\,(\opt_{X_t}^{k,z} + \tilde{O}(\Gamma) + Ne)\bigr).  \]

In \Cref{sec:fd-bicriteria}, we show how to achieve the following guarantee:
\begin{theorem}[Informal version of \cref{thm:fd}]
Given an $\eps/O(\log n)$-DP deletion-only stable bicriteria clustering with parameters $(N,q,\Omega,\psi)$, we can construct an $\eps$-DP fully-dynamic stable bicriteria clustering with parameters
\[
    (O(N\log n),O(q\log n),\Omega,O(\psi\log n)).
\]
\end{theorem}

\paragraph{Dimension reduction.}
Two issues remain: (1) the subset-robust cover takes time exponential in $d$, and (2) $\Gamma$ scales like $\tilde{O}(kd/\eps)$, whereas for $\delta>0$ we would like the error to scale with $\sqrt{d}$.
Like prior work on private clustering~\cite{NguyenCX21,GhaziKM20,TourHS24}, we use dimension reduction.
For a small constant $\alpha>0$, a Gaussian matrix $\Phi$ maps the points of the stream $X$ to $\R^{d'}$, with $d'=O_{z,\alpha}(\log k)$, and after rescaling and clipping we obtain a map $\varphi$ from $U$ to the ball $U'$ of unit diameter in $\R^{d'}$.
\citet{MakarychevMR19} show that for a fixed multiset $X$, with constant probability over $\Phi$, every partition of $X$ into at most $k$ multisets $E_1, \dots, E_k$ satisfies
\begin{equation}\label{eq:goodprojection-intro}
    \sum_{i=1}^k\opt^{1,z}_{\Phi E_i}\in(1\pm\alpha)\sum_{i=1}^k\opt^{1,z}_{E_i}.
\end{equation}
That is, the cost of every partition into at most $k$ parts, each served by its optimal center, is preserved, even if the partition is computed from the projection itself.

The idea, then, is to run our previous $(k,z)$-clustering pipeline on the projected stream of points $\varphi(X)$.
The problem is that its output $C'=\{c'_1,\dots,c'_k\}\subset U'$ consists of points of $\R^{d'}$, not of centers in $U$.
We use the \emph{lifting} technique of \citet{GhaziKM20}, as adapted by \citet{TourHS24}: in addition to maintaining a noisy cost $\hat{\Win}_\ell$ and count $\hat{n}_\ell$ per center $v_\ell \in U'$, we also use a continual counter to maintain a noisy \emph{sum} $\hat{S}_\ell \in \R^d$ of the original positions of the points assigned to $v_\ell$, with $\ell_2$ error $\tilde{O}(\sqrt{d}\,e)$.
For each $c'_m\in C'$, let $L_m$ be the set of $\ell$ for which $c'_m$ is the center of $C'$ closest to $v_\ell$, and output $c_m = \Pi_U\bigl((\sum_{\ell\in L_m} \hat{S}_\ell) / (\sum_{\ell \in L_m} \hat{n}_\ell)\bigr)$, i.e., the noisy mean of the original positions of the points assigned to $v_\ell$ for $\ell\in L_m$, moved to its nearest point in $U$.
These sets of points partition $X_t$ into at most $k$ parts, and the mean of each part is a $2^z$-approximate center for it, so we can show that, whenever \eqref{eq:goodprojection-intro} holds for $X_t$, the $k$ centers $C\subset U$ that we output satisfy
\begin{equation*}
    \cost^z_{X_t}(C)=O_z(w)\cdot\opt^{k,z}_{X_t}+\tilde{O}_z\bigl(wk\sqrt{d}/\eps\bigr).
\end{equation*}

\paragraph{Boosting the success probability.}
The final challenge is that the guarantee above holds only at a single step: \eqref{eq:goodprojection-intro} holds with constant probability for a fixed $X_t$, not for all of $X_1, X_2,\dots, X_n$ at once.
A union bound would require $d' = \Omega_z(\log n)$, which would make the running time, exponential in $d'$, polynomial in $n$.
Instead, we run $r=O(\log(n/\gamma))$ independent copies of our algorithm, each copy $j$ with independent randomness for its private mechanism and its map $\varphi_j$, so that with probability $1-\gamma$, at every step, most copies have a map for which \eqref{eq:goodprojection-intro} holds.
The problem is then reduced to selecting a clustering solution $C_j$ with low cost, which is non-trivial to do with DP, as evaluating the cost of every copy privately at every step would compose over all $n$ steps.

\citet{TourHS24} showed how to achieve this for $k$-means ($z=2$) by tracking additional statistics in $U$ with counters, but their approach does not immediately generalize beyond $z=2$.
We give a different approach for general $z$, in which the output $C_j$ of copy $j$ is projected using the map $\varphi_{j'}$ and evaluated on the proxy data set of copy $j'$, for every $j'\neq j$.
As $C_j$ is independent of $\varphi_{j'}$, $\varphi_{j'}$ also preserves the cost of $C_j$ with constant probability, a consequence of \cite{MakarychevMR19}, so most evaluations are accurate, and their median is a good certificate of the cost of $C_j$.
The certificates are computed from the releases alone, so they cost no privacy, and we release the output of a copy with the smallest certificate.

In \Cref{sec:dimred} and \Cref{sec:kmeans} we show how to implement these procedures for $(k,z)$-clustering and $k$-means respectively.
In doing so, we get the following result:
\begin{theorem}[Informal version of \cref{thm:cross,thm:kmeans}]
For any constant $\lambda>0$, given a private stable bicriteria clustering in dimension $d'=O_{z,\lambda}(\log(k))$ with parameters $(N,q,\Omega,\psi)$, we can construct a private continual clustering algorithm in dimension $d$ satisfying
\[
    \cost_{X_t}^z(C_t)
    \leq (1+\lambda)a_z\Omega\opt_{X_t}^{k,z}
    +\Otilde(\psi+Ne_d),
\]
where $a_2=4w+1$ and $a_z=2^{3z-1}(1+w)$ for $z\neq 2$.
The construction runs $O(\log n)$ independent copies of the stable bicriteria clustering algorithm and maintains additional private group statistics, splitting the privacy budget among these mechanisms.
\end{theorem}

\paragraph{Putting everything together.}
Applying our fully-dynamic stable bicriteria clustering algorithm in dimension $d'=O(\log(k))$, we obtain $\psi=\Otilde(k/\eps)$, $N=\Otilde(k)$ and $q=O(\log^2 n)$.
Substituting the bounds on $e_d$ into the dimension reduction guarantee gives the additive error of \Cref{thm:main}.
The multiplicative approximation follows by choosing $\omega$ sufficiently close to $1$ and $\eta$ and $\lambda$ sufficiently small, and the running time follows from $2^{O(d')}=\poly(k)$.
We give the formal proof in \Cref{sec:theorems}.

\subsection{Preliminaries}

We present an abridged version of the preliminaries, relegating a more complete recollection of the technical prerequisites to \Cref{sec:prelim}.

Throughout, $\norm{\cdot}$ denotes the Euclidean norm, and for a nonempty set $C$ we write $\dist(x,C)=\min_{c\in C}\norm{x-c}$.
Recall that the data domain is $U=\Ball_d(0,1/2)$.
Without loss of generality, we restrict the clustering centers to $U$, since projecting a center onto $U$ does not increase its distance to any point in $U$.
We use $\ln$ for the natural logarithm and $\log$ for the binary logarithm.

\paragraph{The exponential mechanism.}
For a score function $q$ of sensitivity at most $1$ over a finite range $\mathcal V$, the exponential mechanism $\mathrm{EM}_\eps(P,\mathcal V,q)$ samples an element $v\in\mathcal V$ with probability proportional to $\exp(\eps q(P,v)/2)$.
It is $\eps$-DP and, with probability at least $1-\beta$, returns an element $v$ satisfying~\cite{DBLP:conf/focs/McSherryT07}
\[
    q(P,v)\geq \max_{v'\in\mathcal V}q(P,v')-\frac{2}{\eps}\ln\frac{|\mathcal V|}{\beta}.
\]

\paragraph{One-sided DP and subsampling.}
A mechanism $\calM$ is $\eps$-add-DP~\cite{KotsogiannisDHMM20} if for every pair of multisets $P$ and $P'=P\uplus\{x\}$ and every event $O$,
\[
    \Pr[\calM(P')\in O]\leq e^\eps\Pr[\calM(P)\in O].
\]
\citeauthor{GhaziKKMS24} showed that when given a $(\ln 2)$-add-DP mechanism, independently retaining each input point with probability $p=1-e^{-\eps}$ and applying the mechanism to the resulting multiset gives an $\eps$-DP mechanism~\cite[Corollary~3.2]{GhaziKKMS24}.
 \section{Constructing a subset-robust cover}\label{sec:cover}

In this section, we give a DP algorithm for constructing a bicriteria solution with the following \emph{subset-robustness} property. Recall that the data domain is $U=\Ball_d(0,1/2)$, the Euclidean ball of diameter $1$.

\begin{definition}[Subset-robust cover]\label{def:cover}
Let $\Ad>0$, $\eta,\Gamma\ge0$, and let $V_{\max}$ be a positive integer. Given a multiset $P\subseteq U$ and $G\ge0$, a nonempty set $R\subseteq U$ of at most $V_{\max}$ points is a $(\Ad,\eta,\Gamma,V_{\max})$-\emph{subset-robust cover} for $P$ and $G$ if, for every submultiset $X\subseteq P$,
\begin{equation}\label{eq:hered}
 \cost_X^z(R)\le\Ad\opt_X^{k,z}+\eta G+\Gamma.
\end{equation}
\end{definition}

We show how to construct a subset-robust cover of size $O(k \log (n)/\eta)$:

\begin{theorem}[Private construction of a subset-robust cover]\label{thm:subset-robust-cover}
Let $\alpha_c,\eps_c,\gamma_c\in(0,1)$ and $\eta\in(0,1]$. There is an $\eps_c$-DP algorithm $\calA$ that takes as input a multiset $P\subseteq U$ and $G\ge0$. If $|P|\le n$ and $G\ge\opt_P^{k,z}$, then with probability at least $1-\gamma_c$ its output $R$ is a subset-robust cover for $P$ and $G$ with parameters
\[
 \Ad\le1+\alpha_c,\qquad V_{\max}=O_{z,\alpha_c}(k\log(n)/\eta),\qquad
 \Gamma=\Otilde_{z,\alpha_c}(kd/(\eta\eps_c)).
\]
More precisely, $\Gamma=O_{z,\alpha_c}\bigl(\frac{k\log(n)}{\eta\eps_c}(d\log(nd)+\ln\frac{k}{\eta\gamma_c})\bigr)$. The parameters are public. 
On every input $P,G$, the algorithm returns a set $R\subseteq U$ with $0\in R$ and $|R|\le V_{\max}$. 
All outputs belong to a public finite family of sets independent of $P$ and $G$. For $|P|\le n$, counting exact arithmetic operations and exact draws from integer intervals or a constant number of weights as unit-cost operations, the expected running time is
\begin{equation}\label{eq:cover-time-main}
 O_{z,\alpha_c}\bigl((|P|K^d+V_{\max})d(d+\log n)\log n\bigr),\qquad K=O(z/\alpha_c).
\end{equation}
\end{theorem}

\subsection{Thresholded maximum coverage}\label{sec:cover-overview}

We build on \cite{DBLP:conf/aaai/JonesNN21,NguyenCX21}, who obtain bicriteria solutions for $k$-means and $k$-medians by solving a sequence of maximum coverage problems at geometrically increasing radii. At each radius, they greedily select balls maximizing the number of previously uncovered points. By submodularity, successive greedy selection of some $O(k\log n)$ balls suffices to cover nearly as many points as an optimal collection of $k$ balls. 
Further, the coverage objective is $1$-\emph{decomposable} (it is a sum of indicators of whether individual points are covered), which permits privacy accounting for repeated selections using the exponential mechanism without splitting the privacy budget among them \cite{GuptaLMRT10}.

For our subset-robust construction, however, we need a different coverage guarantee. 
The usual maximum coverage guarantee allows some points that could be covered at a small radius to remain uncovered until a much larger radius. 
Their contribution to the cost may be small relative to the optimum of $P$, but very large relative to the lower optimum of the dataset $X$ that remains after some deletions from $P$.

Rather than prescribing the number of balls to pick at each radius, we construct a bicriteria solution by solving a sequence of maximum coverage problems at geometrically increasing radii.
At each scale $j$, we greedily select balls maximizing the number of covered points and permanently remove the points covered by each selection, until the maximum coverage of any further candidate ball falls below a
certain threshold $\tau_j$.
We show how to choose these thresholds later in \cref{sec:cover-robustness}.

We start by defining a sequence of grids at different scales and balls centered at grid points to discretize the maximum coverage problem.

\begin{definition}[Notation]
    Recall that the data universe $U = \Ball_d(0,1/2)$.
    \begin{enumerate}
        \item \textbf{Radii.} Let $b\in(1,2]$ be a parameter to be
        chosen later. Set $L=\lceil\log_b n\rceil$ and
        $r_j=b^{j-L}$ for each scale $j=0,\ldots,L$.
        With these choices $r_0\le1/n$, $r_L=1$, and $r_j = b r_{j-1}$.

        \item \textbf{Grids.} Let $\mathcal N_j=s_j\Z^d\cap U$ denote the grid at scale $j$, where
        $s_j=hr_j/\sqrt d$ and $h=(b-1)/4$.

        \item \textbf{Rounding.} Let $g_j(x)$ denote the point obtained by rounding
        each coordinate of $x$ towards zero to a multiple of $s_j$.
        For every $x\in U$, $g_j(x)\in\mathcal N_j$ and
        $\norm{x-g_j(x)}\le hr_j$.
        The grid cell corresponding to $y\in\mathcal N_j$ is
        $\{x\in U:g_j(x)=y\}$.

        \item \textbf{Balls.} Let $\Ball(c,r)$ denote the closed Euclidean
        ball of radius $r$ centered at $c$.
        At scale $j$, selecting $v\in\mathcal N_j$ as a center covers all
        points $x$ such that $g_j(x)\in \Ball(v,(1+2h)r_j)$.
        By the triangle inequality, for every $x,u\in U$ and
        $v\in\mathcal N_j$,
        \begin{equation}\label{eq:cover-rounded}
        \begin{aligned}
            x\in \Ball(u,r_j)
            &\implies g_j(x)\in \Ball(g_j(u),(1+2h)r_j),\\
            g_j(x)\in \Ball(v,(1+2h)r_j)
            &\implies \norm{x-v}\le br_j.
        \end{aligned}
        \end{equation}
    \end{enumerate}
\end{definition}

\paragraph{Score function.}
We augment the grids $\mathcal{N}_j$ with a $\STOP$ value that indicates we should stop selecting more balls at scale $j$. For a multiset $Q$ of uncovered points and a threshold $\tau_j>0$, we define a score function $q_j$ on $\mathcal N_j\cup\{\STOP\}$
\[
 q_j(Q,v)=\begin{cases}
 |\{x\in Q:g_j(x)\in \Ball(v,(1+2h)r_j)\}| & \text{if }v\in\mathcal N_j,\\
 \tau_j & \text{if }v=\STOP.
 \end{cases}
\]
For every public choice of $\tau_j$, the $q_j$ has sensitivity at most $1$ with respect to adding or removing a point of $Q$, and is non-decreasing for every $v\in \mathcal{N}_j \cup \{\STOP\}$ under addition of points.

\Cref{alg:tmc} constructs a multiset $R$ of ball centers as follows. 
It initializes $Q = P$, $R = \{0\}$, and processes the scales in increasing order, using the exponential mechanism to pick ball centers one after the other with these scores, appending each center to $R$. 
Points in $Q$ covered by a ball are permanently removed before the next ball is picked. 
We call each selection of a grid point a \emph{pick}.
We terminate the algorithm when $|R| = V_{\max}$ (counting multiplicities, as $R$ is a multiset). 
We say a scale $j$ \emph{completes} if the greedy selection procedure picks $\STOP$ before the cap $V_{\max}$ is encountered and the algorithm terminates.

\begin{algorithm}[h]
\caption{Thresholded maximum coverage}\label{alg:tmc}
\begin{algorithmic}[1]
\Require Multiset $P\subseteq U$; public parameters $b$, $(\tau_j)_{j=0}^L$, $V_{\max}\ge2$
\Statex Notation and scores as in \cref{sec:cover-overview}.
\State $Q\gets P$; $R\gets\{0\}$
\For{$j=0,\ldots,L$}
    \Loop
        \State $v\gets\operatorname{EM}_{2\ln 2}(Q,\mathcal N_j\cup\{\STOP\},q_j)$
        \State \textbf{if} $v=\STOP$ \textbf{then break}
        \State $R\gets R\uplus\{v\}$;
        \State Remove from $Q$ all points covered by $v$.
        \State \textbf{if} $|R|=V_{\max}$ \textbf{then} \Return $R$
    \EndLoop
\EndFor
\State \Return $R$
\end{algorithmic}
\end{algorithm}

\paragraph{One-sided privacy guarantee.} We apply the approach of \cite[Theorem~4.3]{GhaziKKMS24} to prove a one-sided privacy guarantee for the sequence of successive picks via the exponential mechanism.
We later achieve a standard DP guarantee by prefacing \Cref{alg:tmc} with sub-sampling from the dataset.

\begin{lemma}[{One-sided privacy of \Cref{alg:tmc}, application of \cite[Theorem~4.3]{GhaziKKMS24}}]\label{lem:cover-add-privacy}
For every public choice of parameters, the transcript of draws in \cref{alg:tmc}, and hence its output, is $(\ln 2)$-add-DP.
\end{lemma}

\begin{proof}
Consider multisets $P$ and $P'=P\uplus\{x\}$.
Fix a transcript of draws $(v_i)_i$, and let $q^{(i)}$ and $q'^{(i)}$ denote the scores at draw $i$ on $P$ and $P'$, respectively, given the preceding draws. 
For all $i$ and $v$,
\[
    q'^{(i)}(v)-q^{(i)}(v)\in\{0,1\}.
\]
If $q'^{(i)}(v_i)-q^{(i)}(v_i)=1$, then $v_i$ is a grid point whose selection covers $x$, and hence removes $x$ from the multiset of uncovered points on $P'$.
The uncovered multisets on $P$ and $P'$ are then identical at every subsequent draw. Thus the scores of the selected options differ in at most one draw, and
\[
    \sum_i(q'^{(i)}(v_i)-q^{(i)}(v_i))\le1.
\]
Let $\mathcal V_i$ denote the set of options at draw $i$.
By the definition of the exponential mechanism,
\begin{align*}
    \frac{\Pr[(v_i)_i\mid P']}{\Pr[(v_i)_i\mid P]} =\prod_i
    \frac{2^{q'^{(i)}(v_i)}}{2^{q^{(i)}(v_i)}}
    \frac{\sum_{v\in\mathcal V_i}2^{q^{(i)}(v)}}
         {\sum_{v\in\mathcal V_i}2^{q'^{(i)}(v)}} \le 2^{\sum_i(q'^{(i)}(v_i)-q^{(i)}(v_i))}
    \le2,
\end{align*}
where the first inequality follows from monotonicity of
the scores.
\end{proof}

\subsection{Subset robustness and size of the cover}\label{sec:cover-robustness}

\begin{definition}[Notation]
    We collect some definitions that will helps us establish subset-robustness.
    \begin{enumerate}
        \item We denote an upper bound on all possible locations for centers in $R$ by 
        \[
        M=1+\sum_{j=0}^L\left(2\left\lfloor\frac{1}{2s_j}\right\rfloor+1\right)^d
        \]
        \item Setting $\beta=\gamma_c/3$, we define an error term for the Exponential Mechanism
        \[
            \Delta=\log_2\frac{(M+1)(n+L+2)}{\beta}.
        \]
        \item Setting $\Ad = b^{2z}$, we define the \emph{excess cost} of $R$ relative to $C \subseteq U$ for any $X\subseteq P$ as
        \[
            \mathcal E_X(R,C)
            =\sum_{x\in X}[\dist(x,R)^z-\Ad\dist(x,C)^z]_+,
        \]
        where $[v]_+=\max\{0,v\}$. With this definition, for every submultiset $X\subseteq P$,
\[
    \cost_X^z(R)\le\Ad\cost_X^z(C)+\mathcal E_X(R,C)
    \le\Ad\cost_X^z(C)+\mathcal E_P(R,C).
\]
    \item For a parameter $F>0$ to be defined later, we set
    \[ \tau_j = F/r_j^z.\]
    \end{enumerate}
\end{definition}

To establish subset robustness, it suffices to bound $\mathcal E_P(R,C)$ for every nonempty $C\subseteq U$ of size at most $k$.

As we show below, if scale $j$ completes and the draws are sufficiently accurate, at most $O(k\tau_j)$ points within distance $r_j$ of $C$ can remain at distance greater than $br_j$ from $R$. 
Those at distance at most $b^2r_j$ from $R$ contribute at most $O_{b,z}(k\tau_jr_j^z)$ to the excess cost. The choice above to set $\tau_j = F/r_j^z$ forces $\tau_jr_j^z = F$ for all $j$. 
The following lemma bounds the excess cost and the size of the cover $R$ as functions of $F$.

\begin{lemma}[Utility of thresholded maximum coverage]\label{lem:cover-utility}
Suppose $|P|\le n$, $2\le V_{\max}\le n+2$, and $F\ge4\Delta$. With probability $1-\beta$ over the draw of $R\leftarrow \Cref{alg:tmc}(P)$, the following hold
\begin{enumerate}[label=(\alph*)]
    \item \emph{Excess cost.} If $|R|<V_{\max}$, then for every nonempty $C\subseteq U$ of size at most $k$,
    \[
        \mathcal E_P(R,C)\le b^z+\frac54\Ad kLF.
    \]
    \item \emph{Size of $R$.}
    \[
        |R|\le 1+\min\left\{|P|,\,
        2b^z\left(kL+\frac{\opt_P^{k,z}+1}{F}\right)\right\}.
    \]
\end{enumerate}
\end{lemma}

\begin{proof}
\emph{Accuracy of selection.}
There are at most $M+1$ options per draw and at most $V_{\max}+L\le n+L+2$ draws in total. 
Applying the accuracy guarantee of the exponential mechanism, with probability $1-\beta$ every drawn option has score within $\Delta$ of the maximum. Condition on this event for the remainder of the proof. Since $\tau_j\ge F\ge4\Delta$, each pick $v$ at scale $j$ satisfies
\[
 q_j(Q,v)\ge\tau_j-\Delta\ge3\tau_j/4,
\]
and whenever $\STOP$ is drawn,
\[
 \max_{v\in\mathcal N_j}q_j(Q,v)\le\tau_j+\Delta\le5\tau_j/4.
\]
The latter bound implies that at the end of each scale $j$ completed by drawing $\STOP$, every ball of radius $r_j$ centered in $U$ contains at most $5\tau_j/4$ uncovered points.

\emph{Excess cost bound.}
Suppose $|R|<V_{\max}$, so that all scales complete. Fix a nonempty set $C\subseteq U$ of size at most $k$ and, for $j=0,\ldots,L-1$, define
\[
    P_j=\{x\in P:\dist(x,C)\le r_j,\ 
    br_j<\dist(x,R)\le b^2 r_j\}.
\]
Every point covered by the end of scale $j$ has distance at most $br_j$ from $R$.
By definition of $P_j$, every point in $P_j$ was (1) uncovered at the end of scale $j$ and (2) lies in $\bigcup_{u\in C}\Ball(u,r_j)$.
By the bound on uncovered points in each ball at the end of this scale,
\[
    |P_j|\le 5k\tau_j/4.
\]

Consider a point $x\in P$ contributing positively to
$\mathcal E_P(R,C)$. Then
\[
    \Ad\, \dist(x,C)^z< \dist(x,R)^z \Rightarrow \dist(x,C)<\dist(x,R)/b^2.
\]
If $\dist(x,R)>br_0$, then, since $\dist(x,R)\le1=r_L$,
for some $j\in\{0,\ldots,L-2\}$ we have
\[
    br_j<\dist(x,R)\le b^2r_j.
\]
Consequently, $\dist(x,C)<r_j$ and $x\in P_j$.
All points contributing positively to $\mathcal E_P(R,C)$ therefore lie either within distance $br_0$ of $R$ or in one of the multisets $P_j$. Hence,
\begin{align*}
    \mathcal E_P(R,C)
    \quad\le\quad n(br_0)^z+
    \sum_{j=0}^{L-1}|P_j|(b^2r_j)^z
    \quad\le\quad b^z+\frac54\Ad k
    \sum_{j=0}^{L-1}\tau_jr_j^z
    \quad=\quad b^z+\frac54\Ad kLF,
\end{align*}
where we use $nr_0^z\le1$ and $\tau_jr_j^z=F$.

\emph{Upper bound on $|R|$.}
For this bound we do not assume that $|R|<V_{\max}$. Let $D_j$ be the multiset of points covered at scale $j$, empty if scale $j$ is not reached. Starting from $R = \{0\}$, each pick adds one center to the multiset $R$ and covers at least $3\tau_j/4$ previously uncovered points.
It follows that
\[
    |R| \quad\le\quad 1 + \frac43\sum_{j=0}^L\frac{|D_j|}{\tau_j}
    \quad=\quad 1 + \frac{4}{3F}\sum_{j=0}^L|D_j|r_j^z.
\]
Let $C$ be an optimal $(k,z)$-clustering solution for $P$.
For each $j\ge1$ with $D_j\ne\emptyset$, every point in $D_j$ was uncovered at
the end of scale $j-1$. By the stopping condition at
that scale,
\[
    |\{x\in D_j:\dist(x,C)\le r_{j-1}\}|
    \le \frac54k\tau_{j-1}.
\]
For $x\in D_j$ such that $\dist(x,C) > r_{j-1}$, we have
\[
    r_j^z=b^zr_{j-1}^z\le b^z\dist(x,C)^z.
\]
Combining these two bounds gives
\begin{align*}
    |D_j|r_j^z \quad \le \quad \frac54k\tau_{j-1}r_j^z+ b^z\cost_{D_j}^z(C)\quad =\quad \frac54b^zkF+b^z\cost_{D_j}^z(C).
\end{align*}
At scale $0$, we have $|D_0|r_0^z\le nr_0^z\le1$.
Summing over the scales,
\begin{align*}
    |R|-1\quad\le\quad\frac{4}{3F}\sum_{j=0}^L|D_j|r_j^z\quad\le\quad\frac{4}{3F}+\frac53b^zkL+
    \frac{4b^z}{3F}\cost_P^z(C)\quad\le\quad 2b^z\left(kL+\frac{\opt_P^{k,z}+1}{F}\right).
\end{align*}
\end{proof}

\subsection{Subsampling guarantees}\label{sec:cover-subsampling}

To achieve two-sided DP, we follow~\cite{GhaziKKMS24} who show that 
suitable subsampling from the private dataset before applying a one-sided DP algorithm achieves two-sided DP. 
To derive the cost guarantee for the algorithm applied to the subsampled dataset $S$, we  need the following lemma.
It bounds $\opt_S^{k,z}$ in terms of $\opt_P^{k,z}$, and to establish subset robustness on $P$, it bounds $\mathcal E_P(R,C)$ in terms of $\mathcal E_S(R,C)$. The proof of this lemma is a standard application of Chernoff bounds.

\begin{lemma}[Sampling]\label{lem:cover-sampling}
Let $p = 1 - e^{-\eps_c}$. With probability at least $1-2\beta$ over the sampling of $S$,
\begin{enumerate}[label=(\alph*)]
    \item $\opt_S^{k,z}\le 2p \cdot \opt_P^{k,z}+\Delta$.
    \item For every nonempty multiset $R$ supported on $\bigcup_{j=0}^L\mathcal N_j$ of size at most $V_{\max}$ and every nonempty set $C\subseteq U$ of size at most $k$,
    \[
        \mathcal E_P(R,C)\le \frac{2}{p}\mathcal E_S(R,C)
        +O_{b,z}\left(\frac{(V_{\max}+k)\Delta}{p}\right).
    \]
\end{enumerate}
\end{lemma}

\begin{proof}
For any fixed weights $a_x\in[0,1]$ on the individual points of $P$, independence of the sampling decisions gives
\begin{align*}
    \E\exp\left(\sum_{x\in S}a_x\right)
    &=\prod_{x\in P}(1+p(e^{a_x}-1))
    \le\exp\left(2p\sum_{x\in P}a_x\right),\\
    \E\exp\left(-\sum_{x\in S}a_x\right)
    &=\prod_{x\in P}(1-p(1-e^{-a_x}))
    \le\exp\left(-\frac p2\sum_{x\in P}a_x\right),
\end{align*}
where we use $1+y\le e^y$, and $e^a-1\le2a$ and $1-e^{-a}\ge a/2$ for $a\in[0,1]$.

Let $C_P^*$ be an optimal $(k,z)$-clustering solution for $P$, fixed before sampling. Taking $a_x=\dist(x,C_P^*)^z$ in the first bound, Markov's inequality gives
\begin{align*}
    \opt_S^{k,z}&\le\cost_S^z(C_P^*)\\
    &\le 2p\opt_P^{k,z}+\ln(1/\beta)
    \le 2p\opt_P^{k,z}+\Delta
\end{align*}
with probability at least $1-\beta$.

Fix $R,C$ as in the lemma, with $C\subseteq\mathcal N_0$. Taking $a_x=[\dist(x,R)^z-\Ad\dist(x,C)^z]_+$ in the second bound, Markov's inequality gives, for every $t>0$,
\[
    \Pr[\mathcal E_S(R,C)<(p/2)\mathcal E_P(R,C)-t]\le e^{-t}.
\]
In both applications the weights lie in $[0,1]$ since $U$ has diameter $1$.
All centers of $R$ and $C$ belong to the public set $\bigcup_{j=0}^L\mathcal N_j$, of size at most $M$. Hence there are at most $(M+1)^{V_{\max}+k}$ such pairs $(R,C)$. Taking
\[
    t=(V_{\max}+k)\ln(M+1)+\ln(1/\beta)
\]
and applying a union bound gives
\[
    \mathcal E_P(R,C)\le\frac{2}{p}\left(\mathcal E_S(R,C)+(V_{\max}+k)\Delta\right)
\]
for all such pairs with probability at least $1-\beta$, since
$\ln(M+1)+\ln(1/\beta)\le\Delta$.

For an arbitrary nonempty set $C\subseteq U$ of size at most $k$, let $C'=\{g_0(c):c\in C\}\subseteq\mathcal N_0$.
Since rounding moves each center by at most $hr_0$, the distance to the nearest center changes by at most $hr_0$. Since $t\mapsto t^z$ is $z$-Lipschitz on $[0,1]$ and $[\cdot]_+$ is $1$-Lipschitz, for every submultiset $X\subseteq P$,
\[
    |\mathcal E_X(R,C)-\mathcal E_X(R,C')|\le\Ad znhr_0\le\Ad zh.
\]
Applying the preceding bound to $C'$ and taking $X=P$ and $X=S$ gives
\[
    \mathcal E_P(R,C)\le\frac{2}{p}\left(\mathcal E_S(R,C)+(V_{\max}+k)\Delta+2\Ad zh\right).
\]
Since $\Ad zh=O_{b,z}(1)$ and $\Delta\ge1$, this proves (b).
A union bound over the two claims completes the proof.
\end{proof}

\subsection{Parameter choice for subset-robustness}

We now combine the guarantees of \Cref{lem:cover-utility} and \Cref{lem:cover-sampling} to determine the values of $F$ and $V_{\max}$.
Combining the bounds on the size of the cover and the optimum clustering cost of the sample, and using $G\geq\opt_P^{k,z}$ and $F\geq4\Delta$, we have
\[
    |R|\leq 1+2b^z\left(kL+\frac{2pG+\Delta+1}{F}\right) \le 1 + 2b^z\left(kL+\frac{2pG}{F} + 1\right).
\]
Thus, there is a choice of $V_{\max}=O_{b,z}(k(L+1)+pG/F)$ to ensure that $|R|$ does not hit $V_{\max}$ and all scales complete.
Also, since $|R|\leq |S|+1$, we can cap $V_{\max}$ at $n+2$.
Combining the bounds from the two lemmas with $A = b^z$ and substituting the above bound on $V_{\max}$, we obtain
\[
\begin{aligned}
    \mathcal E_P(R,C)
    &\leq \frac{2b^z}{p} + \frac{2A}{p} + \frac{5AkLF}{2p}
    +O_{b,z}\left(\frac{(V_{\max}+k)\Delta}{p}\right)
    &\leq \frac{5AkLF}{2p}
    +O_{b,z}\left(\frac{k(L+1)\Delta}{p}+\frac{G\Delta}{F}\right).
\end{aligned}
\]
To achieve an excess cost of at most $\eta G+\Gamma$, we choose
\[
    F=\max\left\{4\Delta,\frac{2\eta pG}{5Ak(L+1)}\right\}.
\]
With this choice, the first term in the above bound is at most $\eta G+O_{b,z}(kL\Delta/p)$, while the remaining terms are bounded by $O_{b,z}(k(L+1)\Delta/(\eta p))$, independently of $G$.
We thus obtain the desired excess cost guarantee with $\Gamma=O_{b,z}(k(L+1)\Delta/(\eta p))$, and a cover of size $O_{b,z}(k(L+1)/\eta)$.

\begin{definition}[Private subset-robust cover algorithm]\label{def:cover-alg}
Set $b=1+\alpha_c/(4z)$ and $p=1-e^{-\eps_c}$, and compute the scales, grids and $\Delta$ as in \cref{sec:cover-overview,sec:cover-robustness}. Set
\begin{align*}
    F=\max\left\{4\Delta,
    \frac{2\eta pG}{5\Ad k(L+1)}\right\},\qquad
    V_{\max}=2+\min\left\{n,
    \left\lceil\frac{12b^{3z}k(L+1)}{\eta}\right\rceil
    \right\}.
\end{align*}
The algorithm $\calA(P)$ independently retains each point of $P$ with probability $p$  to construct a multiset $S$ and runs \cref{alg:tmc} on  $S$ with thresholds $\tau_j=F/r_j^z$, returning its set of distinct centers.
\end{definition}

\begin{proof}[Proof of the privacy and accuracy guarantees of \cref{thm:subset-robust-cover}]
\emph{Privacy.} By \cref{lem:cover-add-privacy,lem:onesided-subsampling}, $\calA$ is $\eps_c$-DP with respect to adding or removing a point of $P$.
Let $R$ be the multiset returned by \cref{alg:tmc} on $S$. On every execution, $R$ contains $0$, has size at most $V_{\max}$, and is supported on the public finite set $\bigcup_{j=0}^L\mathcal N_j$.

Suppose $|P|\le n$ and $G\ge\opt_P^{k,z}$. By the choice of $b$, $\Ad=b^{2z}\le e^{\alpha_c/2}\le1+\alpha_c$.
Since $|S|\le n$, $V_{\max}\le n+2$ and $F\ge4\Delta$, the conclusions of \cref{lem:cover-utility} on $S$ and \cref{lem:cover-sampling} hold simultaneously with probability at least $1-3\beta=1-\gamma_c$.
We condition on these guarantees below.

\emph{Size of the cover.}
By part (b) of \cref{lem:cover-utility} and part (a) of \cref{lem:cover-sampling},
\begin{align*}
    |R|-1 \le 2b^z\left(kL+
    \frac{2pG+\Delta+1}{F}\right)
    \le 2b^z\left(kL+
    \frac{5\Ad k(L+1)}{\eta}+1\right)
    \le\frac{12b^{3z}k(L+1)}{\eta},
\end{align*}
where the second inequality follows from the choice of $F$ and $4\Delta\ge\Delta+1$.
By part (b) of \cref{lem:cover-utility}, we also have $|R|-1\le |S|\le n$. The choice of $V_{\max}$ thus ensures that $|R|<V_{\max}$ and all scales complete.

\emph{Subset robustness.}
Fix a submultiset $X\subseteq P$ and let $C$ be an optimal solution for $X$.
By part (a) of \cref{lem:cover-utility} and the choice of $F$,
\[
    \mathcal E_S(R,C)
    \le b^z+\frac54\Ad kLF
    \le b^z+5\Ad kL\Delta+\frac{\eta pG}{2}.
\]
By the definition of excess cost and \cref{lem:cover-sampling},
\begin{align*}
    \cost_X^z(R) \le\Ad\cost_X^z(C)+\mathcal E_P(R,C) \le\Ad\opt_X^{k,z}+\eta G+\Gamma,
\end{align*}
where $\Gamma=O_{b,z}(k(L+1)\Delta/(\eta p))$, since $V_{\max}=O_{b,z}(k(L+1)/\eta)$.
Since the sampling bound holds simultaneously for all comparison sets $C$, the bound holds simultaneously for all submultisets $X\subseteq P$.

\emph{Bounds on the parameters.} Since $r_0>1/(bn)$ and $s_j=hr_j/\sqrt d$, we have
\[
    M\le1+(L+1)(1+bn\sqrt d/h)^d.
\]
Using $L+1=O_{z,\alpha_c}(\log(n))$, $V_{\max}\le n+2$, $p\ge\eps_c/2$ and the above bound on the additive error, we obtain
\begin{align*}
    V_{\max}&=O_{z,\alpha_c}(k\log(n)/\eta),\\
    \ln(M+1)&=O_{z,\alpha_c}(d\log(nd)),\\
    \Delta&=O_{z,\alpha_c}(d\log(nd)+\ln(1/\gamma_c)),\\
    \Gamma&=O_{z,\alpha_c}\left(\frac{k\log(n)}{\eta\eps_c}
       \left(d\log(nd)+\ln\frac{1}{\gamma_c}\right)\right).\qedhere
\end{align*}
\end{proof}

The implementation and running-time analysis are given in \cref{sec:cover-time-details}.

\section*{Acknowledgements}
    \noindent\begin{minipage}[t]{\dimexpr\linewidth-5.5cm\relax}\vspace{0pt}\indent This research was supported by the European Research Council (ERC) under the European Union's Horizon 2020 research and innovation programme (Grant agreement No.\ 101019564), and the Austrian Science Fund (FWF) under grant DOI 10.55776/Z422.
    \end{minipage}
    \begin{minipage}[t]{5cm}\vspace{0pt}\includegraphics[width=5cm]{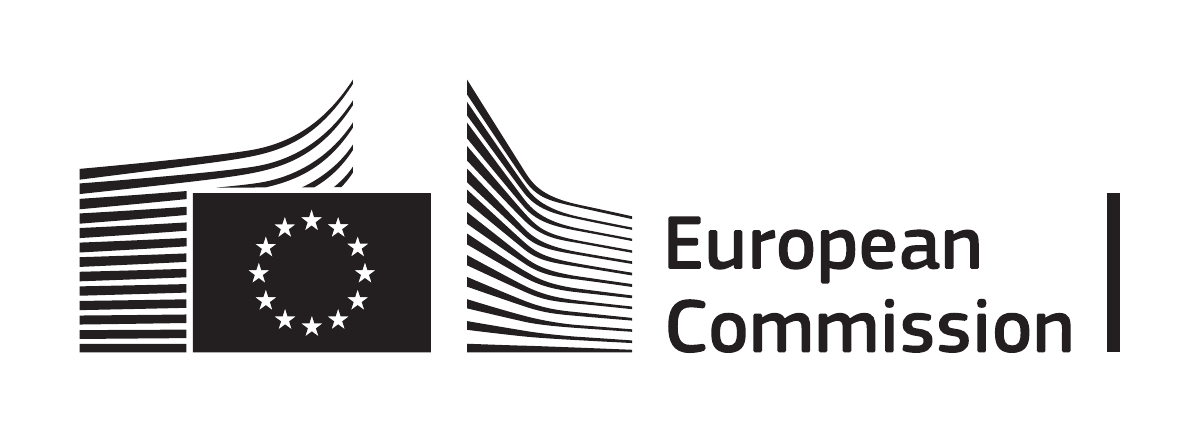}\end{minipage}
    
  For open access purposes, the authors have applied a CC BY public copyright license to any author-accepted manuscript version arising from this submission. Views and opinions expressed are however those of the author(s) only and do not necessarily reflect those of the European Union or the European Research Council Executive Agency. Neither the European Union nor the granting authority can be held responsible for them.

  \medskip
  \noindent \textit{Anamay Chaturvedi.} This research was supported by an ISTA Fellowship.

  \medskip

  \noindent  \textit{Joel Daniel Andersson.} This research was supported by the ISTA Responsible AI Program, made possible through the generous support of Garrett Camp and the Camp Foundation.

\section*{Generative AI use.}
The authors used generative AI tools in this work.
Such tools assisted in developing the main algorithms, drafting and editing parts of the text, and to check proofs and the statements of cited results.
The authors verified and take full responsibility for all content. 

\bibliographystyle{ACM-Reference-Format}
\bibliography{main}

\appendix

\paragraph{Organization.}
\Cref{sec:prelim} sets up clustering, streams and privacy.
\Cref{sec:cover-time-details} gives the implementation and proof of the running time of the subset-robust cover.
\Cref{sec:core} defines stable continual bicriteria clusterings and the private group statistics that turn them into summaries.
\cref{sec:deletion-only} uses subset-robust covers for deletion-only streams, and \cref{sec:fd-bicriteria} reduces fully-dynamic streams to deletion-only ones.
\cref{sec:dimred} adds dimension reduction for general $z$, and \cref{sec:kmeans} improves it for $k$-means.
\Cref{sec:theorems} combines the parts into \cref{thm:main}.
Finally, \Cref{sec:related} discusses additional related work.

\section{Extended preliminaries}\label{sec:prelim}

Throughout, $\norm{\cdot}_p$ is the $\ell_p$-norm and $\norm{\cdot}=\norm{\cdot}_2$ is the Euclidean norm, $[m]=\{1,\dots,m\}$, and $\ln$ is the natural logarithm.
When several indices attain an $\argmin$, it returns the smallest.
In asymptotic bounds, $\log x$ stands for $\max\{1,\log_2x\}$, so that $\log1=1$, and $\tilde O$ hides factors polylogarithmic in $nkd/(\eps\delta\gamma)$.
Unless stated otherwise, $\eps,\delta\in(0,1)$ are privacy parameters and $\gamma\in(0,1)$ is a failure probability; we state results for $(\eps,\delta)$-DP, and the changes for pure DP in remarks.

\subsection{Clustering}\label{sec:clustering}

We fix a real $z\ge1$, the exponent of the clustering objective, and an integer $k\ge1$, the number of centers.
For a finite multiset $X$ and a finite set $C$ of centers in a Euclidean space $\R^D$, the \emph{$z$-cost} of $X$ with respect to $C$ is
\[\cost^z_X(C)=\sum_{x\in X}\dist(x,C)^z,\qquad\text{where}\qquad\dist(x,C)=\min_{c\in C}\norm{x-c}.\]

\begin{definition}[$(k,z)$-clustering]\label{def:clustering}
Given a finite multiset $X\subset\R^D$, the \emph{$(k,z)$-clustering} problem asks for a set $C\subset\R^D$ of $k$ centers minimizing $\cost^z_X(C)$.
Its optimal cost is
\[\opt^{k,z}_X=\min\bigl\{\cost^z_X(C):C\subset\R^D,\ |C|=k\bigr\}.\]
\end{definition}

For $z=2$ this is $k$-means, and for $z=1$ it is $k$-median.
For a single center $c$ we write $\cost^z_X(c)=\cost^z_X(\{c\})$.

We focus on inputs in $U=\Ball_d(0,\frac12)$, the ball of diameter $1$ centered at the origin of $\R^d$, so any two points of $U$ are at distance at most $1$.
For $X\subset U$, projecting the centers onto the convex set $U$ moves none of them farther from a point of $X$, so the minimum is attained in $U$, and we take optimal solutions for such $X$ in $U$.
Costs and optima of the empty multiset are $0$, as empty sums.
The \emph{mean} of a finite non-empty multiset $E$ is $\mu(E)=\frac1{|E|}\sum_{x\in E}x$, and we set $\mu(\emptyset)=0$.

\begin{definition}[Approximate solutions]\label{def:approx}
Let $\Omega\ge1$ and $\psi\ge0$.
A finite set $C\subset U$ is an \emph{$(\Omega,\psi)$-approximation} for $X$ if $\cost^z_X(C)\le\Omega\,\opt^{k,z}_X+\psi$.
It is a \emph{solution} if $|C|\le k$, and a \emph{bicriteria solution} if $|C|>k$.
An \emph{$\Omega$-approximation} is an $(\Omega,0)$-approximation.
\end{definition}

\begin{fact}[Optima and subsets]\label{fact:superadd}
If a finite multiset $X\subset U$ is the disjoint union of $X_1,\dots,X_m$, then $\sum_j\opt^{k,z}_{X_j}\le\opt^{k,z}_X$.
In particular, $\opt^{k,z}_{X'}\le\opt^{k,z}_X$ for every $X'\subseteq X$.
\end{fact}
\begin{proof}
An optimal solution $C^*$ for $X$ gives $\sum_j\opt^{k,z}_{X_j}\le\sum_j\cost^z_{X_j}(C^*)=\cost^z_X(C^*)$.
\end{proof}

\paragraph{On triangle inequalities.} For $z>1$, the distances raised to the power $z$ do not satisfy the triangle inequality, and the following inequality replaces it.
Its two constants are
\[\pth=(1+\theta)^{z-1},\qquad\qth=(1+1/\theta)^{z-1}\qquad(\theta>0),\]
so that $p_1=q_1=2^{z-1}$, and $\pth=\qth=1$ for $z=1$.

\begin{fact}[Power triangle inequality]\label{fact:power}
For all $u,v\ge0$ and $\theta>0$, $(u+v)^z\le\pth u^z+\qth v^z$.
In particular, $(u+v)^z\le2^{z-1}(u^z+v^z)$.
\end{fact}
\begin{proof}
Write $u+v=\lambda\,(1+\theta)u+(1-\lambda)(1+1/\theta)v$ with $\lambda=1/(1+\theta)$, and use the convexity of $s\mapsto s^z$ on $[0,\infty)$.
\end{proof}

With $u=\norm{x-y}$ and $v=\norm{y-c}$, it gives $\norm{x-c}^z\le\pth\norm{x-y}^z+\qth\norm{y-c}^z$ for all $x,y,c\in\R^D$.

\paragraph{Costs in root form.}
For $z>1$, \cref{fact:power} loses a factor $2^{z-1}$ every time it is applied with $\theta=1$, and along a chain of comparisons these factors would multiply.
We avoid them by comparing the $z$-th roots of costs: $\cost^z_X(C)^{1/z}$ is the $\ell_z$-norm of the vector of distances $(\dist(x,C))_{x\in X}$, and norms satisfy the triangle inequality without loss.
\begin{fact}[Minkowski's inequality]\label{fact:mink}
All finite families of reals $u_x,v_x\ge0$ satisfy
\begin{equation*}
    \Bigl(\sum_x(u_x+v_x)^z\Bigr)^{1/z}\le\Bigl(\sum_xu_x^z\Bigr)^{1/z}+\Bigl(\sum_xv_x^z\Bigr)^{1/z}.
\end{equation*}
Moreover, $(A+B)^{1/z}\le A^{1/z}+B^{1/z}$ for all $A,B\ge0$, and $\sum_{i\in[m]}A_i^{1/z}\le m^{1-1/z}(\sum_iA_i)^{1/z}$ for all $A_1,\dots,A_m\ge0$.
\end{fact}
\begin{proof}[Proof of \Cref{fact:mink}]
Let $A=\sum_xu_x^z$ and $B=\sum_xv_x^z$.
If $A=0$ or $B=0$, the first claim holds with equality.
Otherwise, summing \cref{fact:power} over $x$ with $\theta=(B/A)^{1/z}$ gives
\begin{equation*}
    \sum_x(u_x+v_x)^z\le\pth A+\qth B=(A^{1/z}+B^{1/z})^z.
\end{equation*}
The second claim is
\begin{equation*}
 (a+b)^z=(a+b)^{z-1}(a+b)\ge a^z+b^z\qquad\text{for}\qquad a=A^{1/z}\quad\text{ and }\quad b=B^{1/z}.
\end{equation*}
The third is Jensen's inequality for the concave function $s\mapsto s^{1/z}$.
\end{proof}

\paragraph{Non-private clustering algorithms on weighted sets.}
A \emph{weighted set} $\tilde X$ is a finite set of points $y$ with weights $\lambda_y\ge0$, and its $z$-cost is $\cost^z_{\tilde X}(C)=\sum_y\lambda_y\dist(y,C)^z$.
Optima and approximations of weighted sets are defined as for multisets.
We write $\Anp$ for a non-private batch $(k,z)$-clustering algorithm that always outputs a $w$-approximate solution on weighted sets.
We additionally write $\Tnp(n, k, d)$ for its time complexity when run on $n$ weighted points in $\R^d$.
If $\Anp$ is a randomized algorithm, then we assume that it uses fresh randomness for each call.

\paragraph{Summaries.}
As is standard (e.g., \cite{GhaziKM20,CDGK26,TourHS24}), our algorithms solve the problem on the centers of a private bicriteria solution, weighted by the noisy sizes of their clusters.
We keep the partition as part of the object, since lifting (\cref{sec:lift}) sums over its groups.

\begin{definition}[Summary]\label{def:summary}
Let $N\ge1$ and $a,W\ge0$.
An \emph{$(N,a,W)$-summary} of a finite multiset $X\subset U$ consists of a partition of $X$ into at most $N$ \emph{groups} $E_\ell$, some possibly empty, \emph{representatives} $c_\ell\in U$, and the weighted set $\tilde X$ of the representatives with weights $\hat\lambda_\ell\ge0$ (weights of coinciding points add), where $\ell$ ranges over a common index set, such that $\bigl|\hat\lambda_\ell-|E_\ell|\bigr|\le a$ for every $\ell$ and the \emph{within-group cost} $\sum_\ell\cost^z_{E_\ell}(c_\ell)$ is at most $W$.
\end{definition}

An algorithm typically releases only the representatives and the weights; the groups appear in the analysis.
Noisy counts $\hat n_\ell$ within $a$ of $|E_\ell|$ give such weights $\hat\lambda_\ell=\max\{0,\hat n_\ell\}$.
Since $\cost^z_X(\{c_\ell\}_\ell)\le W$, the representatives are an $(\Omega,\psi)$-approximation if $W\le\Omega\,\opt^{k,z}_X+\psi$.
Summaries of disjoint multisets combine: the union of an $(N,a,W)$-summary of $X$ and an $(N',a,W')$-summary of $X'$ is an $(N+N',a,W+W')$-summary of $X\uplus X'$.
By \cref{fact:superadd}, if $X$ is the disjoint union of $X_1,\dots,X_m$ with summaries of within-group costs at most $\Omega\,\opt^{k,z}_{X_j}+\psi_j$, their union is a summary of $X$ with within-group cost at most $\Omega\,\opt^{k,z}_X+\sum_j\psi_j$.

\begin{lemma}[Costs on a summary]\label{lem:summarycost}
Let $\tilde X$ be an $(N,a,W)$-summary of $X$, let $C\subset U$ be finite, let $C(\ell)$ be a point of $C$ nearest to the representative $c_\ell$, and let $T=\sum_\ell\cost^z_{E_\ell}(C(\ell))$.
\begin{enumerate}[label=(\alph*)]
    \item The costs of $X$ and $\tilde X$ satisfy
    \begin{align*}
        \cost^z_X(C)^{1/z}\le T^{1/z}&\le\bigl(\cost^z_{\tilde X}(C)+Na\bigr)^{1/z}+W^{1/z},\\
        \cost^z_{\tilde X}(C)&\le\bigl(\cost^z_X(C)^{1/z}+W^{1/z}\bigr)^z+Na.
    \end{align*}
    \item If $C$ is a $w$-approximate solution for $\tilde X$, and for $u\in C$ the \emph{induced cluster} $\bar E_u$ is the union of the groups $E_\ell$ with $C(\ell)=u$, then
    \begin{equation*}
        \Bigl(\max\Bigl\{\cost^z_X(C),\ \sum_{u\in C}\opt^{1,z}_{\bar E_u}\Bigr\}\Bigr)^{1/z}\le T^{1/z}\le\bigl(w\,\opt^{k,z}_X\bigr)^{1/z}+(1+w^{1/z})\bigl(W^{1/z}+(Na)^{1/z}\bigr).
    \end{equation*}
\end{enumerate}
\end{lemma}
\begin{proof}
Let $n_\ell=|E_\ell|$, $b_\ell=\dist(c_\ell,C)$ and $Q=\sum_\ell n_\ell b_\ell^z$.
As $b_\ell\le1$ and $|\hat\lambda_\ell-n_\ell|\le a$, $Q$ and $\cost^z_{\tilde X}(C)=\sum_\ell\hat\lambda_\ell b_\ell^z$ differ by at most $Na$.
Every $x\in E_\ell$ satisfies
\begin{equation*}
    \dist(x,C)\le\norm{x-C(\ell)}\le\norm{x-c_\ell}+b_\ell\qquad \text{and}\qquad b_\ell\le\norm{x-c_\ell}+\dist(x,C).
\end{equation*}
So $\cost^z_X(C)\le T$, and \cref{fact:mink} over the points of $X$, with $\sum_\ell\cost^z_{E_\ell}(c_\ell)\le W$, gives
\begin{equation*}
    T^{1/z}\le W^{1/z}+Q^{1/z}\qquad\text{and}\qquad Q^{1/z}\le W^{1/z}+\cost^z_X(C)^{1/z}.
\end{equation*}
Inserting $Q\le\cost^z_{\tilde X}(C)+Na$ into the first and $\cost^z_{\tilde X}(C)\le Q+Na$ into the second gives (a).
For (b), $\opt^{1,z}_{\bar E_u}\le\cost^z_{\bar E_u}(u)$ for every $u\in C$, and these costs sum to $T$.
For the upper bound, let $C^*\subset U$ be an optimal solution for $X$, so that $\cost^z_{\tilde X}(C)\le w\cost^z_{\tilde X}(C^*)$.
By (a) and $(A+B)^{1/z}\le A^{1/z}+B^{1/z}$, we have $T^{1/z}\le\cost^z_{\tilde X}(C)^{1/z}+W^{1/z}+(Na)^{1/z}$ and $\cost^z_{\tilde X}(C^*)^{1/z}\le(\opt^{k,z}_X)^{1/z}+W^{1/z}+(Na)^{1/z}$, which together give
\begin{equation*}
    T^{1/z}\le w^{1/z}\bigl((\opt^{k,z}_X)^{1/z}+W^{1/z}+(Na)^{1/z}\bigr)+W^{1/z}+(Na)^{1/z}.\qedhere
\end{equation*}
\end{proof}

Part (a) keeps the noise term $Na$ inside the root, which loses nothing.
The following simpler forms suffice for most uses.
\begin{corollary}[Simplified costs on a summary]\label{cor:summarycost}
In the setting of \cref{lem:summarycost},
\begin{equation*}
    \cost^z_X(C)\le2^{z-1}\bigl(\cost^z_{\tilde X}(C)+W+Na\bigr)\qquad\text{and}\qquad\cost^z_{\tilde X}(C)\le2^{z-1}\bigl(\cost^z_X(C)+W\bigr)+Na,
\end{equation*}
and each of $\cost^z_X(C)^{1/z}$ and $\cost^z_{\tilde X}(C)^{1/z}$ is at most the other plus $W^{1/z}+(Na)^{1/z}$.
\end{corollary}
\begin{proof}
The first two bounds follow from \cref{lem:summarycost}(a) by \cref{fact:power} with $\theta=1$, and the last from \cref{lem:summarycost}(a) by $(A+B)^{1/z}\le A^{1/z}+B^{1/z}$ (\cref{fact:mink}).
\end{proof}
If $W\le\Omega\,\opt^{k,z}_X+\psi$, then, as $\opt^{k,z}_X\le\cost^z_X(C)$ for $|C|\le k$, the first two bounds of \cref{cor:summarycost} make $\tilde X$ a \emph{semi-coreset} of $X$ in the sense of \cite{EMZ23}: the costs of $X$ and $\tilde X$ agree up to a constant factor, an additive multiple of the optimum in the lower bound, and an additive term.
We do not need this property: we never merge summaries, and solve each one directly.
The bound of \cref{lem:summarycost}(b) on the induced clusters is what lifting uses: every induced cluster is a union of groups, so its count and sum are sums of those of its groups.

\subsection{Streams and neighboring streams}\label{sec:model}

\paragraph{Streams.} A stream $X$ of length $n$ consists of an \emph{initial multiset} $X_0$ of points from $U$, possibly empty, and a sequence $(u_1,\dots,u_n)$ of updates over $U$.
We think of each point $x_i\in U$ as an item with a label $i\in[n]$, and use the terms interchangeably when clear from context.
The insertion of an item $i$ is denoted by $\ins(i)$, and its deletion by $\del(i)$.
We consider three classes of streams:
\begin{enumerate}
    \item \emph{Insertion-only}: $X_0$ is empty; each update $u_t$ is either $\ins(t)$ or $\bot$.
    \item \emph{Fully-dynamic}: $X_0$ is empty; each update $u_t$ is $\ins(t)$, $\del(i)$ for a present item $i$, or $\bot$.
    \item \emph{Deletion-only}: $X_0$ has size at most $n$; each update $u_t$ is either $\del(i)$ for a present item $i$ or $\bot$.
\end{enumerate}
For the first two classes of streams, an item has a label corresponding to the step $t$ at which it is inserted; for deletion-only streams, labels are assigned at the start of the stream.
We will sometimes state results that hold for multiple classes of streams, in which case we refer to a generic such class by $\mathcal{S}$.
We write $\alive{t}$ for the set of items alive after the update at step $t$, and $X_t$ for the multiset of their positions.
A stream $X$ is \emph{oblivious} if it is fixed in advance.

\paragraph{Neighbor relation.}
Two streams $X,X'$ of a class $\mathcal S$ are \emph{neighboring}, denoted $X\simeq X'$, if they differ in the presence or absence of exactly one item $i$; privacy with respect to this relation is known as \emph{item-level privacy}.
Assume $X$ has the item, and $X'$ does not.
For insertion-only and fully-dynamic streams, this means that $X$ receives $\ins(i)$ at step $i$, and possibly $\del(i)$ at a future step $t > i$, whereas both are replaced by $\bot$'s in $X'$.
For deletion-only streams, $i$ is in the initial multiset of $X$, and some update in $X$ may be a $\del(i)$; in $X'$, item $i$ is not in the initial multiset, and any possible $\del(i)$ in $X$ is replaced by $\bot$.

\subsection{Differential privacy}\label{sec:dp}

Let $\mathcal X$ be a set of inputs, and let a \emph{neighbor relation} $\Rel\subseteq\mathcal X\times\mathcal X$ be a symmetric relation.
Inputs $x,x'$ with $(x,x')\in\Rel$ are \emph{neighbors}, for which we also write $x\simeq x'$.

\begin{definition}[Differential privacy \cite{dwork2006calibrating,DworkKMMN06}]\label{def:dp}
Let $\eps\ge0$ and $\delta\in[0,1)$.
A randomized algorithm $\mathcal M$ on $\mathcal X$ is \emph{$(\eps,\delta)$-differentially private} (\emph{$(\eps,\delta)$-DP}) with respect to $\Rel$ if every pair of neighbors $(x,x')\in\Rel$ and every measurable set $\mathcal O$ of outputs satisfy
\[\Pr[\mathcal M(x)\in\mathcal O]\le e^\eps\Pr[\mathcal M(x')\in\mathcal O]+\delta.\]
It is \emph{$\eps$-DP}, or \emph{pure} DP, if it is $(\eps,0)$-DP; for $\delta>0$ we refer to it as \emph{approximate} DP.
\end{definition}

\paragraph{Additive noise mechanisms.} The \emph{$\ell_p$-sensitivity} of a function $f\colon\mathcal X\to\R^D$, for $p\in\{1,2\}$, is
\begin{equation*}
    \sup_{(x,x')\in\Rel}\norm{f(x)-f(x')}_p.
\end{equation*}
$\Lap(\varrho)$ denotes the Laplace distribution with density $\frac1{2\varrho}e^{-|y|/\varrho}$, and $N(0,\sigma^2I_D)$ the centered Gaussian distribution in $\R^D$ with covariance $\sigma^2I_D$.

\begin{lemma}[Laplace mechanism \cite{dwork2006calibrating}]\label{lem:laplace}
Let $f\colon\mathcal X\to\R^D$ have $\ell_1$-sensitivity at most $\Delta_1$, and let $\eps>0$.
The algorithm that releases $f(x)+Y$, where $Y\in\R^D$ has i.i.d.\ $\Lap(\varrho)$ coordinates with $\varrho=\Delta_1/\eps$, is $\eps$-DP.
Moreover, every $Y_i\sim\Lap(\varrho)$ and every $\gamma'\in(0,1)$ satisfy $\Pr\bigl[|Y_i|>\varrho\ln(1/\gamma')\bigr]=\gamma'$.
\end{lemma}

\begin{fact}[Gaussian concentration]\label{fact:gaussconc}
Let $g$ be a standard Gaussian vector in $\R^D$.
For every $\gamma'\in(0,1)$, with probability at least $1-\gamma'$, $\norm g\le\sqrt D+\sqrt{2\ln(1/\gamma')}$.
\end{fact}
\begin{proof}
The norm is $1$-Lipschitz, so Gaussian concentration \cite{BoucheronLM13} gives $\Pr[\norm g>\E\norm g+\sqrt{2\ln(1/\gamma')}]\le\gamma'$, and $\E\norm g\le\sqrt{\E\norm g^2}=\sqrt D$.
\end{proof}

For $\eps>0$ and $\delta\in(0,1)$, let $c_{\eps,\delta}$ be the smallest $c>0$ such that, for every $D$, every $\Delta_2>0$ and every $f\colon\mathcal X\to\R^D$ of $\ell_2$-sensitivity at most $\Delta_2$, releasing $f(x)+g$ with $g\sim N(0,(c\Delta_2)^2I_D)$ is $(\eps,\delta)$-DP.
It depends only on $\eps$ and $\delta$.

\begin{lemma}[Gaussian mechanism {\cite[Thm.~A.1]{DworkR14}}]\label{lem:gaussian}
Let $f\colon\mathcal X\to\R^D$ have $\ell_2$-sensitivity at most $\Delta_2$, let $\eps>0$ and $\delta\in(0,1)$, and let $\sigma=c_{\eps,\delta}\Delta_2$.
The algorithm that releases $f(x)+g$, where $g\sim N(0,\sigma^2I_D)$, is $(\eps,\delta)$-DP, and $c_{\eps,\delta}\le\sqrt{2\ln(1.25/\delta)}/\eps$ if $\eps\in(0,1)$.
Moreover, for every set of $D_0$ coordinates and every $\gamma'\in(0,1)$, with probability at least $1-\gamma'$ the restriction $g_0$ of $g$ to these coordinates satisfies $\norm{g_0}\le\sigma\bigl(\sqrt{D_0}+\sqrt{2\ln(1/\gamma')}\bigr)$.
\end{lemma}
\begin{proof}
Privacy holds by the definition of $c_{\eps,\delta}$, and the bound on $c_{\eps,\delta}$ is \cite[Thm.~A.1]{DworkR14}.
The tail bound is \cref{fact:gaussconc} for the standard Gaussian vector $g_0/\sigma$ in $\R^{D_0}$.
\end{proof}

\paragraph{Exponential mechanism.}
Let $\mathcal V$ be a nonempty finite set of possible outputs.
The sensitivity of a score function $q\colon\mathcal X\times\mathcal V\to\R$ is
\[
    \sup_{x\simeq x',\,v\in\mathcal V}|q(x,v)-q(x',v)|.
\]
For a score function $q$ of sensitivity at most $1$ and $\eps>0$, we write $\operatorname{EM}_{\eps}(x,\mathcal V,q)$ for the exponential mechanism, which samples $v\in\mathcal V$ with probability proportional to $\exp(\eps q(x,v)/2)$.

\begin{lemma}[Exponential mechanism \cite{DBLP:conf/focs/McSherryT07}]\label{lem:exponential}
For a score function $q$ of sensitivity at most $1$, $\operatorname{EM}_{\eps}$ is $\eps$-DP.
Moreover, for every $\gamma'\in(0,1)$, with probability at least $1-\gamma'$, its output $v$ satisfies
\[
    q(x,v)\ge\max_{v'\in\mathcal V}q(x,v')-\frac{2}{\eps}\ln\frac{|\mathcal V|}{\gamma'}.
\]
\end{lemma}

\paragraph{One-sided DP and subsampling.}

\begin{definition}[One-sided DP \cite{KotsogiannisDHMM20}]\label{def:add-dp}
Let $\eps\ge0$.
A randomized algorithm $\mathcal M$ on finite multisets is \emph{$\eps$-add-DP} if, for every pair of multisets $X,X'$ such that $X$ is obtained by adding one item to $X'$, and every measurable set $\mathcal O$ of outputs,
\[
    \Pr[\mathcal M(X)\in\mathcal O]\le e^\eps\Pr[\mathcal M(X')\in\mathcal O].
\]
\end{definition}

\begin{lemma}[{\cite[Cor.~3.2]{GhaziKKMS24}}]\label{lem:onesided-subsampling}
Let $\mathcal M$ be an $(\ln 2)$-add-DP algorithm and let $\eps>0$.
The algorithm that independently retains each item of its input with probability $p=1-e^{-\eps}$ and runs $\mathcal M$ on the resulting multiset is $\eps$-DP with respect to addition and removal of an item.
\end{lemma}

\paragraph{Continual observation.}
Under \emph{continual observation} \cite{DworkNPR10,ChanSS11}, an algorithm produces an output at every step, and must satisfy \Cref{def:dp} for neighboring streams $X\simeq X'$, with the full transcript of outputs as its output.
We refer to such algorithms as \emph{continual} for short.

\paragraph{Interactive mechanisms and adaptive privacy.} An \emph{interactive mechanism} $\mathcal M$ runs for a bounded number of rounds; in every round it receives a query and releases an answer, and the \emph{transcript} is the sequence of answers.
A neighbor relation $\Rel$ is now a symmetric set of pairs of query sequences.
In our setting, the queries are the updates of a stream, and the pairs of neighboring streams $X\simeq X'$ of a class $\calS$ form such a neighbor relation.
Since the outputs of a streaming algorithm may influence the later updates, privacy is defined through a game against an adversary that chooses each query after seeing the earlier answers \cite{Jain23,HSV24}.

\begin{definition}[Adaptive privacy]\label{def:adaptive}
For an adversary $\mathcal B$, an interactive mechanism $\mathcal M$, a neighbor relation $\Rel$ and $b\in\{0,1\}$, the game $\GameB_b(\mathcal B,\mathcal M)$ runs as follows: in every round, $\mathcal B$ outputs, as a function of the transcript so far, a pair of queries $(q^0,q^1)$; $\mathcal M$ receives $q^b$, and its answer is appended to the transcript.
$\mathcal B$ is \emph{valid} if on every transcript the two induced query sequences form a pair of $\Rel$.
$\mathcal M$ is \emph{$(\eps,\delta)$-DP with respect to $\Rel$ against adaptive adversaries} if for every valid $\mathcal B$ and every measurable set $\mathcal O$ of transcripts,
\[\Pr[\GameB_0(\mathcal B,\mathcal M)\in\mathcal O]\le e^\eps\Pr[\GameB_1(\mathcal B,\mathcal M)\in\mathcal O]+\delta.\]
\end{definition}

As an adversary may ignore the transcript, this implies \cref{def:dp} for every fixed pair of neighboring query sequences, with the transcript as output.
We use the following two standard facts.
\begin{fact}[Fixing randomness]\label{fact:fixrand}
Let an interactive mechanism $\mathcal M$ draw part $\rho$ of its randomness at the start, independently of everything else, and let $\mathcal M_\rho$ be $\mathcal M$ with $\rho$ fixed.
If, for every value of $\rho$, $\mathcal M_\rho$ satisfies the inequality of \cref{def:adaptive} for every deterministic valid adversary, then $\mathcal M$ is $(\eps,\delta)$-DP with respect to $\Rel$ against adaptive adversaries.
\end{fact}
\begin{proof}
An adversary may draw its own randomness at the start, independently of $\mathcal M$, and fixing it gives a deterministic valid adversary \cite[Lem.~11.1]{HSV24}.
So for every valid adversary, the law of the transcript is a mixture, over the randomness of the adversary and over $\rho$, of its laws for deterministic valid adversaries and $\mathcal M_\rho$, and both sides of the inequality of \cref{def:adaptive} are linear in this law.
\end{proof}

\begin{fact}[Postprocessing {\cite[Lem.~2.16]{HSV24}}]\label{fact:postproc}
If an interactive mechanism $\mathcal M$ is $(\eps,\delta)$-DP with respect to $\Rel$ against adaptive adversaries, then so is every mechanism whose answer in each round is a function of the transcript of $\mathcal M$ so far and of randomness independent of the input.
\end{fact}

\paragraph{Composition.}\label{sec:composition}
The algorithms we design are the composition of multiple private mechanisms.
Specifically, each of our algorithms reads the stream, runs interactive sub-mechanisms, and computes everything it releases from their answers; that is, it is an \emph{interactive postprocessing} of its sub-mechanisms~\cite{HSV24}.
We rely on two composition results from~\cite{HSV24}; theorem numbers refer to the full version of their paper (arXiv:2411.03299v4).
There, our interactive mechanisms are called \emph{continual mechanisms}, and neighbors are specified by \emph{verification functions}, which check every prefix of the query pairs and halt the interaction at the first violation.
We use the function that accepts a prefix if it extends to a pair of $\Rel$ (cf.~\cite[Rem.~7.1]{HSV24}); it gives the same notion of privacy as \cref{def:adaptive}, since a halted interaction is a truncation of one with a valid adversary.
We also count two identical query sequences as neighbors under every relation; this does not change the privacy guarantee, as the two games of \cref{def:adaptive} agree on runs in which the two query sequences are identical.

In a \emph{concurrent composition}, an adversary creates interactive mechanisms over time and interleaves queries to them, choosing each query after seeing all earlier answers.

\begin{theorem}[Concurrent composition, {\cite[Thms.~4.10 and~4.12]{HSV24}}]\label{thm:concurrent}
Let $\eps_1,\dots,\eps_r>0$ and $\delta_1,\dots,\delta_r\in[0,1]$.
Consider an adversary that, over time and in any order, creates some of $r$ interactive mechanisms $\mathcal M_1,\dots,\mathcal M_r$ with countable output sets, where $\mathcal M_i$ is $(\eps_i,\delta_i)$-DP with respect to $\Rel_i$ against adaptive adversaries, and $\mathcal M_i$ and $\Rel_i$ may depend on the answers before its creation.
It interleaves pairs of queries to the created mechanisms, choosing each as a function of all answers so far, such that on every transcript the query pairs sent to $\mathcal M_i$ lie in $\Rel_i$.
\begin{enumerate}[label=(\alph*)]
\item The joint transcripts satisfy the inequality of \cref{def:adaptive} with $(\sum_i\eps_i,\sum_i\delta_i)$.
\item If $\eps_i=\eps_0$ and $\delta_i=\delta_0$ for $i\le s$, then for every $\delta'\in(0,1)$ they satisfy it with
\[\Bigl(s\eps_0(e^{\eps_0}-1)+\eps_0\sqrt{2s\ln(1/\delta')}+\sum_{i>s}\eps_i,\ \delta'+s\delta_0+\sum_{i>s}\delta_i\Bigr).\]
\end{enumerate}
\end{theorem}

Concurrent composition satisfies the bounds of the adaptive composition of non-interactive mechanisms with the same privacy parameters~\cite{HSV24}; part (b) is the advanced composition theorem \cite[Thm.~3.20]{DworkR14} for the first $s$ mechanisms, followed by part (a).

Finally, such an algorithm costs no privacy of its own, as long as it decides what to do and what to release from the answers of its sub-mechanisms alone.

\begin{theorem}[Interactive postprocessing, {\cite[Thm.~6.1 and Cor.~6.6]{HSV24}}]\label{thm:glue}
Let a mechanism consist of a deterministic algorithm that interacts with the adversary on one side and creates and queries sub-mechanisms (with countable output sets) on the other, such that
\begin{enumerate}[label=(\roman*)]
\item whether the algorithm next answers the adversary, creates a sub-mechanism or queries one, and which one, depends only on the answers of the sub-mechanisms so far,
\item its messages to the adversary depend only on these answers, and
\item if the adversary's query pairs lie in $\Rel$, then for every sequence of answers of the sub-mechanisms, the same in both executions, the query pairs that the algorithm sends to them meet the hypotheses of \cref{thm:concurrent}, and these give $(\eps,\delta)$.
\end{enumerate}
Then the mechanism is $(\eps,\delta)$-DP with respect to $\Rel$ against adaptive adversaries.
\end{theorem}
In the terms of \cite{HSV24}, the algorithm is a deterministic interactive post-processing mechanism composed with the concurrent composition of its sub-mechanisms, and conditions (i), (ii) and (iii) are their destination, response and $f\to f'$ properties.
Unlike in \cref{fact:postproc}, the algorithm does not only postprocess answers: it also computes the queries to its sub-mechanisms from the input.
By \cref{fact:fixrand}, it may also use randomness drawn at the start, independently of the input.

\subsection{Private running sums}\label{sec:runsum}

Our algorithms maintain running sums $S_t=\sum_{s\le t}v_s$ of streams of increments $v_t\in\R^D$, such as the number of live items in a group or the sum of their positions.
We release them with the binary tree mechanism~\cite{DworkNPR10,ChanSS11}, which we recall here.
The ideas are routine and appear in the wider literature on private continual counting~\cite{DworkNPR10,ChanSS11,HenzingerUU23,AnderssonJS26,DvijothamMP0T24,DenisovMRST22}, and we claim no novelty in \Cref{lem:tree}.
We state its privacy in terms of how much the node sums of two inputs differ, and bound this difference where we use it, in \Cref{lem:accurate}.

\paragraph{The binary tree.}\label{sec:tree}
Let $\cT$ be the binary tree on $[1,n]$ with all right children removed (a Fenwick tree), so that $|\cT|=n$.
We index every node by the largest step it covers, the step at which it completes: node $t\in[n]$ covers $\calI(t)=[t-2^{\nu_2(t)}+1,t]$, where $2^{\nu_2(t)}$ is the largest power of $2$ that divides $t$; for example, $\calI(12)=[9,12]$ and $\calI(7)=[7,7]$.
For $t\in[n]$, let $\cT(t)$ be the set of nodes in the decomposition of $[1,t]$, and let $L_n=\lfloor\log_2n\rfloor+1$.

\begin{fact}[Tree decompositions]\label{fact:tree}
For every $t\in[n]$, the intervals $\calI(t')$, $t'\in\cT(t)$, partition $[1,t]$, and $|\cT(t)|\le L_n$.
Every $s\in[n]$ lies in at most $L_n$ intervals $\calI(t)$, $t\in\cT$.
\end{fact}

\paragraph{The binary tree mechanism.}
The binary tree mechanism releases a noisy sum of every node of $\cT$ when the node completes, and estimates $S_t$ by the sum $\hat S_t$ of the noisy sums of the nodes in $\cT(t)$, which partition $[1,t]$.\footnote{The error of the binary tree mechanism is asymptotically optimal for both pure and approximate DP continual counting~\cite{HenzingerUU23,BairaktariDL26,HarrisonL26}, but its leading constant is not~\cite{HenzingerUU23,ArkhipovK26}. We use it for its simplicity and computational efficiency.}

In matrix form, let $V\in\R^{n\times D}$ have rows $v_t$, so that the running sums are the rows of $AV$ for the lower-triangular all-ones matrix $A\in\{0,1\}^{n\times n}$.
Let $R\in\{0,1\}^{n\times n}$ have $R_{t,s}=1$ if and only if $s\in \calI(t)$, so that $RV$ holds the node sums, and let $L\in\{0,1\}^{n\times n}$ have $L_{t,t'}=1$ if and only if $t'\in\cT(t)$.
Both are lower-triangular and $LR=A$, so the binary tree mechanism is the matrix factorization mechanism~\cite{LiMHMR15} for $A=LR$, applied to each of the $D$ coordinates: it computes
\[L(RV+Z)=AV+LZ,\]
whose row $t$ estimates $S_t$ at step $t$.
For two inputs $V^0$ and $V^1$, the rows of $R(V^0-V^1)$ are the differences of their node sums, and we call the $\ell_p$-norm $\norm{R(V^0-V^1)}_p$ of all its entries their \emph{node-sum distance} in $\ell_p$.
Given a bound $s_p$ on it, the entries of $Z\in\R^{n\times D}$ are i.i.d., with
\begin{align*}
    &Z_{t,j}\sim\Lap(\varrho), & \varrho&=s_1/\eps & &\text{(pure DP)},\\
    &Z_{t,j}\sim N(0,\sigma^2), & \sigma&=c_{\eps,\delta}\,s_2 & &\text{(approximate DP)}.
\end{align*}
Finally, the mechanism rounds every coordinate of row $t$ to the nearest point of $\eta\mathbb Z$, where the spacing $\eta$ is the noise scale, $\varrho$ or $\sigma$, and releases the rounded row as its estimate $\hat S_t$ at step $t$.
Rounding reduces the accuracy, but simplifies our use of composition results (\Cref{sec:composition}), which require countable outputs.
The next lemma gives the guarantees with Gaussian noise, and \cref{rem:treepure} those with Laplace noise.

\begin{lemma}[Discretized running sum]\label{lem:tree}
Let $s_2>0$, and consider the mechanism with Gaussian noise.
\begin{enumerate}[label=(\alph*)]
\item \emph{Privacy.} It is $(\eps,\delta)$-DP against adaptive adversaries, with respect to pairs of inputs at node-sum distance at most $s_2$ in $\ell_2$.
\item \emph{Error.} For every step $t$, every set of $D_0\le D$ coordinates and every $\gamma'\in(0,1)$, with probability at least $1-\gamma'$, even if the input is chosen adaptively, the error $\hat S_t-S_t$ on these coordinates has norm at most
\begin{equation}\label{eq:alpha2}
    2\sigma\sqrt{L_n}\Bigl(\sqrt{D_0}+\sqrt{\ln(1/\gamma')}\Bigr)=O\Bigl(\frac{s_2\sqrt{\log(1/\delta)}}{\eps}\,\sqrt{\log n}\,\Bigl(\sqrt{D_0}+\sqrt{\log\tfrac1{\gamma'}}\Bigr)\Bigr).
\end{equation}
\item \emph{Time and space.} It takes time $O(DL_n)$ per step and space $O(DL_n)$.
\end{enumerate}
\end{lemma}

\begin{remark}[Pure DP]\label{rem:treepure}
With Laplace noise, the mechanism is $\eps$-DP against adaptive adversaries, with respect to pairs of inputs at node-sum distance at most $s_1$ in $\ell_1$, and the error in (b) is at most
\begin{equation}\label{eq:alpha1}
    \sqrt{D_0}\,L_n\varrho\ln\frac{2L_nD_0}{\gamma'}=O\Bigl(\frac{s_1}{\eps}\sqrt{D_0}\,\log n\,\log\frac{D_0\log n}{\gamma'}\Bigr).
\end{equation}
\end{remark}

\paragraph{Bounding the node-sum distance.}
Node sums telescope: if $h_t=\sum_{t'\le t}(v^0_{t'}-v^1_{t'})$ is the difference of the two running sums at step $t$, the node sums on $[t_1,t_2]$ differ by $h_{t_2}-h_{t_1-1}$, which is zero unless $h$ changes within $[t_1,t_2]$.\footnote{The same observation has been used before, e.g., in~\cite{JainKRSS23,AnderssonJS26}.}
By \cref{fact:tree}, a step at which $h$ changes lies in at most $L_n$ nodes.
For example, if the sums count live items and the inputs differ in one item, inserted at step $a$ and deleted at step $b$, then $h$ changes only at $a$ and $b$, so at most $2L_n$ node sums differ, each by $1$, and the node-sum distance is at most $2L_n$ in $\ell_1$ and $\sqrt{2L_n}$ in $\ell_2$.
\Cref{lem:accurate} applies the same count to the statistics of groups, to which an item contributes in several running sums over time.

\begin{proof}[Proof of \cref{lem:tree} and \cref{rem:treepure}]
\emph{Privacy.} By assumption, the $\ell_1$-sensitivity of $RV$ is at most $s_1$, and its $\ell_2$-sensitivity at most $s_2$.
For fixed inputs, \cref{lem:laplace,lem:gaussian} show that releasing $RV+Z$ is private.
Since $R$ is lower-triangular, row $t$ of $RV+Z$ depends only on $v_1,\dots,v_t$, and the guarantee extends to adaptively chosen inputs: for Laplace noise because every pure DP mechanism in the continual release model is also pure DP against adaptive adversaries, with the same $\eps$ \cite[Prop.~2.1]{DenisovMRST22}, and for Gaussian noise by \cite[Thm.~2.1]{DenisovMRST22}.
As $L$ is lower-triangular, the rounded row $t$ of $L(RV+Z)$ is a function of the first $t$ rows of $RV+Z$, so the released estimates are a postprocessing (\cref{fact:postproc}).

\emph{Error.} Before rounding, the error is the sum of the noise of the at most $L_n$ nodes in $\cT(t)$ (\cref{fact:tree}).
As it is a function of the noise alone, the bounds hold for adaptive inputs.
Rounding moves every coordinate by at most $\eta/2$, so it adds at most $\eta\sqrt{D_0}/2$ on $D_0$ coordinates.
With Gaussian noise, the error before rounding is distributed as $N(0,|\cT(t)|\sigma^2I_D)$, so by \cref{fact:gaussconc} its restriction to the $D_0$ coordinates has norm at most $\sigma\sqrt{L_n}(\sqrt{D_0}+\sqrt{2\ln(1/\gamma')})$ with probability at least $1-\gamma'$; adding $\sigma\sqrt{D_0}/2$ gives \eqref{eq:alpha2}, as $L_n\ge1$.
With Laplace noise, by \cref{lem:laplace} and a union bound, the at most $L_nD_0$ Laplace variables involved are at most $\varrho\ln(L_nD_0/\gamma')$ in absolute value with probability at least $1-\gamma'$; adding $\varrho\sqrt{D_0}/2$ gives \eqref{eq:alpha1}, as $\frac12\le\ln2$.
The $O$-forms follow from $\sigma=c_{\eps,\delta}s_2$, $c_{\eps,\delta}\le\sqrt{2\ln(1.25/\delta)}/\eps$ (\cref{lem:gaussian}), $\varrho=s_1/\eps$ and $L_n=O(\log n)$.

\emph{Time and space.} The mechanism stores the noisy sums of the nodes in $\cT(t)$ and the partial sums of the nodes that contain $t$ but have not completed, at most $L_n$ of each by \cref{fact:tree}.
At step $t$ it adds $v_t$ to the partial sums, adds noise to the sum of node $t$, which completes, replaces the nodes of $\cT(t-1)$ inside $\calI(t)$ by $t$, and rounds the $D$ coordinates of the estimate.
\end{proof}

Later sections use the mechanism only through \cref{lem:tree} and \cref{rem:treepure}.
 \section{Implementation and running time of subset-robust cover}
\label{sec:cover-time-details}

\begin{proof}[Proof of the running-time guarantee of \cref{thm:subset-robust-cover}]
The exponential mechanism in \cref{alg:tmc} samples from the entire grid $\mathcal N_j$ and $\STOP$. To perform this sampling, we need only explicitly maintain the grid points with positive scores.
We adapt the implementation of \cite{NguyenCX21} to identify these grid points, maintain their scores, and sample from the exponential mechanism efficiently.

\paragraph{Identifying grid points with positive scores.}
Recall that at scale $j$, the grid is $\mathcal N_j=s_j\Z^d\cap U$, where $s_j=hr_j/\sqrt d$, and selecting a grid point $v$ covers all points $x$ for which $g_j(x)\in \Ball(v,(1+2h)r_j)$.
At the beginning of each scale, we group the uncovered points according to their rounded positions.
For each occupied grid cell, we store the number of uncovered points in the cell and their original positions.
To compute the scores of the grid points, it suffices to identify, for every occupied cell, all grid points that cover it.

Let $y\in\mathcal N_j$ be the grid point corresponding to an occupied cell.
Every grid point $v$ that covers this cell can be written as $v=y+s_ja$ for some $a\in\Z^d$ satisfying
\[
    s_j\norm{a}\le(1+2h)r_j
    \quad\Longleftrightarrow\quad
    \norm{a}\le\frac{(1+2h)\sqrt d}{h}.
\]
By the Cauchy--Schwarz inequality, every such $a$ satisfies
\[
    \norm{a}_1\le\sqrt d\norm{a}
    \le\frac{(1+2h)d}{h}.
\]
Let $B=\lfloor(1+2h)d/h\rfloor$.
The number of integer vectors $a\in\Z^d$ with $\norm{a}_1\le B$ is at most
\[
    2^d\binom{B+d}{d}
    \le\left(\frac{2e(B+d)}{d}\right)^d
    \le K^d,
\]
for a sufficiently large $K=O(1/h)$.
Here, the binomial coefficient counts the number of ways to assign nonnegative integer values to the $d$ coordinates of $a$ such that their sum is at most $B$, and the factor $2^d$ accounts for their signs.

We can enumerate these integer vectors coordinate by coordinate, maintaining the sum of the absolute values of the coordinates assigned so far, and assigning values to the next coordinate without exceeding the budget $B$.
For each enumerated vector, we check whether it satisfies the required Euclidean norm bound.
The total time to enumerate and filter these vectors is $O(dK^d)$.

Note that the set of offsets satisfying the Euclidean norm bound depends neither on the scale $j$ nor on the grid point $y$.
Thus, we need to compute this set only once, and can reuse it for all occupied cells at all scales.
For every occupied cell with corresponding grid point $y$, we enumerate the points $v=y+s_ja$ for these offsets, discarding those outside $U$.
This gives all grid points covering the cell in time $O(dK^d)$ per occupied cell.

\paragraph{Computing and maintaining the scores.}
At each scale, we maintain the \emph{incidence} between occupied grid cells and the grid points that cover them.
Since there are at most $|S|$ occupied cells, each of which is covered by at most $K^d$ grid points, there are at most $|S|K^d$ such incidences.

We store the grid points with positive scores in a balanced search tree.
For each occupied cell, we enumerate the grid points that cover it as described above, and increment the score of each such grid point by the number of uncovered points in the cell.
This computes the initial scores of all grid points with positive coverage.

For each occupied cell, we maintain a list of the grid points covering it, and for each grid point with positive score, we maintain a list of the occupied cells that it covers.

When a grid point $v$ is selected, all uncovered points in the occupied cells covered by $v$ are removed.
For each such cell, we visit all the grid points covering it and decrement their scores by the number of points removed from the cell.
We then remove the cell and all its incidences from the data structure.
If the score of a grid point becomes zero, we remove it from the search tree.
If a selected grid point is not stored in the tree, it has score zero and covers no uncovered points.

Since covered points are permanently removed, each incidence is processed only once when it is created and at most once more when the corresponding cell is removed.
Thus, at each scale, the total number of operations on the search tree required to compute and maintain the scores is $O(|S|K^d)$.

\paragraph{Sampling from the exponential mechanism.}
Recall that the exponential mechanism in \cref{alg:tmc} uses privacy parameter $2\ln 2$, and hence samples a grid point $v$ with weight $2^{q_j(Q,v)}$ and $\STOP$ with weight $2^{\tau_j}$.
To sample from this distribution without explicitly maintaining all the grid points, we use the observation that the weight of each grid point can be written as
\[
    2^{q_j(Q,v)}=1+\left(2^{q_j(Q,v)}-1\right).
\]
Thus, every grid point has a baseline weight of $1$, and only the grid points of positive score have additional weight.

For each grid point $v$ stored in the search tree, we maintain its additional weight $2^{q_j(Q,v)}-1$.
We augment the search tree by storing at each node the sum of the additional weights of the grid points in its subtree.
This allows us to sample a grid point with probability proportional to its additional weight by traversing the tree from its root, and also to update these weights efficiently whenever scores change.

Let
\[
    m_j=\left(2\left\lfloor\frac{1}{2s_j}\right\rfloor+1\right)^d
\]
be the number of lattice points in the cube $s_j\Z^d\cap[-1/2,1/2]^d$ containing $\mathcal N_j$.
To implement a draw from the exponential mechanism, we choose among the following three cases with probabilities proportional to
\[
    m_j,\qquad
    \sum_{v\in\mathcal N_j:q_j(Q,v)>0}
        \left(2^{q_j(Q,v)}-1\right),
    \qquad 2^{\tau_j},
\]
respectively.
\begin{enumerate}
    \item Sample a lattice point uniformly from $s_j\Z^d\cap[-1/2,1/2]^d$ by sampling each coordinate independently.
    If the sampled point lies outside $U$, reject it and repeat the entire draw.
    Otherwise, return the sampled point.
    \item Sample a grid point from the search tree with probability proportional to its additional weight $2^{q_j(Q,v)}-1$, and return it.
    \item Return $\STOP$.
\end{enumerate}

To see that this implements the exponential mechanism, note that every grid point in $\mathcal N_j$ receives weight $1$ from the first case.
Additionally, every grid point with positive score receives weight $2^{q_j(Q,v)}-1$ from the second case.
Thus, conditioned on acceptance, every grid point $v\in\mathcal N_j$ has weight $2^{q_j(Q,v)}$, and $\STOP$ has weight $2^{\tau_j}$, as required.

Rejection can occur only in the first case.
By the choice of the parameters, we have
\[
    m_j\le M\le 2^\Delta\le 2^{\tau_j}.
\]
Consequently, the probability of choosing the first case is at most $1/2$, and hence the probability of rejection is at most $1/2$.
Each draw from the exponential mechanism therefore requires at most two attempts in expectation.

\paragraph{Running time.}
At each scale, grouping the uncovered points according to their rounded positions can be done using a balanced search tree.
Enumerating the grid points covering each occupied cell takes time $O(dK^d)$ per cell.
The search tree of grid points with positive scores contains at most $|S|K^d$ grid points at any time, and hence has height
\[
    O(\log(1+|S|K^d))=O_h(d+\log n).
\]
Since comparing two grid points takes $O(d)$ time, inserting, removing or updating a grid point in the search tree takes time $O_h(d(d+\log n))$, including updating the sums of the additional weights stored in the tree.

The scores are integers between $0$ and $|S|$, so all possible additional weights can be computed in advance in $O(|S|)$ arithmetic operations by successively computing powers of $2$.
Thus, computing the additional weight corresponding to a new score takes constant time.

As there are at most $|S|K^d$ incidences at each scale, and each incidence is processed at most twice, the total time required to construct the data structure and maintain the scores over the course of a single scale is
\[
    O_h(|S|K^d d(d+\log n)).
\]
This bound also accounts for grouping the uncovered points according to their rounded positions.

Each attempt to sample from the exponential mechanism takes time $O_h(d(d+\log n))$, including locating the sampled grid point in the search tree.
As each draw requires at most two attempts in expectation, the expected time per draw is also $O_h(d(d+\log n))$.

There are $L+1$ scales, and the total number of draws from the exponential mechanism across all scales is at most $V_{\max}+L$.
Computing the set of offsets requires an additional $O(dK^d)$ time, which is incurred only if $S$ is nonempty.
Thus, including the time required to construct the sample $S$ from $P$, the total expected running time is
\[
    O_h\left(
        \left(|P|K^d(L+1)+V_{\max}+L\right)
        d(d+\log n)
    \right).
\]
Using $L+1=O_{z,\alpha_c}(\log(n))$ and $K=O(1/h)=O(z/\alpha_c)$, we obtain the claimed running time of
\[
    O_{z,\alpha_c}\left(
        (|P|K^d+V_{\max})d(d+\log n)\log n
    \right).\qedhere
\]
\end{proof} \section{Stable groupings and bicriteria clustering}\label{sec:core}
Our goal is a private continual algorithm that, after receiving each update $u_t$ at step $t$, releases $k$ centers whose cost approximates $\opt^{k,z}_{X_t}$.
One approach proceeds as follows.
Assume we have access to a continual $(\eps, \delta)$-DP algorithm $\calM$ that, after receiving $u_t$, outputs a bicriteria solution $C^t = (c_1^t, \dots, c_N^t)$ that is an $(\Omega, \psi)$-approximation for $X_t$.
We call $\calM$ a \emph{continual bicriteria clustering}.
Then, if we could privately estimate the number of points in $X_t$ closest to each center,
\begin{equation*}
    n_\ell^t = \bigl\vert\bigl\{ x\in X_t : \ell = \argmin_{\ell'\in[N]} \| c_{\ell'}^t - x \| \bigr\} \bigr\vert,
\end{equation*}
by $\hat{n}_\ell^t$ within an additive error of $e$, then, with the Voronoi cells of the centers as groups (\Cref{def:summary}),
\begin{equation*}
    \tilde{X}^t = \bigl\{ (\max\{0,\hat{n}_\ell^t\}, c_\ell^t) : \ell \in [N]\bigr\}\qquad\text{is an}\qquad(N,e, \Omega\,\opt^{k,z}_{X_t} + \psi)\text{-summary}.
\end{equation*}
Hence, if we run any non-private $(k,z)$-clustering algorithm $\Anp$ with approximation ratio $w$ on $\tilde{X}^t$, then its output is a private solution with cost at most
\begin{equation}\label{eq:nice-cost}
    O_z\bigl( w\,(\Omega\,\opt_{X_t}^{k,z} + \psi + N e)\bigr),
\end{equation}
by \cref{lem:summarycost}(b).
In particular, if $Ne + \psi = \tilde{O}(k \sqrt{d})$ and $\Omega = O_z(1)$, then we achieve our target error.

As written, however, this approach suffers from a potential flaw: it is not clear how to guarantee that the error bound
\begin{equation*}
    \vert \hat{n}_\ell^t - n_\ell^t \vert \leq e
\end{equation*}
holds for a small $e$.
Since $\calM$ is allowed to change its $N$ centers arbitrarily from one step to the next, a point $x_i$ can have many different closest centers over its lifetime.
So even though every point is inserted and deleted at most once, its closest center can potentially change $\Theta(n)$ times, and so produce $\Theta(n)$ updates to the counts.
As a result, standard techniques for tracking the counts (e.g., via \Cref{lem:tree}) would only guarantee $e=\mathrm{poly}(n)$.
This renders the corresponding error guarantee in \cref{eq:nice-cost} trivial.

The core idea of the approach is however sound.
The flaw is that the Voronoi cells change whenever the centers do, and we fix that in two steps.
\Cref{sec:groups} shows that the size of groups (and more general bounded statistics) can be tracked with low error as long as every item joins few groups over its lifetime.
\Cref{sec:sobs} then asks $\calM$ to come with such groups, and requires its clustering cost to hold with respect to them.

\subsection{Counting over stable groupings}\label{sec:groups}

Abstractly, a group is a bag of items defined over a time interval.
It opens with some items, items join and leave over time, and eventually it closes (never to re-open).
A public rule decides which groups are open and which items they hold.
The size of a single group can then be tracked by an ordinary continual counter, and we think of every group as having its own counter, started when the group opens.
An item affects only the counters of the groups it joins, so if each item (including those in neighboring streams) is guaranteed to join few groups, then small noise should suffice to hide its presence.
Nothing here is special to counts: the same holds for the sum over a group of any bounded function of its members, fixed when the group opens, such as their distance to a point.
This extends the generalized summation of \cite{TourHS24}, which sums such functions over a fixed data-independent family of sets over $U$, to groups that change over time in a data-dependent way.

\paragraph{Rounds and public inputs.}
We count in \emph{rounds} $r=1,\dots,R$: the steps of a stream, and any rounds with update $\bot$ that an algorithm adds, for instance to recompute within a step.
So the updates of the rounds form a stream $X$ of length $R$ in $\mathcal S$; we write $x_i$ for the position of item $i$, $\alive{r}$ for the items alive after round $r$, and $X_r$ for the multiset of their positions.
Besides its update $u_r$, round $r$ carries a \emph{public input} $a_r$ from a fixed countable set $\mathbb A$.
We write $a=(a_1,\dots,a_R)\in\mathbb A^R$ for the public inputs and $a_{\le r}=(a_1,\dots,a_r)$ for those up to round $r$, and call $(X,a)$ a \emph{round sequence}; as queries to an interactive mechanism, its rounds are the pairs $(u_r,a_r)$, and the first also carries the initial multiset $X_0$.
Round sequences $(X,a)$ and $(X',a')$ are \emph{neighboring} if $X\simeq X'$ are in $\mathcal S$ and $a=a'$.
In our uses, $a_r$ consists of the private releases made in round $r$ before the group statistics, whose privacy is accounted for when they are composed (\Cref{thm:glue}), so requiring $a=a'$ is safe.
We work with the following object.

\begin{definition}[Grouping]\label{def:groups}
    A \emph{grouping} with at most $N$ open groups consists of maps $\mathcal G^r$ and $\pi^r$, for $r\in[R]$, such that for every sequence $a\in\mathbb A^R$ of public inputs and every round $r$:
    \begin{enumerate}[label=(\roman*)]
        \item $\mathcal G^r(a_{\le r})\subset\{1,2,\dots\}$ is a set of at most $N$ \emph{open groups};
        \item if $\ell\in\mathcal G^s(a_{\le s})\cap\mathcal G^r(a_{\le r})$ and $s<r'<r$, then $\ell\in\mathcal G^{r'}(a_{\le r'})$;
        \item $\pi^r(a_{\le r};i,x)\in\mathcal G^r(a_{\le r})$ for every $x\in U$ and every label $i$ of an item that is alive after round $r$ in some stream of $\mathcal S$.
    \end{enumerate}
    The \emph{members} of $\ell\in\mathcal G^r(a_{\le r})$ are the items $i\in\alive{r}$ with $\pi^r(a_{\le r};i,x_i)=\ell$, and $E^r_\ell$ is the multiset of their positions.
\end{definition}
Group $\ell$ opens in round $r_\ell=\min\{r:\ell\in\mathcal G^r(a_{\le r})\}$; by (ii), a closed group never reopens, and by (iii), the open groups partition $X_r$.
Which groups are open and the group of every item are public, as functions of the public inputs and of the label and position of the item, and we write $\mathcal G^r$ and $\pi^r(i,x)$ when $a$ is clear.
An object is \emph{fixed when $\ell$ opens} if it is a function of $a_{\le r_\ell}$ and $\ell$.
For example, a mechanism that recomputes a set of points may, at every recomputation, close all its groups and open one per new point, holding the live items nearest to it.
As every move of an item changes the statistics below, the grouping should move items only rarely.

\begin{definition}[Stable grouping]\label{def:onlinepart}
    Let $q\ge1$ be an integer.
    A grouping is \emph{$q$-stable} if for every sequence $a\in\mathbb A^R$ of public inputs, every label $i$ and every position $x\in U$, $\pi^r(a_{\le r};i,x)\ne\pi^{r-1}(a_{\le r-1};i,x)$ for at most $q-1$ rounds $r$ at which both are defined.
\end{definition}
So on every round sequence, every item joins at most $q$ groups while it is alive.

A \emph{query} in dimension $D$ gives every group $\ell$ a function $f_\ell\colon U\to\R^D$ with $\norm{f_\ell(x)}\le1$, fixed when $\ell$ opens.
The \emph{statistic} of $\ell\in\mathcal G^r$ after round $r$ is
\begin{equation}\label{eq:part-stat}
    F^r_\ell=\sum_{x\in E^r_\ell}f_\ell(x),
\end{equation}
which changes only when items join or leave $\ell$.
Estimates $\hat F^r_\ell$ are \emph{$e$-accurate} if $\norm{\hat F^r_\ell-F^r_\ell}\le e$ for all $r\in[R]$ and $\ell\in\mathcal G^r$.

We track these statistics using one large binary tree mechanism (\Cref{lem:tree}), with one $D$-dimensional block for each of the at most $NR$ groups that open, maintaining a sum over increments in $\R^{NRD}$.
Its noise is independent across blocks, so each group in effect has its own counter, and as the noise of a block can be drawn when its group opens, only the at most $N$ open groups need to be stored.
Only the privacy analysis is joint over the counters, and it reduces to a sensitivity argument.\footnote{Alternatively one could start a fresh counter per group and compose them with \Cref{thm:concurrent}. Charging an item only for the counters it joins requires extra care, and for $\delta > 0$ advanced composition costs an extra $\sqrt{\log(1/\delta)}$ factor.}

\begin{lemma}[Counting over a stable grouping]\label{lem:accurate}
    Let $q\ge1$, consider a $q$-stable grouping with at most $N$ open groups for a class $\mathcal S$ of streams with at most $R$ rounds, and a query in dimension $D$.
    There is a mechanism with discrete outputs that receives the update and the public input of every round, and after round $r$ releases an estimate $\hat F^r_\ell$ for every $\ell\in\mathcal G^r$ such that:
    \begin{enumerate}[label=(\alph*)]
        \item \emph{Privacy.} It is $(\eps,\delta)$-DP against adaptive adversaries, with respect to neighboring round sequences.
        \item \emph{Accuracy.} Its estimates are $\serr{D}$-accurate with probability at least $1-\gamma$, also when the updates and public inputs are chosen adaptively, for
        \begin{equation}\label{eq:serr}
            \serr{D}=2\sqrt2\,c_{\eps,\delta}\sqrt{q}\,L_R\Bigl(\sqrt D+\sqrt{\ln(NR^2/\gamma)}\Bigr)=O\Bigl(\frac{\sqrt{q\log(1/\delta)}}{\eps}\,\log R\,\Bigl(\sqrt D+\sqrt{\log\tfrac{RN}{\gamma}}\Bigr)\Bigr),
        \end{equation}
        where $c_{\eps,\delta}\le\sqrt{2\ln(1.25/\delta)}/\eps$ is the constant of \Cref{lem:gaussian} and $L_R=\lfloor\log_2R\rfloor+1$.
        \item \emph{Time and space.} Besides computing the joins and leaves of every round and the values of $f_\ell$ at them, it takes time $O(NDL_R)$ per round plus $O(D)$ per join and leave, and space $O(NDL_R)$.
    \end{enumerate}
\end{lemma}
\begin{proof}
    At most $N$ groups are open after each round, so at most $NR$ groups ever open; the mechanism gives them the blocks $1,2,\dots$ in the order in which they open, ties broken by number, a function of the public inputs.
    Let $F^r\in\R^{NRD}$ hold in the block of every group $\ell$ its statistic $F^r_\ell$ while $\ell$ is open and $0$ otherwise, with $F^0=0$.
    The mechanism runs the binary tree mechanism of \Cref{lem:tree}, with $R$ in place of $n$, in dimension $NRD$ on the increments $F^r-F^{r-1}$, with $s_2=\sqrt{2qL_R}$, and releases the block of $\ell$ of its estimate after round $r$ as $\hat F^r_\ell$, for every $\ell\in\mathcal G^r$.
    The block of $\ell$ is zero until $\ell$ opens, and then receives $f_\ell(x_i)$ whenever an item $i$ joins $\ell$ and its negation whenever a member leaves, so it is a continual counter for $\ell$, started when $\ell$ opens.

    \emph{Privacy.}
    The open groups, their functions $f_\ell$ and the group of every item are functions of the public inputs and of the label and position of the item, so the increments of round $r$ are functions of the updates and the public inputs up to round $r$.
    An adversary against our mechanism thus induces one against the running sum, which in round $r$ sends the pair of increments computed from its pair of queries, and both games produce the same transcripts.
    It remains to show that on every transcript the two sequences of increments are at node-sum distance at most $s_2$ in $\ell_2$.
    Let $i^*$ be the label in which the neighbors differ.
    As the public inputs agree, the same groups are open under both neighbors, with the same functions, and every other item is alive at the same rounds and a member of the same groups.
    So the two values of $F^r$ differ by the contribution $h_r$ of $i^*$, which is $f_\ell(x_{i^*})$ in the block of $\ell$ if $i^*$ is alive after round $r$ and a member of $\ell$, and $0$ otherwise.
    The block of $\ell$ in $h_r$ thus changes only when $i^*$ joins or leaves $\ell$, and it takes only the values $0$ and $f_\ell(x_{i^*})$, of norm at most $1$.
    As the grouping is $q$-stable, $i^*$ joins at most $q$ groups while it is alive, and it leaves a group at most once per join, so there are at most $2q$ such changes.
    By the telescoping of node sums and \cref{fact:tree}, each changes one block in at most $L_R$ node sums, by at most $1$ in norm, so the node-sum distance is at most $\sqrt{2qL_R}=s_2$.
    \Cref{lem:tree}(a) now gives privacy, and the outputs lie on the grid of \Cref{lem:tree}.

    \emph{Accuracy.}
    The noise scale is $\sigma=c_{\eps,\delta}s_2=\sqrt2\,c_{\eps,\delta}\sqrt{qL_R}$.
    By \Cref{lem:tree}(b) with $D_0=D$ and $\gamma'=\gamma/(NR^2)$, which holds although the increments may depend on earlier estimates, the error in a fixed block after round $r$ exceeds $2\sigma\sqrt{L_R}(\sqrt D+\sqrt{\ln(NR^2/\gamma)})=\serr{D}$ with probability at most $\gamma/(NR^2)$.
    A union bound over the $NR^2$ pairs of a round (totalling $R$) and a block (totalling $NR$) gives accuracy.
    The $O$-form is that of \eqref{eq:alpha2} with $s_2=\sqrt{2qL_R}$, as $\ln(NR^2/\gamma)\le2\ln(RN/\gamma)$.

    \emph{Time and space.}
    The block of $\ell$ is released only while $\ell$ is open.
    Until $\ell$ opens, the block is zero, so the state that the mechanism of \Cref{lem:tree} keeps for it after round $r_\ell-1$ consists of zero partial sums and the noise of the at most $L_R$ nodes in $\cT(r_\ell-1)$ (\cref{fact:tree}).
    This noise enters no release before round $r_\ell$, so drawing it when $\ell$ opens, in time $O(DL_R)$, does not change the distribution of the transcripts.
    After $\ell$ closes, its block is never released again and is dropped.
    So only the blocks of the at most $N$ open groups are kept, each taking time $O(DL_R)$ per round, including its start, and space $O(DL_R)$ by \Cref{lem:tree}(c), and forming the increment of a block takes time $O(D)$ per join or leave of its group.
\end{proof}

\begin{remark}[Pure DP]\label{rem:accuratepure}
    Let $\Delta_1=2\sup_{\ell,x}\norm{f_\ell(x)}_1$, which is at most $2\sqrt D$.
    The same count bounds the node-sum distance in $\ell_1$ by $s_1=qL_R\Delta_1$.
    With Laplace noise, the mechanism is then $\eps$-DP, and by \Cref{rem:treepure} its estimates are $\serr{D}$-accurate for
    \[\serr{D}=\frac{q\Delta_1}{\eps}\sqrt D\,L_R^2\ln\frac{2L_RDNR^2}{\gamma}=O\Bigl(\frac{q\Delta_1}{\eps}\sqrt D\,\log^2R\,\log\frac{RND}{\gamma}\Bigr).\]
    The time and space of \Cref{lem:accurate}(c) are unchanged.
\end{remark}

\paragraph{Counts, sums and costs.}
The \emph{count} $n^r_\ell=|E^r_\ell|$ and the \emph{sum} $S^r_\ell\in\R^d$ of an open group $\ell$ are its statistics for $f_\ell(x)=1$ and $f_\ell(x)=x$.
Given a point $c_\ell\in U$ fixed when $\ell$ opens, such as its center in \Cref{sec:sobs}, the \emph{cost} $\Win^r_\ell=\cost^z_{E^r_\ell}(c_\ell)$ of $\ell$ is its statistic for $f_\ell(x)=\norm{x-c_\ell}^z$.
These are queries, as $U$ has diameter $1$ and $\norm{x}\le\frac12$ on $U$.

\begin{corollary}[Group statistics]\label{cor:queries}
    Consider a $q$-stable grouping for a class $\mathcal S$ of streams, with at most $N\le n^{O(1)}$ open groups and $R\le n^{O(1)}$ rounds.
    For a query in dimension $D$, the mechanisms of \Cref{lem:accurate} and \Cref{rem:accuratepure} release its statistics $\serr{D}$-accurately with probability at least $1-\gamma$, where
    \begin{equation*}
        \serr{D}=\tilde O\Bigl(\frac{\sqrt{qD\log(1/\delta)}}{\eps}\Bigr)\quad\text{for $(\eps,\delta)$-DP},\qquad\serr{D}=\tilde O\Bigl(\frac{qD}{\eps}\Bigr)\quad\text{for $\eps$-DP}.
    \end{equation*}
    In particular, counts and costs ($D=1$) are released $\serr{1}$-accurately, and sums ($D=d$) $\serr{d}$-accurately.
\end{corollary}
\begin{proof}
    Every query has $\Delta_1\le2\sqrt D$.
    Substituting this into \Cref{lem:accurate} and \Cref{rem:accuratepure}, with $\log(NR^2/\gamma)=O(\log(n/\gamma))$ and $\sqrt D+\sqrt{\log(n/\gamma)}=\tilde O(\sqrt D)$, gives the bounds.
\end{proof}
Later sections use group statistics only through the names $\serr{D}$ of their accuracies, so their bounds hold for both kinds of privacy; the final theorems substitute the values.

Nothing in \Cref{lem:accurate} refers to clustering: the public inputs can be anything, as long as the groups they induce are stable.
We use it in two ways.
First, to read a clustering off a stable continual bicriteria clustering, whose outputs decide the groups (\Cref{sec:sobs}).
Second, inside our algorithms: the deletion-only algorithm of \Cref{sec:deletion-only} recomputes a cover at most $\beta$ times, each time closing all groups and opening one group for each point of the new cover, holding the live items nearest to it, and tracks the counts and costs of these groups to decide when to recompute.
There the public inputs depend on the estimates themselves, and the rounds include the recomputations within a step; the grouping is $\beta$-stable all the same, as an item joins one group per recomputation, and their number is capped.

\subsection{Stable continual bicriteria clustering}\label{sec:sobs}

We now require more structure from $\calM$: a grouping whose public inputs are the answers of $\calM$, with a \emph{center} $c_\ell\in U$ for every group $\ell$, fixed when $\ell$ opens.
Every live item is then served by the center of its group, and a change of center is a change of group.
This center need not be the closest one; it suffices that the partition of $X_t$ into groups has small within-group cost (\Cref{def:summary}).
We thus trade off the \emph{optimality of the partition} against \emph{how often items change group}.

\begin{definition}[Stable continual bicriteria clustering]\label{def:sobs}
    Let $\Omega\ge1$, $\psi\ge0$ and $\gamma\in(0,1)$.
    A \emph{$q$-stable continual bicriteria clustering} for $\mathcal S$ with $N$ groups, cost $(\Omega,\psi)$ and failure probability $\gamma$ is an interactive mechanism $\mathcal M$ on streams in $\mathcal S$, with answers in a countable set $\mathbb A$, together with a grouping with at most $N$ open groups whose rounds are the steps and whose public input $a_t$ is the answer of $\calM$ at step $t$, such that:
    \begin{enumerate}[label=(\arabic*)]
        \item \emph{Centers.} Every group $\ell$ has a center $c_\ell\in U$, fixed when $\ell$ opens.
        \item \emph{Stability.} The grouping is $q$-stable.
        \item \emph{Cost.} For every oblivious stream in $\mathcal S$, with probability at least $1-\gamma$, at every step $t$ the \emph{within-group cost} is
        \begin{equation*}
            \Win^t:=\sum_{\ell\in\mathcal G^t}\cost^z_{E^t_\ell}(c_\ell)\le\Omega\,\opt^{k,z}_{X_t}+\psi.
        \end{equation*}
    \end{enumerate}
    It is \emph{$(\eps,\delta)$-DP} if $\mathcal M$ is, with respect to item-level neighbors in $\mathcal S$, against adaptive adversaries.
\end{definition}
After every step $t$, the centers of the open groups are a function of the transcript of $\calM$, and whenever the event of (3) holds, they are an $(\Omega,\psi)$-approximation (\Cref{def:approx}), as every item is at least as close to its nearest such center as to the center of its group; the converse fails.

\paragraph{Reading off a clustering.}
Release the group counts of $\calM$ by \Cref{cor:queries}, with the outputs of $\calM$ as public inputs.
Whenever the event of (3) holds and the counts are $\serr{1}$-accurate, at every step $t$ the groups $E^t_\ell$, $\ell\in\mathcal G^t$, with their centers as representatives and the weights $\max\{0,\hat n^t_\ell\}$, form an $(N,\serr{1},\Omega\,\opt^{k,z}_{X_t}+\psi)$-summary of $X_t$.
So \cref{lem:summarycost}(b) bounds the cost of $\Anp$ run on it by \eqref{eq:nice-cost} with $e=\serr{1}$, which carries out the approach from the beginning of the section.

We will now work towards constructing algorithms implementing \Cref{def:sobs} with small within-group cost $\Win^t$ and polylogarithmic stability $q$.
 \section{Deletion-only stable bicriteria clustering}\label{sec:deletion-only}
In this section, we give an algorithm for deletion-only stable bicriteria clustering using the subset-robust cover discussed in \cref{sec:cover}. Here, we give a high-level intuition of the algorithm, then in \cref{sec:del-result} we state the algorithm and the main theorem (\cref{thm:deletion-only}) of this section formally, and in the next subsections we prove the guarantees of \cref{thm:deletion-only}.

\paragraph{High-level idea.} Let $P$ be the initial multiset of items in the input. First, recall that if we have an overestimate $G$ of $\opt^{k,z}_P$, we can get a subset-robust cover $\calC$ of $P$ (as explained in \cref{sec:cover}). Now, observe that, from properties of \cref{def:cover}, as long as $G$ is a ``good'' estimate of $\opt^{k,z}_X$ where $X\subseteq P$ is the set of currently live items of $P$, the cover $\calC$ gives us a good bicriteria solution for $X$ as well since $\eta G$ will absorb in $\Ad\opt^{k,z}_X$. To be more precise, if $G\leq \alpha\opt^{k,z}_X$, then $\Ad\opt^{k,z}_X+\eta G\leq (\Ad+\alpha\eta)\opt^{k,z}_X$. Therefore, intuitively, the algorithm does the following: Calculate the overestimate $G$, and then build the cover $\calC$ by feeding $G$ and the set of live points to the cover algorithm. Then, we keep an up-to-date private estimate $\estopt$ of $\opt^{k,z}_X$ until it gets significantly smaller than $G$, i.e., roughly smaller than $\frac{G}{2}$ (the \emph{trigger}). Now, as long as the trigger condition is met, we rebuild: update $G$ to $\frac{G}{2}$, and update $\calC$ by calling the cover algorithm on the current $X$. Note that we can stop the rebuilds for $G\leq1$ since in that case the term $\eta G$ could be absorbed by the additive error; so, we rebuild at most logarithmic many times. Thus, we can use the guarantees of the cover algorithm with logarithmic scaling of the privacy parameters. The only remaining part is maintaining the private estimate $\estopt$. To this end, for every Voronoi cell of the cover $\calC$, we use two private sum subroutines to maintain the following: (1) the count of the live items lying in this cell (let $\hat{n}_\calC$ be the vector of these private counts), and (2) the cost of assigning the live items of this cell to its corresponding center in $\calC$ (let $\hat{\calW}_\calC$ be the vector of these costs). Then, we obtain the estimate $\estopt$ by summing the following: (1) clustering cost of the weighted input $(\calC,\hat{n}_\calC)$ using a non-private clustering algorithm (this is private since it is a post-processing of $\calC$ and $\hat{n}_\calC$ which are both private) and (2) sum of the costs $\hat{\calW}_\calC$.  

\subsection{Result}\label{sec:del-result}
First, we explain different parts of the algorithm and state it as a pseudo-code in \cref{alg:delonly}.
\paragraph{Builds.} Let $\calA$ be the cover algorithm. The algorithm starts with a public upper bound $G_0=\max(1,s2^{-z})$ where $s$ is the public upper bound on the number of items in the input.  Let $R$ be the lexicographically first $V_{\max}$ points of $\calA(X_{t_0},G)$, where $t_0$ is the first time step. Every build closes all open groups and opens one group for each point of $R$, with that point as its center (\cref{def:groups}); we write $c_j$ for the $j$-th point of $R$ in lexicographic order, and index the groups of the current build by $j\in[|R|]$. The group assignment $\pi$ gives a label with position $x$ the group of the point of $R$ nearest to $x$, ties broken towards the smaller $j$, so the groups are the Voronoi cells of $R$, with their centers as representatives in the sense of \cref{def:summary}. As $0\in R$ (\cref{thm:subset-robust-cover}), at least one group is open.
Formally, the grouping reads only the covers in the public inputs: the $b$-th cover, for $b\le\beta$, closes all groups and opens group $(b-1)V_{\max}+j$ for its $j$-th point, later covers are ignored, and if the first public input carries no cover, the first cover is $\{0\}$.
The grouping of \cref{def:sobs}, whose public input at a step is the answer of the algorithm at that step, reads the covers released at the steps in the same way.

\paragraph{Data structure.} For every open group $j$, we maintain private versions of (1) its count $n_j$, and (2) its within-group cost $\Win_j=\sum_{x\in E_j}\|x-c_j\|^z$, the cost of its members to its center.
We maintain private estimates $\hat n_j$ and $\hat\Win_j$ of these group counts and costs using \cref{lem:accurate}, for the queries $1$ and $\norm{x-c_j}^z$, with one counter per group, started when the group opens. An item joins a group at the first build and at every rebuild, and at no other time, hence at most $\beta$ groups.
In each step, the counters receive the deletion, if any, and release the noisy statistics $\hat n_j$ and $\hat\Win_j$ of all open groups. Note that these are only used for the trigger.

\paragraph{Trigger.} We form the weighted summary $\widetilde X=\{(c_j,\max\{0,\hat n_j\})\,|\,j\in[|R|]\}$, for the groups and representatives stated earlier. We compute $\widehat C=\calA_{\textrm{np}}(\widetilde X)$. Now using this, and the $\hat\Win_j$'s, motivated by \cref{fact:power} with $\theta=1$, calculate the estimate 
$$\estopt_t=2^{z-1}\left(\cost_{\widetilde X}^z(\widehat C)+\sum_{j=1}^{|R|}\hat\Win_j\right)+2^z|R|e_1,$$ where $e_1$ is the error bound defined in \cref{cor:queries} and the term $2^z|R|e_1$ is added to make $\estopt_t$ an overestimate w.h.p: whenever the counts and costs are $e_1$-accurate, the first bound of \cref{cor:summarycost} gives
$$
\opt_{X_t}^{k,z} \le \cost_{X_t}^z(\widehat C)\le \estopt_t.
$$
While $G>1$ and $\estopt_t<G/2$, we set $G\leftarrow\max\{1,G/2\}$, rebuild the cover on the live points, and recompute the summary and estimate. Since each rebuild halves the guess until it reaches $1$, the total number of builds is at most $\beta=\max\{1,\lceil\log_2 G_0\rceil+1\}$, which since $G_0=\max(1,s2^{-z})$ where $s$ is a publicly known upper bound on the size of the initial set, for inputs with at most $2^\ell$ items (as in \cref{sec:fd-bicriteria}), $\beta$ would be $\max(1, \lceil\ell-z\rceil+1)$ 

\begin{algorithm}[htbp]
\caption{\textsc{DelOnly}: deletion-only stable bicriteria clustering}
\label{alg:delonly}
\begin{algorithmic}[1]
\Require initial multiset $P$ of at most $s$ items; at most $n$
updates $\bot$ or $\del(i)$; a subset-robust cover $\mathcal A$;
privacy parameters $\eps,\delta$ and failure probability $\gamma$
\State $G\gets\max\{1,s2^{-z}\}$;
       $\beta\gets 1+\lceil\log_2 G\rceil$
\State Initialize two private group-statistics mechanisms
       for counts and within-group costs, with parameters specified below.

\Procedure{Build}{}
  \State $R\gets$ the at most $V_{\max}$ lexicographically first
         points of $\mathcal A(\{x_i:i\text{ alive}\},G)$,
         using fresh randomness; release $R$
         \label{line:cover}
  \State Write $R=\{c_1,\ldots,c_{|R|}\}$ in lexicographic order.
  \State Close all open groups, and open group $j$ with center $c_j$ for every $j\in[|R|]$.
  \State Each live item joins the group of its nearest point:
         $\pi(i)\gets\arg\min_{j\in[|R|]}\|x_i-c_j\|$, ties to the smaller $j$
         \label{line:assign}
  \State Start the counters of the new groups in both private sums;
         receive $\hat n_j,\hat\Win_j$.
\EndProcedure

\Procedure{Trigger}{}
  \Loop
    \State $\tilde X\gets
           \{(c_j,\max\{0,\hat n_j\}):j\in[|R|]\}$;
           $\hat C\gets\Anp(\tilde X)$
    \State $\displaystyle
           \estopt_t\gets
           2^{z-1}\left(
             \cost_{\tilde X}^z(\hat C)
             +\sum_{j=1}^{|R|}\hat\Win_j
           \right)+2^z|R|e_1$
    \If{$G=1$ or $\estopt_t\ge G/2$}
      \State \textbf{break}
    \EndIf
    \State $G\gets\max\{1,G/2\}$; \Call{Build}{}
           \label{line:rebuild}
  \EndLoop
\EndProcedure

\State \Call{Build}{}; \Call{Trigger}{};
       release the centers of the open groups.
\For{each update}
  \State Delete the specified item if it is alive.
  \State Update both private sums;
         receive $\hat n_j,\hat\Win_j$.
         \label{line:update}
  \State \Call{Trigger}{};
         release the centers of the open groups.
         \label{line:release}
\EndFor
\end{algorithmic}
\end{algorithm}

\paragraph{Privacy and accuracy parameters.}
Each cover call uses privacy
\[
\left(
  \frac{\eps}
       {\min\{2\beta,\,4\sqrt{2\beta\ln(4/\delta)}\}},
  \frac{\delta}{4\beta}
\right)
\]
and failure probability $\gamma/(2\beta(n+1)^2)$.
Each of the two private sums uses privacy
$(\eps/4,\delta/4)$ and failure probability $\gamma/4$.
Let $e_1$ be their common accuracy bound from \cref{lem:accurate},
with at most $n+\beta+1$ rounds, at most $V_{\max}$ open groups and $q=\beta$.
Thus, with probability at least $1-\gamma/2$, both
\[
|\hat n_j-n_j|\le e_1
\qquad\text{and}\qquad
|\hat\Win_j-\Win_j|\le e_1
\]
hold for every open group after every round.

\begin{theorem}[Deletion-only stable bicriteria clustering]
\label{thm:deletion-only}
Let $\eps,\gamma\in(0,1)$ and $\delta\in(0,\frac12)$.
Let $\Anp$ be a weighted $w$-approximation non-private clustering algorithm, and let
$\mathcal A$ be a subset-robust cover with parameters
$\Ad,\eta,\Gamma,V_{\max}$ at the privacy and failure levels
specified above. Further assume that for every fixed $G$, $\mathcal A(\cdot,G)$ has countable output range.
Set
$
c_z=2^{z-1}(1+2^{z-1}w),
$
and assume $2c_z\eta<1$ and $\Ad\geq1$.
Then \cref{alg:delonly} has the following guarantees.
\begin{enumerate}[label=\arabic*]
\item \emph{Privacy.}
The algorithm is $(\eps,\delta)$-DP with respect to
item-level neighboring deletion-only streams, against
adaptive adversaries.

\item \emph{Stable bicriteria clustering.}
The algorithm is a deletion-only stable bicriteria clustering
with $V_{\max}$ groups, stability $\beta$, cost $(\Omega,\psi)$,
and failure probability $\gamma$, where
\[
\Omega=\frac{\Ad+2c_z\eta}{1-2c_z\eta},
\qquad
\psi=
\frac{\Gamma+2^z\eta(w+3)V_{\max}e_1}
     {1-2c_z\eta}
+\eta.
\]

\item \emph{Running time.}
Over $t_{\mathrm{end}}$ updates, the algorithm makes at most
$\beta$ cover calls, each on at most $|P|$ points, and at most
$t_{\mathrm{end}}+\beta$ calls to $\Anp$, each on at most
$V_{\max}$ weighted points in $\R^d$.
Counting the selection and ordering of the retained candidates as part of the cover calls, the remaining running time is
\[
O\!\left(\beta |P|V_{\max}d
+(t_{\mathrm{end}}+\beta)V_{\max}(kd+\log n)\right).
\]
\end{enumerate}
\end{theorem}

\paragraph{Pure privacy.}
For $(\eps,0)$-DP, use an $\eps/(2\beta)$-DP cover at each
build and two $\eps/4$-DP sums with Laplace noise.
The same utility statement holds with the corresponding
cover parameters and accuracy bound $e_1$ from \cref{rem:accuratepure}.

\subsection{Privacy}\label{sec:privacy}
We prove privacy by composing the at most $\beta$ private cover
calls with the two private sums, using \cref{thm:concurrent,thm:glue}. 

By \cref{fact:fixrand}, we fix the coins of $\Anp$, if any.
The algorithm is then a deterministic interactive postprocessing of at most $\beta$
cover calls and the two private sums, all of which produce countable outputs. The order of the calls,
the guesses ($G$), and all released outputs depend only on previous answers, so conditions (i) and (ii) of
\cref{thm:glue} hold.

To verify condition (iii), fix neighboring deletion-only streams
and a common transcript. The rebuild times and the value of $G$
at each rebuild are determined by the transcript and therefore
agree in both executions. The multisets passed to the cover
differ by at most the distinguished item, so each cover call
has its stated privacy guarantee. Each private sum receives neighboring round sequences: the updates, with $\bot$ at the rebuild rounds, are neighboring deletion-only streams, and the public inputs agree, as they are part of the transcript.
The grouping is $\beta$-stable (see \emph{Stability} below), and both queries $1$ and $\norm{x-c_j}^z$ are fixed when their groups open and bounded by $1$, so \cref{lem:accurate}(a) gives
$(\eps/4,\delta/4)$-DP for each sum.

With the chosen parameters, the cover calls together are
$(\eps/2,\delta/2)$-DP by \cref{thm:concurrent}(a) or (b),
using $\delta'=\delta/4$ in (b). Composing with the two sums
and applying \cref{thm:glue} gives $(\eps,\delta)$-DP against
adaptive adversaries.

For pure privacy, \cref{rem:accuratepure} and \cref{thm:concurrent}(a)
give total privacy
$\beta\cdot\eps/(2\beta)+2\cdot\eps/4=\eps$.

\subsection{Cost and stability}
Fix an oblivious deletion-only stream. For each value $G$ in the halving sequence, draw independent cover randomness $\omega_G$ in advance, independently of the private sums. This is equivalent to fresh randomness at each build, since each value of $G$ is used at most once. Define the two following events:
\begin{itemize}
    \item $\calE_{\mathrm{sum}}$: All used private sums are $e_1$-accurate.
    \item $\calE_{\mathrm{cover}}$: For every $t'\in\{0,\ldots,n\}$ and every $G$ in the halving
sequence with $G\ge\opt^{k,z}_{X_{t'}}$, the cover
$R=\mathcal A(X_{t'},G)$ (with randomness $\omega_G$) has at most $V_{\max}$ centers
and satisfies
$$
\cost^z_{X_{t}}(R)\le\Ad\opt^{k,z}_{X_{t}}+\eta G+\Gamma
\qquad\text{for all }t'\le t\le n.
$$
\end{itemize}
\begin{lemma}\label{lem:del-good-events}
The event $\calE=\calE_{\mathrm{sum}}\cap
\calE_{\mathrm{cover}}$ has probability at least $1-\gamma$.
\end{lemma}
\begin{proof}
By \cref{lem:accurate}, each private sum fails with probability at most
$\gamma/4$, so $\Pr[\mathcal E_{\mathrm{sum}}^c]\le\gamma/2$.
There are at most $\beta(n+1)^2$ choices of $(G,t',t)$.
Since $X_t\subseteq X_{t'}$, \cref{def:cover} and a union bound give
$$
\Pr[\mathcal E_{\mathrm{cover}}^c]
\le \beta(n+1)^2\cdot\frac{\gamma}{2\beta(n+1)^2}
=\frac\gamma2.
$$
Another union bound proves the claim.
\end{proof}
For the rest of this proof, we assume that $\calE$ holds.
\begin{lemma}\label{lem:del-estimate}
At every evaluation of the trigger at step $t$,
$$
\opt^{k,z}_{X_t}\le\estopt_t
\le 4^{z-1}w\opt^{k,z}_{X_t}
   +c_z\Win(t)+2^{z-1}(w+3)V_{\max}e_1.
$$
\end{lemma}
\begin{proof}
The lower bound follows from the first bound of \cref{cor:summarycost}
and the accuracy guarantees of the statistics.
For the upper bound, note that we have $|R|\le V_{\max}$.
By the definition of $\estopt_t$ and $\calE_{\mathrm{sum}}$,
$$
\estopt_t\le
2^{z-1}\bigl(\cost^z_{\tilde X}(\hat C)+\Win(t)\bigr)
+3\cdot2^{z-1}|R| e_1\leq 2^{z-1}\bigl(\cost^z_{\tilde X}(\hat C)+\Win(t)\bigr)
+3\cdot2^{z-1}V_{\max} e_1.
$$
The approximation guarantee of $\Anp$ and
the second bound of \cref{cor:summarycost} give
$$
\cost^z_{\tilde X}(\hat C)
\le w\bigl(
2^{z-1}\opt^{k,z}_{X_t}+2^{z-1}\Win(t)+|R| e_1
\bigr).
$$
Combining the two inequalities and using
$c_z=2^{z-1}(1+2^{z-1}w)$ proves the claim.
\end{proof}

\begin{lemma}\label{lem:del-guess}
Every build at step $t$ uses $G\ge\opt^{k,z}_{X_t}$.
At the end of every step $t$,
\[
\opt^{k,z}_{X_t}\le G\le
\max\left\{1,
\frac{
2\bigl(
(4^{z-1}w+c_z\Ad)\opt^{k,z}_{X_t}
+c_z\Gamma+2^{z-1}(w+3)V_{\max}e_1
\bigr)}
{1-2c_z\eta}
\right\}.
\]
\end{lemma}
\begin{proof}
Initially, $\opt^{k,z}_P\le s2^{-z}\le G$.
Deletions cannot increase the optimum.
Whenever a rebuild occurs, \cref{lem:del-estimate} gives
\[
\opt^{k,z}_{X_t}\le\estopt_t<G/2\le\max\{1,G/2\},
\]
so the lower bound still holds.

For the upper bound, let $t'$ be the time of the last build.
Since its guess satisfies $G\ge\opt^{k,z}_{X_{t'}}$,
$\calE_{\mathrm{cover}}$ ensures that 
$
\Win(t)=\cost^z_{X_t}(R)
\le\Ad\opt^{k,z}_{X_t}+\eta G+\Gamma.
$
When the trigger stops, either $G=1$ or, by
\cref{lem:del-estimate},
$$
\frac G2\le\estopt_t
\le
(4^{z-1}w+c_z\Ad)\opt^{k,z}_{X_t}
+c_z\eta G+c_z\Gamma
+2^{z-1}(w+3)V_{\max}e_1.
$$
Rearranging gives the upper bound, since $2c_z\eta<1$.
\end{proof}
\paragraph{Accuracy.}
By $\calE_{\mathrm{cover}}$ and \cref{lem:del-guess},
\begin{align*}
\Win(t)
&\le \Ad\opt^{k,z}_{X_t}+\eta G+\Gamma\\
&\le
\frac{\Ad+2\eta4^{z-1}w}{1-2c_z\eta}\opt^{k,z}_{X_t}
+\frac{\Gamma+2^z\eta(w+3)V_{\max}e_1}{1-2c_z\eta}
+\eta\\
&\le \Omega\opt^{k,z}_{X_t}+\psi,
\end{align*}
where the second inequality uses $\max\{1,u\}\le1+u$ for
$u\ge0$, and the last uses $4^{z-1}w\le c_z$.
By \cref{lem:del-good-events}, this holds at all time steps
simultaneously with probability at least $1-\gamma$.

\paragraph{Stability.}
On every sequence of public inputs, the grouping makes at most $\beta$ builds, and every build opens at most $V_{\max}$ groups.
The group of a label $i$ with position $x$ is that of the point of the last cover nearest to $x$, so it changes only at builds, whether or not $i$ is present, hence at most $\beta-1$ times.
Thus, the grouping is $\beta$-stable with at most $V_{\max}$ open groups, at the rounds and at the steps.
On every run, the algorithm itself makes at most $\beta$ builds, since each rebuild halves $G$, with a floor of $1$, so the grouping ignores no cover.

\subsection{Running time}
As discussed previously, there are at most $\beta$ cover calls, each on at most $|P|$ points. Also since $\Anp$ is called once for each update and once for each build, it is called at most $t_{\mathrm{end}}+\beta$ times and since there are at most $V_{\max}$ centers, it is on $V_{\max}$ points. Now, we calculate the running time excluding cover and $\Anp$. By \cref{lem:accurate}(c), with $N=V_{\max}$, $D=1$ and at most $n+\beta+1$ rounds, the two private sums take time $O(V_{\max}\log n)$ at each update and each build, plus $O(d)$ per join and leave, including evaluating $\norm{x-c_j}^z$; there are at most $2|P|$ of these per build and one per deletion. Forming the summary and calculating $\estopt_t$ takes
$O(kV_{\max}d)$ time per call, apart from $\Anp$. Also, we have at most $\beta$ builds, and each one of them takes time $O(|P|V_{\max}d)$ to assign the live points to the new groups. This concludes the total running time stated in the theorem.

 \section{Fully-dynamic stable bicriteria clustering}\label{sec:fd-bicriteria}
In this section, we explain an algorithm for fully-dynamic stable bicriteria clustering using the deletion-only algorithm explained in \cref{sec:deletion-only}. First, we give a high-level description of the algorithm and its analysis here, and then in \cref{sec:fd-bic-alg} we explain the algorithm formally. This algorithm gives us the following guarantee.
\begin{theorem}[From deletion-only to fully-dynamic]\label{thm:fd}
Let $\eps\in(0,1)$, $\delta\in(0,\frac12)$, $\gamma\in(0,1)$, and $\Lb=\lceil\log_2{n}\rceil$, and let
\[\eps_1=\frac\eps{\min\bigl\{\Lb+1,\ 2\sqrt{2(\Lb+1)\ln(2/\delta)}\bigr\}},\qquad\delta_1=\frac\delta{2(\Lb+1)},\qquad\gamma_1=\frac\gamma {n}.\]
For $0\le\ell\le\Lb$ let $\mathcal D^\ell$ be an $(\eps_1,\delta_1)$-DP deletion-only stable bicriteria clustering for initial multisets of at most $2^\ell$ items, with $N_1$ groups, stability $q_\ell$, cost $(\Omega,\psi_\ell)$ and failure probability $\gamma_1$. Then, \cref{alg:fd-bic} with these instances has the following properties.
\begin{enumerate}[label=\arabic*]
\item \emph{Privacy.} It is $(\eps,\delta)$-DP with respect to item-level neighbors, against adaptive adversaries. If every $\mathcal D^\ell$ is $(\eps/(\Lb+1),0)$-DP, it is $(\eps,0)$-DP.
\item \emph{Stable bicriteria clustering.} With the grouping of \cref{sec:fd-bic-alg}, it is a stable bicriteria clustering with $(\Lb+1)N_1$ groups, stability $q=\sum_\ell q_\ell$, cost $(\Omega,\Psi)$ with $\Psi=\sum_{\ell=0}^{\Lb}\psi_\ell$, and failure probability $\gamma$.
\end{enumerate}
\end{theorem}
We prove these two guarantees in \cref{sec:fd-bic-priv,sec:fd-bic-acc}.

In \cref{alg:fd-bic}, we cut the input sequence into dyadic blocks and form a binary tree using them: For each \emph{level} $0\leq\ell\leq\Lb=\lceil\log_2{n}\rceil$, we partition the time steps into $\lceil n/{2^\ell}\rceil$ \emph{blocks} where the $m$-th one is $\{(m-1)2^\ell+1,\ldots,m2^\ell\}$. 
After each time step, we initiate an instance of the deletion-only stable bicriteria clustering algorithm of \cref{sec:deletion-only} for the largest block that finishes at that step (which exists since for each time step $t$ there is a level $0$ block that its interval is $B^0_t=[t,t]$).
Let $\calD^\ell_m$ be the deletion-only algorithm corresponding to the $m$-th block of level $\ell$. $\calD^\ell_m$ is initiated with its initial set being the items (points) that were inserted during this block and have not been deleted by the end of this block. 
At each deletion, we apply it to every running instance whose block contains the corresponding insertion. (note that each time step is contained in at most one block per level, hence at most $\Lb+1$ blocks in total.). 
Now, observe that for each time step $t$, there exists a unique partitioning of time steps $1,\ldots,t$ into maximal blocks, which gives us at most $\Lb$ blocks. At each one of the time steps we simply output the union of the bicriteria solutions of those blocks. 
For each level, we prove privacy of this data structure by arguing, as in parallel composition, that the differing item can affect the deletion-only algorithm of at most one block. The overall privacy comes from concurrent composition of the data structures across the levels.
Moreover, the stable bicriteria guarantee follows from that of the blocks of the partitioning: Size of the bicriteria solution is simply bounded by sum of the bounds over bicriteria solutions of each one of the at most $\Lb$ bicriteria solutions of the blocks, and its accuracy also follows from aggregating accuracy guarantees of all those blocks. Finally, the running time is shown by bounding the number of calls we make to the blocks deletion-only algorithms and the size of the output of each one of them. 

\subsection{The algorithm} \label{sec:fd-bic-alg}
\begin{figure}[htbp]
\centering
\includegraphics[width=0.85\linewidth]{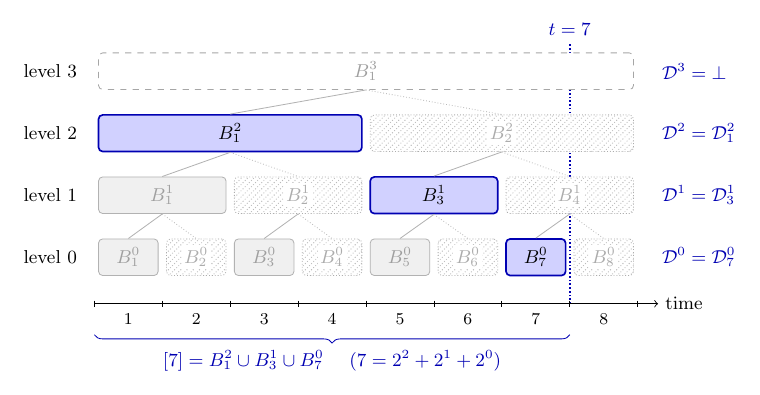}
\caption{Dyadic blocks for $n=8$, so $\Lb=3$. Level $\ell$ cuts the time steps into blocks of $2^\ell$ steps, and $B^\ell_m$ is the parent of $B^{\ell-1}_{2m-1}$ and $B^{\ell-1}_{2m}$. The state at $t=7$ is shown. The prefix $[7]$ splits into the maximal blocks $B^2_1,B^1_3,B^0_7$, one for each $1$-bit of $7$. These blocks (blue) are the only running deletion-only instances, at most one per level, and the output is the union of their solutions. Grey blocks are complete, and their instances were stopped once their parent block finished. Dashed blocks have not finished yet, so they have no instance. Hatched blocks are right children: each ends at the same step as its parent, so it is never a maximal block and is never used.}
\label{fig:tree}
\end{figure}

In this section we formally state the algorithm for stable bicriteria solution using black-boxes of deletion-only bicriteria algorithm. Let us first precisely define the terms stated in the high-level description above.
\paragraph{Blocks, levels, and tree structure} Let $B^\ell_m$ be the interval of $2^\ell$ consecutive time steps starting from $(m-1)2^\ell+1$, i.e., the $m$-th block of level $\ell$. Observe that a block ending after $n$ never completes. Let level $\ell$ be the set of all of the blocks of length $2^\ell$, i.e., $\{B^\ell_m: m\in[\lceil n/2^\ell\rceil]\}$. One might think of these blocks as a binary tree where the block $B^\ell_m$ is the parent of the two blocks $B^{\ell-1}_{2m-1}$ and $B^{\ell-1}_{2m}$ (if they exist). See \cref{fig:tree}.

Now, we are ready to describe the algorithm. First, we make an observation about partitioning every prefix of time steps into blocks. For any time step $t$ and let $\ell_1>\ell_2>\ldots>\ell_p$ be the $1$-bits of the binary representation of $t$, i.e, $t=2^{\ell_1}+\ldots+2^{\ell_p}$. Now, the prefix $[t]$ can be uniquely partitioned into $p$ blocks with at most one block per level: $[t]=[1,2^{\ell_1}]\cup[2^{\ell_1}+1, 2^{\ell_1}+2^{\ell_2}]\cup\ldots\cup[\sum_{i=1}^{p-1}2^{\ell_i}+1,\sum_{i=1}^p2^{\ell_i}=t]$. We describe the algorithm in two parts: \emph{data structure} and \emph{output}. 
 \paragraph{Data structure (naïve).} First, we describe an inefficient implementation of the data structure and then proceed with an efficient version. For each block $B^\ell_m$ we build an instance of the deletion-only algorithm called $\calD^\ell_m$. $\calD^\ell_m$ is responsible for maintaining a bicriteria solution for all items that are inserted in $B^\ell_m$ and are not deleted by the end of it. For each block $B^\ell_m$, initialize $\calD^\ell_m$ with the points that are inserted but not deleted in $B^\ell_m$. After that, whenever a deletion is made on a point that was inserted in time step $i$, apply the corresponding deletion to all deletion-only algorithms $\calD^\ell_m$ such that $i$ is in $B^\ell_m$.

\paragraph{Output.} For each time step $t$, to output a bicriteria solution for time steps in $[t]$, with partitioning $B^{\ell_1}_{m_1},\ldots,B^{\ell_p}_{m_p}$ as described above, we simply output the union of the centers of $\calD^{\ell_1}_{m_1},\ldots,\calD^{\ell_p}_{m_p}$, together with the outputs of these instances, which determine their groups: the open groups are those of these instances, numbered in the order in which they open across all instances, and an instance that stops closes its groups. A label $j\in B^{\ell_i}_{m_i}$ with position $x$, such as an item inserted at step $j$, is in the group that $\calD^{\ell_i}_{m_i}$ gives to label $j$ and position $x$.

\paragraph{Data structure (improved).} A right child finishes at the same time as its parent, so it never appears in the partition of a prefix into maximal blocks. Thus, we only start instances for left children and for the root if it finishes.
The key observation to improve this implementation is that the block $B^\ell_m$ can be one of the blocks of the partition until before the last time step of its parent block $B^{\ell+1}_{\lceil\frac{m}{2}\rceil}$. Thus, after $B^{\ell+1}_{\lceil\frac{m}{2}\rceil}$ is completed, we can erase $B^\ell_m$. This way, we can keep only at most one deletion-only algorithm for each level $\ell$ and only maintain the updates corresponding to that. Call it $\calD^\ell$.

For a pseudo-code of the algorithm, see \cref{alg:fd-bic}.

\begin{algorithm}[htbp]
\caption{\textsc{FullyDynamic}: a stable bicriteria clustering from deletion-only ones}\label{alg:fd}
\begin{algorithmic}[1]
\Require stream $X=(x_1,\dots,x_n)$; deletion-only stable bicriteria clusterings $\mathcal D^0,\dots,\mathcal D^{\Lb}$, where $\mathcal D^\ell$ takes initial multisets of at most $2^\ell$ items and has at most $N_1$ open groups. We also write $\mathcal D^\ell$ for the current instance at level $\ell$, whenever one is running.
\For{$t=1,\dots,n$}
  \State if $x_t=\ins(x)$, create the live item $t$ with position $x$; if $x_t=\del(i)$ for a live item $i$, delete $i$
  \State $B\gets$ the largest block that ends at $t$, of level $\ell$
  \State stop the instances of the blocks of levels below $\ell$, closing their groups \Comment{these blocks lie in $B$}\label{line:stop}
  \For{every other running instance $\mathcal D^{\ell'}$ corresponding to block $B'$}
    \State pass $\del(i)$ if $x_t=\del(i)$ for an item $i$ inserted in $B'$, and $\bot$ otherwise; $\mathcal D^{\ell'}$ runs its step
  \EndFor
  \State start a fresh instance of $\mathcal D^\ell$, on the live items of $B$; it runs its step $0$\label{line:start}
  \State release the outputs of the running instances; their open groups, with their centers, are the open groups of the output
\State A label $i\le t$ with position $x$, where step $i$ lies in the running block $B'$ of level $\ell'$, is in the group that $\mathcal D^{\ell'}$ gives to $i$ and $x$
  
  \label{line:fdrelease}
\EndFor
\end{algorithmic}
\label{alg:fd-bic}
\end{algorithm}

\begin{remark}[Running time]\label{rem:fd-time}
    Apart from the instances, \cref{alg:fd-bic} takes time $O(\Lb N_1)$ per step. This is because at every step it starts one instance, at most $\Lb+1$ instances run, and releases at most $(\Lb+1)N_1$ centers. 
When using the deletion-only algorithm of \cref{sec:deletion-only}, an instance at level $\ell$ makes at most $\ell+1$ builds. For each $j\ge 0$, at most $\lfloor n/2^j\rfloor$ instances start at level $j$ or higher, since each starts at a distinct time divisible by $2^j$. An instance at level \(\ell\) is counted once for each \(j=0,\ldots,\ell\), accounting for its \(\ell+1\) possible builds. Thus there are at most \(\sum_{j\ge0}\lfloor n/2^j\rfloor<2n\) builds in total.
\end{remark}

\subsection{Privacy}\label{sec:fd-bic-priv}
Observe that the output of the algorithm is a post-processing of the output of all the instances $\calD^\ell_m$ for the blocks whose instances are started; thus, we only need to show the privacy of these instances. We do this in two steps: first we show that if all instances are $(\eps_1,\delta_1)$-DP, then for every $\ell$, the collection of instances of level $\ell$ is also $(\eps_1,\delta_1)$-DP. Then, we use that to show that all of the instances together are $(\eps,\delta)$-DP. 
Fix a level $\ell$ and a deterministic adaptive adversary. Before the first insertion on which the two streams differ, the transcript has the same distribution in both executions. Fix the transcript up to before that insertion, and suppose the insertion occurs in the $m$-th block of level $\ell$. If the item is still alive when $B^\ell_m$ finishes and $\calD^\ell_m$ is initialized, its initial multisets differ only by that item, and its later updates can differ only when the item is deleted. Otherwise, the item never reaches an instance at this level. Given the same transcript, every other instance receives the same inputs in both executions. Fix the random coins of these other instances. The level transcript is then the same function of the answers of $\calD^\ell_m$ in both executions. Thus, for any event $S$ of level transcripts, the DP inequality for $\calD^\ell_m$ applies to the event that its answers produce a transcript in $S$. Averaging this inequality over the coins and the transcript before that insertion gives $(\eps_1,\delta_1)$-DP for the level. This proves the first step.
The second step follows by applying \cref{thm:concurrent} on the composition of the set of instances of levels $0,\ldots,\Lb$ ($\eps_1=\frac{\eps}{\Lb+1}$ uses the first case of \cref{thm:concurrent}, and $\eps_1=\frac{\eps}{2\sqrt{2(\Lb+1)\ln(2/\delta)}}$ uses the second case). For pure DP, the second step follows just from the first case of \cref{thm:concurrent}.

\subsection{Cost and stability}\label{sec:fd-bic-acc}
Here, we show the cost and the stability condition of stable bicriteria solution in the theorem statement.
\paragraph{Cost.} Fix an oblivious stream. 
Since exactly one deletion-only instance starts at each step, there are at most $n$ instances. A union bound gives that all their cost bounds hold with probability at least $1-n\gamma_1=1-\gamma$. 
Conditioning on that event, for every time step $t$, if the used blocks are $B_1,\ldots,B_p$ we have:
$$\Win(t)=\sum_i\Win_{B_i}(t)\leq \sum_i(\Omega\opt^{k,z}_{X_{B_i}(t)}+\psi_{\operatorname{level}(B_i)})\leq \Omega\opt^{k,z}_{X_t}+\Psi.$$
\paragraph{Stability.} At most one instance runs per level, with at most $N_1$ open groups, so at most $N_1(\Lb+1)$ groups are open. Fix the public inputs, a label $i$ and a position $x$. From step $i$ on, the group of $i$ with position $x$ is given by the instance of the running block that contains step $i$, and this block changes only when a larger block that contains it completes; then the instance of the smaller block stops and its groups close. As step $i$ lies in at most one block per level, $i$ joins groups of at most one instance per level, and by the stability of $\mathcal D^\ell$, at most $q_\ell$ groups of the instance of level $\ell$. So the grouping is $\sum_\ell q_\ell$-stable.

\section{Dimension reduction for general $z$}\label{sec:dimred}

This section proves \cref{thm:cross}, which turns a stable continual bicriteria clustering in dimension $d'=O_{z,\alpha}(\log k)$ into a continual clustering in dimension $d$, following the outline of \cref{sec:technical}.
A copy of the pipeline maps the stream to $\R^{d'}$ by a Gaussian map, runs the bicriteria clustering on the mapped stream, and lifts the clustering that it computes there back to $U$ by noisy means (\cref{sec:proj}).
This is accurate at every step at which the map is good (\cref{sec:lift}).
We run $O(\log(n/\gamma))$ copies, most of which have a good map at every step, and select one of them by letting the copies certify each other (\cref{sec:cross}).
The results hold for every algorithm meeting \cref{def:sobs}, such as that of \cref{thm:fd}, and \cref{sec:kmeans} improves the multiplicative approximation for $k$-means.

\subsection{Maps and the pipeline}\label{sec:proj}

\paragraph{Maps.}
Let $\Phi\in\R^{d'\times d}$ have i.i.d.\ $N(0,1/d')$ entries, drawn independently of the stream and of all other randomness.
For a fixed multiset, it preserves the costs of all partitions into at most $k$ parts at once with constant probability, including partitions computed from $\Phi$ itself.
\begin{lemma}[Projection of $k$-partitions {\cite[Thm.~1.3]{MakarychevMR19}}]\label{lem:mmr}
There is an absolute constant $C_{\mathrm{MMR}}>0$ such that the following holds.
Let $\alpha,\gamma_\alpha\in(0,\frac14)$ and $d'\ge C_{\mathrm{MMR}}\,z^4\alpha^{-2}\ln(k/(\alpha\gamma_\alpha))$.
For every finite multiset $X\subset\R^d$, with probability at least $1-\gamma_\alpha$ over $\Phi$, the following event $\EPart(X)$ holds: every partition of $X$ into at most $k$ parts $E_1,\dots,E_{k'}$ satisfies
\begin{equation}\label{eq:mmr}
    (1-\alpha)\sum_{i}\opt^{1,z}_{E_i}\le\sum_{i}\opt^{1,z}_{\Phi E_i}\le(1+\alpha)\sum_{i}\opt^{1,z}_{E_i}.
\end{equation}
\end{lemma}

The bicriteria clustering takes positions in $U'=\Ball_{d'}(0,\frac12)$, but $\Phi x$ need not lie in $U'$, so we rescale and clip.
For $\gamma_p\in(0,1)$, let
\begin{equation*}
    \rho=1+\sqrt{\frac{2\ln(n/\gamma_p)}{d'}},\qquad\varphi(x)=\Pi_{U'}\bigl(\Phi x/\rho\bigr)\quad\text{for }x\in U,
\end{equation*}
where $\Pi_{U'}$ is the Euclidean projection onto $U'$.
The \emph{mapped stream} $\varphi(X)$ of a stream $X$ replaces every position $x$, in the initial multiset or in an insertion, by $\varphi(x)$, and keeps the deletions.
With high probability, the clipping moves none of the points that we map, so that $\varphi$ acts on them as the linear map $\Phi/\rho$.
\begin{lemma}[Mapped points]\label{lem:mapped}
For a set $P$ of points of $U$, let $\EProj(P)$ be the event that $\norm{\Phi x}\le\rho\norm x$ for every $x\in P$.
If $P$ has at most $m$ points and is independent of $\Phi$, then $\Pr[\EProj(P)]\ge1-m\gamma_p/n$.
On $\EProj(P)$, every $x\in P$ satisfies $\varphi(x)=\Phi x/\rho$, and hence every multiset $E$ and every set $C$ of points of $P$ satisfy $\opt^{1,z}_{\varphi(E)}=\rho^{-z}\opt^{1,z}_{\Phi E}$ and $\cost^z_{\varphi(E)}(\varphi(C))=\rho^{-z}\cost^z_{\Phi E}(\Phi C)$.
\end{lemma}
It follows from Gaussian concentration (\cref{fact:gaussconc}) and a union bound over the points; we give the proof in \cref{sec:dimred-proofs}.
\citet{TourHS24}, following \cite{GhaziKM20}, use the same concentration bound to place the projected points in a ball of radius $O(\sqrt{\log(n/\gamma)})$; we divide by $\rho$ instead, so that the mapped stream lies in $U'$.
We call $\varphi$ \emph{good} for a finite multiset $X\subset U$ if every partition of $X$ into at most $k$ parts $E_1,\dots,E_{k'}$ satisfies
\begin{equation*}
    (1-\alpha)\rho^{-z}\sum_i\opt^{1,z}_{E_i}\le\sum_i\opt^{1,z}_{\varphi(E_i)}\le(1+\alpha)\rho^{-z}\sum_i\opt^{1,z}_{E_i}.
\end{equation*}
By \cref{lem:mapped}, $\varphi$ is good for $X$ on $\EPart(X)\cap\EProj(X)$, which has probability at least $1-\gamma_\alpha-|X|\gamma_p/n$ if $X$ is independent of $\Phi$.
The scale $\rho^{-z}$ is the same on both sides, so it cancels in every ratio of costs and enters the final bounds only through the additive terms.

\begin{figure}[tbp]
\centering
\begin{tikzpicture}[
  font=\footnotesize,
  >=stealth,
  ctr/.pic={\path[pic actions] (-.05,-.05)--(.05,.05) (-.05,.05)--(.05,-.05);},
  cstar/.pic={\path[pic actions] (90:.15)--(126:.065)--(162:.15)--(198:.065)--(234:.15)--(270:.065)--(306:.15)--(342:.065)--(18:.15)--(54:.065)--cycle;},
  cmean/.pic={\path[pic actions] (0,.1)--(.1,0)--(0,-.1)--(-.1,0)--cycle;},
  lev0/.style={solid},
  lev1/.style={dash pattern=on 1.6pt off 1.2pt},
]
\definecolor{fc1}{RGB}{0,114,178}
\definecolor{fc2}{RGB}{213,94,0}
\definecolor{fc3}{RGB}{0,158,115}
\colorlet{fc0}{black}
\def\figpt#1#2#3#4{\ifnum#3=0 \fill[#4] (#1,#2) circle (.8pt);\else\draw[#4,line width=.45pt,fill=white] (#1,#2) circle (1.05pt);\fi}
\def\figcells{0.62/2.78/0.36/0/1,1.30/2.08/0.32/0/1,3.05/2.92/0.34/0/2,3.42/2.15/0.30/0/2,1.32/0.72/0.34/0/3,2.38/0.86/0.33/0/3,1.06/2.62/0.34/1/1,0.48/1.82/0.28/1/1,2.86/2.32/0.32/1/2,1.86/0.52/0.32/1/3}
\def\figctrs{0.59/2.73/1/1.02/2.30,1.38/2.11/1/1.02/2.30,3.10/2.95/2/3.30/2.62,3.43/2.09/2/3.30/2.62,1.36/0.73/3/1.70/1.02,2.35/0.89/3/1.70/1.02,1.04/2.67/1/1.02/2.30,0.46/1.87/1/1.02/2.30,2.86/2.20/2/3.30/2.62,1.90/0.55/3/1.70/1.02}
\def\figpts{0.45/2.61/0/1,0.70/2.52/0/1,0.81/2.82/0/1,0.83/2.70/0/1,0.71/2.71/0/1,0.47/2.81/0/1,0.41/2.72/0/1,1.43/2.09/0/1,1.26/2.32/0/1,1.31/1.97/0/1,1.53/2.08/0/1,1.33/2.20/0/1,1.10/2.03/0/1,3.12/3.17/0/2,2.95/2.68/0/2,3.17/2.83/0/2,2.97/3.01/0/2,3.10/2.99/0/2,2.98/3.12/0/2,3.61/2.15/0/2,3.35/2.27/0/2,3.49/2.00/0/2,3.40/2.08/0/2,3.48/2.14/0/2,1.32/0.48/0/3,1.56/0.75/0/3,1.18/0.87/0/3,1.40/0.72/0/3,1.43/0.96/0/3,1.55/0.61/0/3,2.29/0.99/0/3,2.15/0.82/0/3,2.55/1.00/0/3,2.45/0.63/0/3,2.62/0.92/0/3,2.19/0.70/0/3,0.92/2.84/1/1,0.91/2.58/1/1,1.01/2.73/1/1,1.16/2.67/1/1,0.96/2.37/1/1,0.52/1.88/1/1,0.64/1.81/1/1,0.38/1.88/1/1,0.31/1.71/1/1,2.70/2.37/1/2,3.08/2.40/1/2,2.91/2.23/1/2,2.83/2.08/1/2,2.71/2.16/1/2,1.99/0.63/1/3,1.81/0.69/1/3,2.09/0.52/1/3,1.65/0.54/1/3,1.77/0.58/1/3}
\def\figcp{1.02/2.30/1,3.30/2.62/2,1.70/1.02/3}
\def\figcellsU{3.30/1.50/0.36/0.26/30/0/1,2.62/0.62/0.32/0.24/60/0/1,0.55/2.88/0.34/0.24/20/0/2,0.55/1.92/0.34/0.25/-30/0/2,2.00/3.00/0.34/0.25/0/0/3,2.95/2.90/0.32/0.25/45/0/3,2.55/1.45/0.33/0.24/-20/1/1,3.50/0.55/0.28/0.20/10/1/1,0.88/2.40/0.32/0.22/70/1/2,2.45/2.35/0.30/0.22/-30/1/3}
\def\figptsU{3.52/1.61/0/1,3.35/1.72/0/1,3.12/1.50/0/1,3.16/1.60/0/1,3.25/1.57/0/1,3.41/1.45/0/1,3.50/1.51/0/1,2.52/0.63/0/1,2.58/0.39/0/1,2.65/0.73/0/1,2.44/0.65/0/1,2.56/0.51/0/1,2.79/0.64/0/1,0.39/2.71/0/2,0.73/3.04/0/2,0.48/2.97/0/2,0.58/2.80/0/2,0.47/2.84/0/2,0.53/2.72/0/2,0.56/1.74/0/2,0.67/1.96/0/2,0.39/1.89/0/2,0.47/1.95/0/2,0.54/1.87/0/2,1.93/2.83/0/3,2.23/2.97/0/3,1.91/3.14/0/3,2.08/2.99/0/3,2.17/3.14/0/3,2.19/2.87/0/3,2.82/2.81/0/3,2.95/2.71/0/3,2.85/3.04/0/3,3.16/2.98/0/3,2.94/3.11/0/3,3.06/2.75/0/3,2.33/1.57/1/1,2.45/1.38/1/1,2.45/1.52/1/1,2.60/1.51/1/1,2.59/1.25/1/1,3.54/0.52/1/1,3.43/0.44/1/1,3.59/0.61/1/1,3.45/0.68/1/1,0.97/2.32/1/2,0.71/2.38/1/2,0.88/2.50/1/2,0.98/2.62/1/2,1.03/2.52/1/2,2.34/2.29/1/3,2.51/2.22/1/3,2.25/2.38/1/3,2.64/2.31/1/3,2.53/2.29/1/3}
\def\figmeansU{3.06/1.03/1,0.57/2.50/2,2.48/2.65/3}
\begin{scope}
  \foreach \x/\y/\r/\v/\c in \figcells {\fill[black!7] (\x,\y) circle (\r);}
  \foreach \x/\y/\r/\v/\c in \figcells {\draw[black!45,lev\v] (\x,\y) circle (\r);}
  \foreach \x/\y/\v/\c in \figpts {\figpt{\x}{\y}{\v}{black!70}}
  \foreach \x/\y/\c/\px/\py in \figctrs {\pic[draw=black,line width=.7pt] at (\x,\y) {ctr};}
  \draw[black!60] (0.31,2.96) -- (0.08,3.25) node[above,text=black,inner sep=1pt] {$\varphi(E_\ell)$};
  \draw[black!60] (0.59,2.80) -- (0.66,3.40) node[above,text=black,inner sep=1pt] {$c_\ell$};
  \node[anchor=north] at (2.1,-.15) {(a) groups $\varphi(E_\ell)$ in $U'$};
\end{scope}
\draw[->,thick,black!60] (4.05,1.75) -- node[above,text=black] {$\Anp$} (4.75,1.75);
\begin{scope}[xshift=4.8cm]
  \foreach \x/\y/\r/\v/\c in \figcells {\fill[fc\c!12] (\x,\y) circle (\r);}
  \foreach \x/\y/\r/\v/\c in \figcells {\draw[fc\c!60,lev\v] (\x,\y) circle (\r);}
  \foreach \x/\y/\v/\c in \figpts {\figpt{\x}{\y}{\v}{black!35}}
  \foreach \x/\y/\c/\px/\py in \figctrs {\draw[fc\c!70] (\x,\y) -- (\px,\py); \pic[draw=fc\c,line width=.7pt] at (\x,\y) {ctr};}
  \foreach \x/\y/\i in \figcp {\pic[fill=fc\i,draw=black,line width=.3pt] at (\x,\y) {cstar};}
  \node[text=fc1] at (0.35,1.30) {$\varphi(\bar E_1)$};
  \node[text=fc2] at (3.45,1.45) {$\varphi(\bar E_2)$};
  \node[text=fc3] at (3.05,0.40) {$\varphi(\bar E_3)$};
  \draw[black!60] (3.30,2.62) ++(.14,.06) -- (3.85,2.95) node[right,text=black,inner sep=1pt] {$c'_2$};
  \node[anchor=north] at (2.1,-.15) {(b) clusters $\varphi(\bar E_i)$ in $U'$};
\end{scope}
\draw[->,thick,black!60] (8.85,1.75) -- node[above,text=black] {lift} (9.55,1.75);
\begin{scope}[xshift=9.6cm]
  \foreach \x/\y/\a/\b/\t/\v/\c in \figcellsU {\fill[fc\c!12,rotate around={\t:(\x,\y)}] (\x,\y) ellipse ({\a} and {\b});}
  \foreach \x/\y/\a/\b/\t/\v/\c in \figcellsU {\draw[fc\c!60,lev\v,rotate around={\t:(\x,\y)}] (\x,\y) ellipse ({\a} and {\b});}
  \foreach \x/\y/\v/\c in \figptsU {\figpt{\x}{\y}{\v}{fc\c}}
  \foreach \x/\y/\i in \figmeansU {\pic[fill=fc\i,draw=black,line width=.3pt] at (\x,\y) {cmean};}
  \node[text=fc1] at (2.00,0.45) {$\bar E_1$};
  \node[text=fc2] at (0.25,1.30) {$\bar E_2$};
  \node[text=fc3] at (3.45,3.15) {$\bar E_3$};
  \draw[black!60] (0.57,2.50) ++(.08,-.09) -- (1.45,1.55) node[below,text=black,inner sep=1pt] {$\hat\mu(\bar E_2)$};
  \node[anchor=north] at (2.1,-.15) {(c) clusters $\bar E_i$ in $U$};
\end{scope}
\end{tikzpicture}
 \caption{Groups, clusters and noisy means.
(a) In $U'$, $\calM$ assigns each mapped point to a group $\varphi(E_\ell)$ with center $c_\ell$.
Groups partition the items, but the regions they span may overlap, as for the solid groups (filled points) and the dashed ones (hollow points).
(b) $\Anp$ clusters the weighted centers, and each group is assigned to the cluster of its nearest center $c'_i$.
(c) In $U$, the same items form the clusters $\bar E_i=\biguplus_{\ell\in L_i}E_\ell$, and the lift outputs their noisy means $\hat\mu(\bar E_i)$.}
\label{fig:cells}
\end{figure}
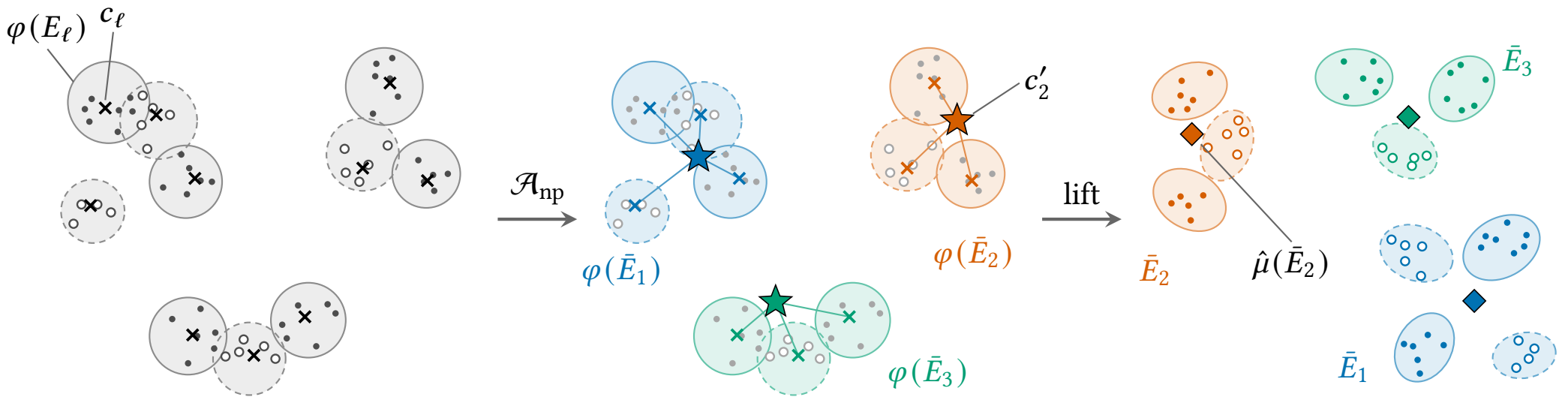

\paragraph{The pipeline.}
Let $\mathcal S$ be one of the classes of fully-dynamic, insertion-only and deletion-only streams, and let $\mathcal M$ be a $q$-stable continual bicriteria clustering for the streams of $\mathcal S$ with positions in $U'$ (\cref{def:sobs}, with $d'$ in place of $d$), with $N$ groups and cost $(\Omega,\psi)$.
A copy of the pipeline runs $\mathcal M$ on the mapped stream $\varphi(X)$, and computes the following objects after every step $t$ (\cref{fig:cells}).
We suppress the step $t$ everywhere except in $X_t$, and $\ell$ indexes groups and $i$ indexes clusters.

\emph{Groups and statistics.}
The open groups $\mathcal G$ of $\mathcal M$, at most $N$, partition the live items, and group $\ell\in\mathcal G$ has center $c_\ell\in U'$.
We write $E_\ell$ for the multiset of the \emph{original} positions of the members of $\ell$, so that $\mathcal M$ sees the group $\varphi(E_\ell)$.
Alongside $\mathcal M$, the pipeline releases a noisy count $\hat n_\ell$ and a noisy sum $\hat S_\ell\in\R^d$ of the original positions of every open group, by \cref{cor:queries}; these sums are its only statistics in dimension $d$.
We call step $t$ \emph{accurate} if the within-group cost $\Win$ of $\mathcal M$ satisfies $\Win\le\Omega\,\opt^{k,z}_{\varphi(X_t)}+\psi$ (condition (3) of \cref{def:sobs}), and every count and every sum is within $\serr{1}$ and $\serr{d}$ of its true value.

\emph{Down.}
The centers of the open groups, weighted by $\hat n^+_\ell=\max\{0,\hat n_\ell\}$, form the weighted set
\begin{equation*}
    \tilde Y=\{(\hat n^+_\ell,c_\ell):\ell\in\mathcal G\}.
\end{equation*}
When step $t$ is accurate, it is an $(N,\serr{1},\Win)$-summary of $\varphi(X_t)$, with the groups $\varphi(E_\ell)$ and the representatives $c_\ell$ (\cref{def:summary}, with $d'$ in place of $d$).
The non-private algorithm clusters it: $C'=\Anp(\tilde Y)=\{c'_1,\dots,c'_k\}\subset U'$.

\emph{Up.}
The centers $c'_i$ have no counterpart in $U$, so the lift keeps only the partition of the groups that $C'$ induces: every group is assigned to the cluster of its nearest center,
\begin{equation*}
    \sigma(\ell)=\argmin_{i\in[k]}\norm{c'_i-c_\ell},\qquad L_i=\sigma^{-1}(i),
\end{equation*}
and the \emph{clusters} $\bar E_i=\biguplus_{\ell\in L_i}E_\ell$ partition $X_t$, some possibly empty.
For a set $L\subseteq\mathcal G$ of groups, with $\bar E_L=\biguplus_{\ell\in L}E_\ell$, $\hat n_L=\sum_{\ell\in L}\hat n_\ell$ and $\hat S_L=\sum_{\ell\in L}\hat S_\ell$, the \emph{noisy mean} of $\bar E_L$ is
\begin{equation}\label{eq:noisymean}
    \hat\mu(\bar E_L)=
    \begin{cases}
        \Pi_U\bigl(\hat S_L/\hat n_L\bigr) & \text{if }\hat n_L>0,\\
        0 & \text{otherwise.}
    \end{cases}
\end{equation}
The pipeline finally outputs the noisy means of the clusters,
\begin{equation*}
    C=\{\hat\mu(\bar E_1),\dots,\hat\mu(\bar E_k)\},\qquad\text{where }\,\hat\mu(\bar E_i)=\hat\mu(\bar E_{L_i}).
\end{equation*}

\subsection{Accuracy for one step}\label{sec:lift}

We fix the map and a step $t$, and show that the output $C$ is near-optimal if step $t$ is accurate and the map is good for $X_t$.
The proof rests on two observations.
First, the clusters partition $X_t$ into at most $k$ parts.
They are computed from $\varphi$, but a good map preserves the costs of all such partitions at once, so their optimal cost is close to that of their images, which $\Anp$ keeps small.
Second, the mean of a cluster is a $2^z$-approximate center for it, for every $z$, and the noisy mean of a large cluster is close to its mean.

\paragraph{Tools.}
We compare costs through their $z$-th roots, with \cref{fact:mink} and the root forms of \cref{lem:summarycost,cor:summarycost}.
We use two elementary facts about means.
The first adds to \cite[Lem.~2.2]{TourHS24} a projection onto $U$, which keeps the noisy mean in $U$.
\begin{lemma}[Noisy means, cf.\ {\cite[Lem.~2.2]{TourHS24}}]\label{lem:noisymean}
Let a finite multiset $X\subset U$ be partitioned into groups $E_\ell$, $\ell\in\mathcal G$, for a finite index set $\mathcal G$, some possibly empty, with counts $n_\ell$ and sums $S_\ell$, and let $\hat n_\ell$ and $\hat S_\ell$ satisfy $|\hat n_\ell-n_\ell|\le e$ and $\norm{\hat S_\ell-S_\ell}\le e'$.
Then the noisy mean \eqref{eq:noisymean} of every $L\subseteq\mathcal G$ satisfies $|\bar E_L|\,\norm{\mu(\bar E_L)-\hat\mu(\bar E_L)}\le|L|(\frac32e+e')$.
\end{lemma}
\begin{proof}
Let $n_L=|\bar E_L|$, $S_L=\sum_{\ell\in L}S_\ell$, $\mu=\mu(\bar E_L)$, $\tau=\norm{\mu-\hat\mu(\bar E_L)}\le1$ and $\nu_L=|L|(\frac32e+e')$.
The errors of $\hat n_L$ and $\hat S_L$ are at most $|L|e$ and $|L|e'$.
If $n_L\le\nu_L$, the claim holds as $\tau\le1$.
Otherwise $\hat n_L\ge n_L-|L|e>0$, and as $\norm{S_L}\le n_L/2$,
\begin{equation*}
    \Bigl\lVert\frac{S_L}{n_L}-\frac{\hat S_L}{\hat n_L}\Bigr\rVert\le\frac{\norm{S_L}\,|\hat n_L-n_L|}{n_L\hat n_L}+\frac{\norm{\hat S_L-S_L}}{\hat n_L}\le\frac{\nu_L-|L|e}{n_L-|L|e}.
\end{equation*}
Projecting onto $U$ does not increase the distance to $\mu\in U$, so
\begin{equation*}
    n_L\tau \leq n_L(\nu_L-|L|e)/(n_L-|L|e) \leq \nu_L,
\end{equation*}
where the last step is $\nu_L\cdot|L|e\le n_L\cdot|L|e$.
\end{proof}
\begin{fact}[The mean as a center {\cite[Lem.~2.3]{TourHS24}}]\label{fact:meancenter}
Every finite multiset $E\subset U$ and every $c\in U$ satisfy
\begin{equation*}
    |E|\,\norm{\mu(E)-c}^z\le\cost^z_E(c)\qquad\text{and}\qquad\cost^z_E(\mu(E))\le2^z\opt^{1,z}_E.
\end{equation*}
\end{fact}
\begin{proof}
Both are trivial if $E$ is empty.
Otherwise, as $\mu(E)-c$ is the mean of the vectors $x-c$ over $x\in E$, the first is Jensen's inequality for the convex function $\norm{\cdot}^z$.
For an optimal center $c^*\in U$, \cref{fact:mink} and the first give $\cost^z_E(\mu(E))^{1/z}\le\cost^z_E(c^*)^{1/z}+\bigl(|E|\norm{\mu(E)-c^*}^z\bigr)^{1/z}\leq 2\,\cost^z_E(c^*)^{1/z}$.
\end{proof}

\paragraph{The one-step guarantee.}
The guarantee is in root form, which the selection of \cref{sec:cross} uses; roughly, $\cost^z_{X_t}(C)$ is at most $2^{O(z)}w\Omega\,\opt^{k,z}_{X_t}$ plus additive terms.
\begin{lemma}[One step]\label{lem:onestep}
If step $t$ is accurate and $\varphi$ is good for $X_t$, then, with $\chi=\frac{1+\alpha}{1-\alpha}$, $\bar\rho=\rho(1-\alpha)^{-1/z}$, $\kappa=\psi^{1/z}+(N\serr{1})^{1/z}$ and $\nu=\frac32\serr{1}+\serr{d}$,
\begin{equation*}
    \cost^z_{X_t}(C)^{1/z}\le2\bigl(\chi\opt^{k,z}_{X_t}\bigr)^{1/z}\bigl(w^{1/z}+(1+w^{1/z})\Omega^{1/z}\bigr)+2(1+w^{1/z})\bar\rho\kappa+(N\nu)^{1/z}.
\end{equation*}
\end{lemma}
\begin{proof}
Let $Y=\varphi(X_t)$.
We first bound the optimal cost of the mapped clusters.
As step $t$ is accurate, $\tilde Y$ is an $(N,\serr{1},\Win)$-summary of $Y$ with $\Win\le\Omega\,\opt^{k,z}_Y+\psi$, and hence $\Win^{1/z}\le(\Omega\opt^{k,z}_Y)^{1/z}+\psi^{1/z}$ by \cref{fact:mink}.
As $c'_{\sigma(\ell)}$ is a point of $C'$ nearest to the representative $c_\ell$, the mapped clusters $\varphi(\bar E_i)$ are the induced clusters of the $w$-approximate solution $C'$ in \cref{lem:summarycost}(b), which gives
\begin{align*}
    \Bigl(\sum_i\opt^{1,z}_{\varphi(\bar E_i)}\Bigr)^{1/z}&\le\bigl(w\opt^{k,z}_Y\bigr)^{1/z}+(1+w^{1/z})\bigl(\Win^{1/z}+(N\serr{1})^{1/z}\bigr)\\
    &\le\bigl(\opt^{k,z}_Y\bigr)^{1/z}\bigl(w^{1/z}+(1+w^{1/z})\Omega^{1/z}\bigr)+(1+w^{1/z})\kappa.
\end{align*}
We next compare with $U$.
As $\varphi$ is good for $X_t$, its definition applied to the clusters of an optimal solution for $X_t$ gives $\opt^{k,z}_Y\le(1+\alpha)\rho^{-z}\opt^{k,z}_{X_t}$.
It also applies to the non-empty clusters $\bar E_i$, which partition $X_t$ into at most $k$ parts: they depend on $\varphi$, but a good map preserves all such partitions at once, so $(1-\alpha)\rho^{-z}\sum_i\opt^{1,z}_{\bar E_i}\le\sum_i\opt^{1,z}_{\varphi(\bar E_i)}$.
Multiplying the display by $\bar\rho$, with $\bar\rho^z(1-\alpha)\rho^{-z}=1$ and $\bar\rho^z(1+\alpha)\rho^{-z}=\chi$, gives
\begin{equation}\label{eq:onestep-clusters}
    \Bigl(\sum_i\opt^{1,z}_{\bar E_i}\Bigr)^{1/z}\le\bigl(\chi\opt^{k,z}_{X_t}\bigr)^{1/z}\bigl(w^{1/z}+(1+w^{1/z})\Omega^{1/z}\bigr)+(1+w^{1/z})\bar\rho\kappa.
\end{equation}
Finally, we serve each cluster by its noisy mean.
Write $\mu_i=\mu(\bar E_i)$ and $\hat\mu_i=\hat\mu(\bar E_i)$.
For each of them, \cref{lem:noisymean} for the groups gives $|\bar E_i|\,\norm{\mu_i-\hat\mu_i}^z\le|\bar E_i|\,\norm{\mu_i-\hat\mu_i}\le|L_i|\nu$, as $\norm{\mu_i-\hat\mu_i}\le1$.
Every position $x$ lies in one cluster $\bar E_i$, and $\dist(x,C)\le\norm{x-\hat\mu_i}\le\norm{x-\mu_i}+\norm{\mu_i-\hat\mu_i}$, as $\hat\mu_i\in C$.
So \cref{fact:mink} over the positions of $X_t$, \cref{fact:meancenter} and $\sum_i|L_i|\le N$ give
\begin{equation*}
    \cost^z_{X_t}(C)^{1/z}\le\Bigl(\sum_i\cost^z_{\bar E_i}(\mu_i)\Bigr)^{1/z}+\Bigl(\sum_i|\bar E_i|\,\norm{\mu_i-\hat\mu_i}^z\Bigr)^{1/z}\le2\,\Bigl(\sum_i\opt^{1,z}_{\bar E_i}\Bigr)^{1/z}+(N\nu)^{1/z}.
\end{equation*}
Inserting \eqref{eq:onestep-clusters} proves the claim.
\end{proof}

\subsection{All steps: cross-certified copies}\label{sec:cross}

A map is good for a fixed $X_t$ with probability about $1-\gamma_\alpha$.
To be good at all $n$ steps at once, a union bound would need $\gamma_\alpha\approx\gamma/n$, and hence $d'=\Omega(\alpha^{-2}\log(n/\gamma))$, which would make the running time of $\mathcal M$, exponential in $d'$, polynomial in $n$.
We keep $d'$ independent of $n$, and run $r=O(\log(n/\gamma))$ copies of the pipeline instead, each with its own map and its own instance of $\mathcal M$, independent of the others.
Quantities of a copy $j$ carry the subscript $j$: its map $\varphi_j$ with matrix $\Phi_j$, its instance $\mathcal M_j$, its summary $\tilde Y_j$, its clustering $C'_j\subset U'$ in the projection, its assignment $\sigma_j$ of groups to clusters and its output $C_j\subset U$.
Quantities of its groups and clusters, such as its open groups $\mathcal G$, $\hat n_\ell$, $\hat S_\ell$, $c_\ell$, $L_i$ and $\bar E_i$, drop the $j$ when the copy is clear.
At every step, most copies then have a good map (\cref{lem:faithful}), and their outputs are near-optimal by \cref{lem:onestep}.

It remains to select a good output at every step, privately.
Evaluating the cost of every output privately at every step would compose over all $n$ steps.
A copy cannot certify its own output in its own projection either: $C_j$ depends on $\Phi_j$, and \cref{lem:mmr} only concerns partitions served by their optimal centers, so even a good map promises nothing about the cost of $\varphi_j(C_j)$ on $\tilde{Y}_j$.
Instead, we let the copies certify each other.
The map of a copy $j'\ne j$ is independent of copy $j$, so for $\varphi_{j'}$, the output $C_j$ is a fixed set of centers, and a projection preserves the cost of a fixed set of centers with constant probability.
\begin{corollary}[Projection of a fixed set of centers]\label{cor:mmrfixed}
Under the conditions of \cref{lem:mmr}, for every finite multiset $X\subset\R^d$ and every set $C\subset\R^d$ of at most $k$ points, with probability at least $1-\gamma_\alpha$ over $\Phi$, the following event $\ECenter(X,C)$ holds:
\begin{equation*}
    (1-\alpha)\cost^z_X(C)\le\cost^z_{\Phi X}(\Phi C)\le(1+\alpha)\cost^z_X(C).
\end{equation*}
\end{corollary}
It concerns one set of centers fixed before $\Phi$ is drawn, and $\Phi C$ need not consist of optimal centers for the parts that it induces.
We claim no novelty for it, as it is a relatively straightforward consequence of \cite[Thm.~1.3]{MakarychevMR19} (\cref{lem:mmr}): adding many copies of every point of $C$ to $X$ pulls the optimal center of its part towards that point, in both spaces.
It is proved in \Cref{sec:dimred-proofs}.

We say that $\varphi$ \emph{preserves} the cost of a set $C\subset U$ of at most $k$ points on a finite multiset $X\subset U$ if
\begin{equation*}
    (1-\alpha)\rho^{-z}\cost^z_{X}(C)\le\cost^z_{\varphi(X)}(\varphi(C))\le(1+\alpha)\rho^{-z}\cost^z_{X}(C).
\end{equation*}
As for good maps, this holds on $\ECenter(X,C)\cap\EProj(X\cup C)$, by \cref{lem:mapped}.

\paragraph{Certificates.}
Copy $j'\ne j$ \emph{evaluates} the output of copy $j$ on its own summary, in its own projection:
\begin{equation*}
    h_{j, j'} = \cost^z_{\tilde{Y}_{j'}}\bigl(\varphi_{j'}(C_j)\bigr).
\end{equation*}
The map of copy $j'$ is \emph{faithful} to copy $j$ at step $t$ if it is good for $X_t$ and preserves the cost of $C_j$ on $X_t$.
An evaluation by a faithful map estimates the cost of $C_j$ up to the scale $\rho^z$: in root form, the two agree up to a factor $\chi^{1/z}$, an additive $(\chi\Omega\,\opt^{k,z}_{X_t})^{1/z}$ and noise (\cref{lem:crosseval}).
A map that is not faithful can make an evaluation too small as well as too large, so the certificate $H_j$ of copy $j$ is the \emph{median} of its $r-1$ evaluations $h_{j,j'}$, which we define as the $\lceil(r-1)/2\rceil$-th smallest.
With our choice of $r$, more than half of the maps are faithful to every copy at every step (\cref{lem:faithful}), so the median is bounded on both sides by faithful evaluations.
The final algorithm, \cref{alg:cross}, releases the output of a copy with the smallest certificate.
\begin{algorithm}[htbp]
\caption{\textsc{CrossCertifiedCopies}}\label{alg:cross}
\begin{algorithmic}[1]
\Require a stream $X$ in $U$; independent Gaussian maps $\varphi_1,\dots,\varphi_r$; instances $\mathcal M_1,\dots,\mathcal M_r$ of $\mathcal M$; non-private $(k,z)$-clustering algorithm $\Anp$
\For{$t=1,\dots,n$}
    \For{$j=1,\dots,r$}
        \State pass $\varphi_j(u_t)$ to $\mathcal M_j$ (at $t=1$, together with $\varphi_j(X_0)$), receive its open groups $\mathcal G$, with centers $(c_\ell)_{\ell \in \mathcal G}$
        \State per open group $\ell$, release count $\hat{n}_\ell \in \R$ and sum $\hat{S}_\ell \in \R^d$ via \Cref{cor:queries}
        \State $\tilde Y_j\gets\{(\hat n^+_\ell, c_\ell) : \ell\in \mathcal G \}$, where $\hat n^+_\ell = \max\{0,\hat n_\ell\}$\label{line:cross-summary}
        \State $C'_j=\{c'_1,\dots,c'_k\}\gets\Anp(\tilde Y_j)$\label{line:cross-anp}
        \State $\sigma_j(\ell)\gets\argmin_{i\in[k]}\norm{c'_i-c_\ell}$, for each $\ell\in\mathcal G$\label{line:cross-group}
        \State $C_j\gets\{\hat\mu(\bar E_{L_1}),\dots,\hat\mu(\bar E_{L_k})\}$, where $L_i=\sigma_j^{-1}(i)$\label{line:cross-lift}
    \EndFor
    \For{$j=1,\dots,r$}
        \State $H_j\gets$ the median of $\cost^z_{\tilde Y_{j'}}\bigl(\varphi_{j'}(C_j)\bigr)$ over $j'\ne j$\label{line:cross-cert}
    \EndFor
    \State release $C_{j^*}$ for the smallest $j^*$ that minimizes $H_{j^*}$
\EndFor
\end{algorithmic}
\end{algorithm}
Per copy, the algorithm runs one instance of $\calM$ and two group-statistics mechanisms (\Cref{lem:accurate}), for the counts and the sums of the groups (\cref{cor:queries}); everything else is postprocessing of these private releases.

\paragraph{Standing assumptions.}
In the rest of this section, $\mathcal S$ is one of the classes of fully-dynamic, insertion-only and deletion-only streams,
\begin{equation*}
\alpha\in(0,1/4),\quad\chi=\frac{1+\alpha}{1-\alpha},\quad d'\ge C_{\mathrm{MMR}}\,z^4\alpha^{-2}\ln(2^{11}k/\alpha),\quad r=1+\lceil\log_8(4n/\gamma)\rceil,\quad\gamma_1=\frac{\gamma}{10r},
\end{equation*}
and $\varphi_1,\dots,\varphi_r$ are independent Gaussian maps, with matrices $\Phi_1,\dots,\Phi_r$ and $\gamma_p=\gamma_1/(rk)$.
Moreover, $\mathcal M$ is an $(\eps,\delta)$-DP $q$-stable continual bicriteria clustering for the streams of $\mathcal S$ with positions in $U'$ (\cref{def:sobs}, with $d'$ in place of $d$), with $N\le n^{O(1)}$ groups, cost $(\Omega,\psi)$ and failure probability $\gamma_1$.
The group statistics of every copy are released by \cref{cor:queries} with privacy $(\eps,\delta)$ and failure probability $\gamma_1$; their corresponding error bounds are denoted $\serr{1}$ for counts and $\serr{d}$ for the $\ell_2$ bound of sums on $x\in U$.

\begin{theorem}[Cross-certified copies]\label{thm:cross}
Under the standing assumptions, \cref{alg:cross} has the following properties.
\begin{enumerate}[label=(\alph*)]
    \item \emph{Privacy.} It is $(3r\eps,3r\delta)$-DP with respect to item-level neighbors in $\mathcal S$, against adaptive adversaries.
    \item \emph{Clustering.} For every oblivious stream in $\mathcal S$, with probability at least $1-\gamma$, the release $C_{j^*}$ at every step $t$ satisfies, for every $\theta>0$,
    \begin{equation*}
        \cost^z_{X_t}(C_{j^*})\le2^{3z-1}(1+w)\Bigl((1+\theta)^{z-1}\chi^2\Omega\,\opt^{k,z}_{X_t}+(1+1/\theta)^{z-1}6^z\,\Xi\Bigr),
    \end{equation*}
    where $\Xi=\rho^z\psi+N(\rho^z\serr{1}+\nu)$ and $\nu=\frac32\serr{1}+\serr{d}$.
    \item \emph{Time and space.} Besides the time and space of the $r$ instances of $\mathcal M$, it takes amortized time
    \begin{equation*}
        r\bigl(O(dd'+N(kd'+d\log n)+qd)+\Tnp(N,k,d')\bigr)+O\bigl(r^2kd'(d+N)\bigr)
    \end{equation*}
    per step, and space $O(r(dd'+Nd\log n))$, plus $O(d+r)$ for every live item and the space of $\Anp$ on $N$ weighted points in $\R^{d'}$.
\end{enumerate}
\end{theorem}
With $\theta=1$, the bound reads $\cost^z_{X_t}(C_{j^*})\le2^{4z-2}(1+w)\bigl(\chi^2\Omega\,\opt^{k,z}_{X_t}+6^z\,\Xi\bigr)$.
As $\theta\to0$, $\alpha\to0$ and $\Omega\to1$, the factor of the optimum tends to $2^{3z-1}(1+w)$: this is $4w+4$ for $k$-median, and $32(1+w)$ for $k$-means.

\begin{remark}[On finer groups]
    The maps only need to preserve the costs of partitions into at most $k$ parts and of sets of at most $k$ centers, so $d'$ does not depend on the number $N$ of groups, and the approach applies unchanged to groups much finer than those of \cref{thm:fd}, with additive terms linear in $N$.
\end{remark}

\subsubsection{Privacy}

\begin{lemma}[Privacy of the copies]\label{lem:copiesprivacy}
Suppose that every copy runs, besides $\mathcal M_j$, $s$ mechanisms of \cref{lem:accurate} for the groups of $\mathcal M_j$, its \emph{group-statistics mechanisms}, each with privacy $(\eps,\delta)$ and a fixed query, which gives every group the same function.
If the output is a function of the releases and of randomness drawn at the start, independently of the input, then the algorithm is $((s+1)r\eps,(s+1)r\delta)$-DP with respect to item-level neighbors in $\mathcal S$, against adaptive adversaries.
\end{lemma}
\begin{proof}
By \cref{fact:fixrand}, fix the maps and the coins of $\Anp$, which can be drawn at the start, independently of everything else.
The output is then a function of the releases alone.
Then the groups of $\mathcal M_j$ form a grouping of the original stream: its open groups are those of $\mathcal M_j$, and it assigns a label $i$ with position $x$ the group that $\mathcal M_j$ assigns to $i$ and $\varphi_j(x)$, which is computed from $i$, $x$ and the releases of $\mathcal M_j$.
This grouping is $q$-stable, as the group of $i$ with position $x$ is that of $i$ with position $\varphi_j(x)$ in the grouping of $\mathcal M_j$, which is $q$-stable.
The queries of the group-statistics mechanisms are evaluated at the original positions.
The algorithm is a deterministic interactive postprocessing of the $r$ instances of $\mathcal M$ and the $sr$ group-statistics mechanisms.
At every step, copy after copy, it sends $\varphi_j(u_t)$ to $\mathcal M_j$ and then $u_t$ to the group-statistics mechanisms of copy $j$, in a fixed order, with the releases of the copy so far as public input, and it computes the output from the answers.
So conditions (i) and (ii) of \cref{thm:glue} hold.
For (iii), let the streams of the adversary be item-level neighbors in $\mathcal S$ that differ in the item $i^*$.
The mapped streams are item-level neighbors in $\mathcal S$ that differ in $i^*$, so every $\mathcal M_j$ receives a valid pair.
The group-statistics mechanisms of copy $j$ receive neighboring round sequences: the original updates, which are item-level neighbors in $\mathcal S$ that differ in $i^*$, with public inputs that agree, as they are part of the transcript.
As their queries are fixed and the grouping of the copy is $q$-stable, \cref{lem:accurate}(a) applies to each of them, and each is $(\eps,\delta)$-DP.
\Cref{thm:concurrent}(a) and \cref{thm:glue} give the claim.
\end{proof}

\begin{proof}[Proof of privacy in \Cref{thm:cross}]
The counts and the sums are statistics of fixed bounded queries (\cref{cor:queries}).
So \cref{lem:copiesprivacy} applies with $s=2$, as the certificates and the output are functions of the releases, the maps and the coins of $\Anp$, if any.
\end{proof}

\subsubsection{Accuracy}\label{sec:crossacc}
On the good event $\mathcal E$ below, the proof has two parts at every step $t$, and works with $z$-th roots of costs, as in \cref{sec:lift}.
First, if the map of copy $j_0$ is good for $X_t$, then $\cost^z_{X_t}(C_{j_0})\le2^{O(z)}w\Omega\,\opt^{k,z}_{X_t}$ plus additive terms (\cref{lem:onestep}).
Second, the certificate $H_j$ and $\cost^z_{X_t}(C_j)$ of every copy bound each other: up to the scale $\rho^z$, their $z$-th roots agree up to a factor $\chi^{1/z}$, an additive $(\chi\Omega\,\opt^{k,z}_{X_t})^{1/z}$ and noise (\cref{lem:crosseval}).
As $H_{j^*}\le H_{j_0}$, the release $C_{j^*}$ inherits the bound of the first part, at the price of only these losses.

We first define the full set of events on which the accuracy is conditioned.
Write
\begin{equation*}
    \EProj(P;\Phi_j),\quad \EPart(X;\Phi_j),\quad\text{and}\quad\ECenter(X,C;\Phi_j),
\end{equation*}
for the events of \cref{sec:proj,sec:cross} with $\Phi_j$ in place of $\Phi$.

\paragraph{Clipping.}
Each map $\varphi_j$ is applied to the positions of the stream and, for the evaluations, to the outputs of the other copies.
Let $P_j \subset U$ be the set of all these points over the run of \Cref{alg:cross}.
These points number at most $n + (r-1)kn \leq rkn$ ($n$ points from the input stream, and $k$ centers per step from each other copy $j'\neq j$), and none of them depends on $\Phi_j$, so \cref{lem:mapped} with $m=rkn$ and $\gamma_p=\gamma_1/(rk)$ gives
\begin{equation}\label{eq:proj-good}
    \Pr[\EProj(P_j; \Phi_j)] \geq 1 - m\gamma_p/n = 1 - \gamma_1.
\end{equation}
On this event, $\varphi_j$ acts as $\Phi_j/\rho$ on every point it is applied to.
So it is good for $X_t$ whenever $\EPart(X_t;\Phi_j)$ holds, and it is faithful to a copy $j'\neq j$ at step $t$ whenever, in addition, $\ECenter(X_t,C_{j'};\Phi_j)$ holds.
It remains to bound the probabilities of these events.

\begin{lemma}[Faithful majorities]\label{lem:faithful}
        For every oblivious stream in $\mathcal S$, with probability at least $1-\gamma/4$, for every copy $j$ and every time step $t$, more than half of the copies $j'\in[r]\setminus \{j\}$ satisfy $\EPart(X_t;\Phi_{j'})$ and $\ECenter(X_t,C_j;\Phi_{j'})$.
\end{lemma}
\begin{proof}
    Fix a step $t$ and a copy $j$.
    Given the stream, $\varphi_j$ and the coins of copy $j$, the set $C_j$ at step $t$ is fixed, and the matrices of the other copies are independent of it and of each other.
    So the two events hold for the other copies independently, and by \cref{lem:mmr,cor:mmrfixed} with $\gamma_\alpha=2^{-11}$, they fail for each with probability at most $2^{-10}$.
    At most half of these $r-1$ copies satisfy both events only if they fail for all copies in some set of $\lceil(r-1)/2\rceil$ of them, and a union bound over the at most $2^{r-1}$ such sets bounds the probability of this by $2^{r-1}(2^{-10})^{(r-1)/2}=16^{-(r-1)}\le\gamma/(4rn)$, as $8^{r-1}\ge 4n/\gamma$ and $2^{r-1}\ge r$.
    A union bound over the $r$ copies and the $n$ steps gives $\gamma/4$.
\end{proof}

\paragraph{The good event.}
Fix an oblivious stream in $\mathcal S$; given the maps, the mapped streams are oblivious streams in $\mathcal S$.
We define our good event $\calE$ as the intersection of the events where
\begin{enumerate}
    \item For each copy $j \in [r]$:
    \begin{enumerate}
        \item $\calM_j$ meets the cost bound of \Cref{def:sobs}(3) at every step
        \item the sums $\hat{S} \in \R^d$ are $\serr{d}$-accurate (\Cref{cor:queries})
        \item the counts $\hat{n}$ are $\serr{1}$-accurate (\Cref{cor:queries})
        \item $\varphi_j$ does not clip any point of $P_j$ (\Cref{eq:proj-good})
    \end{enumerate}
    \item For every copy $j$ and every step, more than half of the copies $j'\neq j$ satisfy the events of \Cref{lem:faithful}
\end{enumerate}
Each event under item 1 fails with probability at most $\gamma_1$, and item 2 fails with probability at most $\gamma/4$, so $\calE$ fails with probability at most $4r\gamma_1+\gamma/4<\gamma$.
On $\calE$, every step is accurate for every copy by item 1, and, by the paragraph on clipping, more than half of the maps $j'\neq j$ are faithful to every copy $j$ at every step.
In particular, as faithful maps are good and $r\ge2$, at every step the map of some copy is good for $X_t$.

\paragraph{Evaluations.}
By \cref{lem:onestep}, on $\calE$, the output $C_{j_0}$ of every copy $j_0$ whose map is good for $X_t$ is near-optimal.
It remains to show that the certificates identify such an output, for which the following bound is all we need.
\begin{lemma}[Evaluations]\label{lem:crosseval}
On $\mathcal E$, let the map of copy $j'$ be faithful to copy $j\ne j'$ at step $t$.
Then the evaluation $h=h_{j,j'}$ satisfies, with $\bar\rho=\rho(1-\alpha)^{-1/z}$ and $\kappa=\psi^{1/z}+(N\serr{1})^{1/z}$ as in \cref{lem:onestep},
\begin{enumerate}[label=(\alph*)]
    \item $\cost^z_{X_t}(C_j)^{1/z}\le\bar\rho\,h^{1/z}+\bigl(\chi\Omega\,\opt^{k,z}_{X_t}\bigr)^{1/z}+\bar\rho\kappa$, and
    \item $\bar\rho\,h^{1/z}\le\bigl(\chi\cost^z_{X_t}(C_j)\bigr)^{1/z}+\bigl(\chi\Omega\,\opt^{k,z}_{X_t}\bigr)^{1/z}+\bar\rho\kappa$.
\end{enumerate}
\end{lemma}
\begin{proof}
Let $Y=\varphi_{j'}(X_t)$, so that $h=\cost^z_{\tilde Y_{j'}}(\varphi_{j'}(C_j))$.
As step $t$ is accurate for copy $j'$, $\tilde Y_{j'}$ is an $(N,\serr{1},\Win)$-summary of $Y$ with $\Win\le\Omega\,\opt^{k,z}_Y+\psi$, and hence
$\Win^{1/z}\le(\Omega\opt^{k,z}_Y)^{1/z}+\psi^{1/z}$ by \cref{fact:mink}.
So by \cref{cor:summarycost}, each of $\cost^z_Y(\varphi_{j'}(C_j))^{1/z}$ and $h^{1/z}$ is at most the other plus $(\Omega\opt^{k,z}_Y)^{1/z}+\kappa$.
As the map is faithful, it preserves the cost of $C_j$ on $X_t$: $\cost^z_Y(\varphi_{j'}(C_j))$ lies between $(1-\alpha)\rho^{-z}\cost^z_{X_t}(C_j)$ and $(1+\alpha)\rho^{-z}\cost^z_{X_t}(C_j)$.
As it is good for $X_t$, its definition applied to the clusters of an optimal solution for $X_t$ gives $\opt^{k,z}_Y\le(1+\alpha)\rho^{-z}\opt^{k,z}_{X_t}$.
Substituting and multiplying by $\bar\rho$, with $\bar\rho^z(1-\alpha)\rho^{-z}=1$ and $\bar\rho^z(1+\alpha)\rho^{-z}=\chi$, gives both bounds.
\end{proof}

\begin{proof}[Proof of accuracy in \Cref{thm:cross}]
Fix an oblivious stream in $\mathcal S$, and work on $\mathcal E$, which holds with probability at least $1-\gamma$.
Fix a step $t$, a copy $j_0$ whose map is good for $X_t$, and the released copy $j^*$, and let $o=\opt^{k,z}_{X_t}$.
For each of the two copies, more than half of the $r-1$ evaluations of its output are by faithful maps.
If more than half of the evaluations of an output lie in an interval, then so does its median.
So \cref{lem:crosseval}(a), for the maps faithful to $j^*$, and \cref{lem:crosseval}(b), for those faithful to $j_0$, give
\begin{equation*}
    \cost^z_{X_t}(C_{j^*})^{1/z}\le\bar\rho H_{j^*}^{1/z}+(\chi\Omega o)^{1/z}+\bar\rho\kappa
    \qquad\text{and}\qquad
    \bar\rho H_{j_0}^{1/z}\le\bigl(\chi\cost^z_{X_t}(C_{j_0})\bigr)^{1/z}+(\chi\Omega o)^{1/z}+\bar\rho\kappa.
\end{equation*}
As $H_{j^*}\le H_{j_0}$, this gives
\begin{equation*}
    \cost^z_{X_t}(C_{j^*})^{1/z}\le\bigl(\chi\cost^z_{X_t}(C_{j_0})\bigr)^{1/z}+2(\chi\Omega o)^{1/z}+2\bar\rho\kappa.
\end{equation*}
Inserting \cref{lem:onestep} for $j_0$ gives
\begin{equation*}
    \cost^z_{X_t}(C_{j^*})^{1/z}\le2(\chi o)^{1/z}\bigl(\chi^{1/z}\bigl(w^{1/z}+(1+w^{1/z})\Omega^{1/z}\bigr)+\Omega^{1/z}\bigr)+2\bigl(1+\chi^{1/z}(1+w^{1/z})\bigr)\bar\rho\kappa+(\chi N\nu)^{1/z}.
\end{equation*}
As $\chi,\Omega\ge1$, the first term is at most
\begin{equation*}
    4(1+w^{1/z})(\chi^2\Omega o)^{1/z}.
\end{equation*}
As $\chi\le\frac53$, $\bar\rho\le\frac43\rho$ and $w\ge1$, the other terms are at most
\begin{equation*}
    8(1+w^{1/z})\bigl((\rho^z\psi)^{1/z}+(\rho^zN\serr{1})^{1/z}+(N\nu)^{1/z}\bigr),
\end{equation*}
which is at most $4(1+w^{1/z})(6^z\Xi)^{1/z}$ by \cref{fact:mink}.
So
\begin{equation*}
    \cost^z_{X_t}(C_{j^*})^{1/z}\le4(1+w^{1/z})\bigl((\chi^2\Omega o)^{1/z}+(6^z\Xi)^{1/z}\bigr),
\end{equation*}
and \cref{fact:power}, once with $\theta$ and once with $(1+w^{1/z})^z\le2^{z-1}(1+w)$, gives the claim.
\end{proof}

\subsubsection{Time and space}
\begin{proof}[Proof of time and space in \Cref{thm:cross}]
The positions of the live items are stored once, in space $O(d)$ each.
Every copy stores its matrix, in space $O(dd')$, and the group of every live item, which it updates from the joins and leaves that $\mathcal M$ computes.
It maps every position in time $O(dd')$, which is amortized time $O(dd')$ per step, as a stream has at most $n$ items.
By \cref{lem:accurate}(c), its two group-statistics mechanisms take time and space $O(Nd\log n)$ per step, plus $O(d)$ per join and leave of a group; as every item joins at most $q$ groups and leaves each at most once, there are at most $2nq$ of these.
The call of $\Anp$ takes time $\Tnp(N,k,d')$, finding $\sigma_j$ time $O(Nkd')$, and the noisy means of the clusters time $O(Nd)$.
For every ordered pair of distinct copies, mapping the at most $k$ centers of one by the map of the other takes time $O(kdd')$, and evaluating them on the summary of the other time $O(Nkd')$.
\end{proof}

\subsection{Deferred proofs}\label{sec:dimred-proofs}
This subsection gives the proofs about Gaussian projections deferred from \cref{sec:proj,sec:cross}.

\begin{proof}[Proof of \Cref{lem:mapped}]
Condition on $P$, and fix $x\in P$ with $x\ne0$; points with $x=0$ satisfy the inequality trivially.
Since $\Phi$ is independent of $P$, $\sqrt{d'}\,\Phi x/\norm{x}$ is a standard Gaussian vector in $\R^{d'}$.
By \cref{fact:gaussconc} with $\gamma'=\gamma_p/n$, its norm exceeds $\sqrt{d'}+\sqrt{2\ln(n/\gamma_p)}=\rho\sqrt{d'}$ with probability at most $\gamma_p/n$.
A union bound over the at most $m$ points gives $\Pr[\EProj(P)]\ge1-m\gamma_p/n$.
On $\EProj(P)$, $\norm{\Phi x/\rho}\le\norm{x}\le\frac12$, so $\Phi x/\rho\in U'$ and $\Pi_{U'}$ fixes it.
Scaling every point by $1/\rho$ scales every distance by $1/\rho$, and hence every $z$-cost by $\rho^{-z}$.
\end{proof}

We next prove \cref{cor:mmrfixed}, passing to a limit through the following fact.

\begin{fact}[Infinitely many events]\label{fact:limsup}
If events $A_1,A_2,\dots$ each have probability at least $1-\gamma$, then with probability at least $1-\gamma$, infinitely many of them hold.
\end{fact}
\begin{proof}
The events $B_m=\bigcup_{M\ge m}A_M$ decrease in $m$, and an outcome lies in all of them if and only if it lies in infinitely many $A_M$.
Each $B_m$ contains $A_m$, so $\Pr[B_m]\ge1-\gamma$, and continuity of probability from above gives $\Pr[\bigcap_mB_m]=\lim_{m\to\infty}\Pr[B_m]\ge1-\gamma$.
\end{proof}

\begin{proof}[Proof of \Cref{cor:mmrfixed}]
For an integer $M\ge1$, let $X_M$ be $X$ together with $M$ copies of every point of $C$.
Each $X_M$ is a finite multiset, so $\Pr[\EPart(X_M)]\ge1-\gamma_\alpha$ by \cref{lem:mmr}.
Let $A$ be the event that $\EPart(X_M)$ holds for infinitely many $M$; by \cref{fact:limsup}, $\Pr[A]\ge1-\gamma_\alpha$.
We show that $A\subseteq\ECenter(X,C)$, which gives $\Pr[\ECenter(X,C)]\ge1-\gamma_\alpha$.
Fix an outcome of $\Phi$ in $A$, and let $\mathfrak{M}$ be the infinite set of $M$ for which $\EPart(X_M)$ holds.

For a finite multiset $P$ and a point $c$, $\opt^{1,z}_{P\uplus M\{c\}}\to\cost^z_P(c)$ as $M\to\infty$.
Indeed, an optimal center $y_M$ of $P\uplus M\{c\}$ satisfies $\cost^z_P(y_M)+M\norm{y_M-c}^z\le\cost^z_P(c)$, so $y_M\to c$, and $\cost^z_P(c)\ge\opt^{1,z}_{P\uplus M\{c\}}\ge\cost^z_P(y_M)\to\cost^z_P(c)$.
Every map $\pi\colon X\to C$ partitions $X$ into the parts $P_c=\pi^{-1}(c)$, some possibly empty, and adding the $M$ copies of each $c$ to $P_c$ partitions $X_M$ into the at most $k$ non-empty parts $P_c\uplus M\{c\}$.
For each $M\in\mathfrak{M}$, \eqref{eq:mmr} applied to this partition gives
\begin{equation*}
    (1-\alpha)\sum_{c\in C}\opt^{1,z}_{P_c\uplus M\{c\}}\le\sum_{c\in C}\opt^{1,z}_{\Phi P_c\uplus M\{\Phi c\}}\le(1+\alpha)\sum_{c\in C}\opt^{1,z}_{P_c\uplus M\{c\}}.
\end{equation*}
Letting $M\to\infty$ in $\mathfrak{M}$, with the limit above for $P_c$ and $c$, and for $\Phi P_c$ and $\Phi c$, gives for every $\pi$
\begin{equation*}
    (1-\alpha)\sum_{c\in C}\cost^z_{P_c}(c)\le\sum_{c\in C}\cost^z_{\Phi P_c}(\Phi c)\le(1+\alpha)\sum_{c\in C}\cost^z_{P_c}(c).
\end{equation*}
If $\pi$ maps every $x$ to a nearest point of $C$, the right side is $(1+\alpha)\cost^z_X(C)$ and the middle sum is at least $\cost^z_{\Phi X}(\Phi C)$.
If $\pi$ maps every $x$ to a point $c$ such that $\Phi c$ is a nearest point of $\Phi C$ to $\Phi x$, the middle sum is $\cost^z_{\Phi X}(\Phi C)$ and the left side is at least $(1-\alpha)\cost^z_X(C)$.
\end{proof}

\section{Improved dimension reduction for \texorpdfstring{$k$}{k}-means}\label{sec:kmeans}

For $k$-means ($z=2$), each copy can certify its own output, following \cite{TourHS24}, and so we lose no additional multiplicative factor from the selection step.
This section repeats \cref{sec:dimred} with the changes listed in \cref{tab:kmeans}, and keeps its notation.
The changes rest on two identities.
The first says that the optimal center of a multiset is its mean, and gives the cost of any other center in closed form.
\begin{fact}[Mean identity]\label{fact:mean}
For every finite multiset $E\subset U$ and every $c\in U$,
\begin{equation*}
    \cost^2_E(c)=\opt^{1,2}_E+|E|\,\norm{\mu(E)-c}^2.
\end{equation*}
\end{fact}
\begin{proof}
The claim is trivial if $E$ is empty.
Otherwise, let $\mu=\mu(E)$, and sum $\norm{x-c}^2=\norm{x-\mu}^2+2\langle x-\mu,\mu-c\rangle+\norm{\mu-c}^2$ over $x\in E$.
The cross terms cancel, so $\cost^2_E(c)=\cost^2_E(\mu)+|E|\,\norm{\mu-c}^2$, and in particular $\mu$ is an optimal center.
\end{proof}
The second says that the cost of serving a multiset $E$ by a fixed center $c$ is \emph{linear} in its count, its sum and its second moment:
\begin{equation}\label{eq:cheap-kmeans}
    \cost_{E}^2(c) = \sum_{x\in E} \| x - c \|^2 = \sum_{x\in E} \| x \|^2 + \vert E \vert\, \| c \|^2 -  2\bigl\langle \sum_{x\in E} x, c \bigr\rangle.
\end{equation}
This is the insight behind the certificates of \cite[Cor.~2.6]{TourHS24}.

\paragraph{The changes.}
First, the summary $\tilde Y_j$ represents each group $\ell$ by the noisy mean $\hat\mu(\varphi_j(E_\ell))$ of its mapped positions rather than by its center $c_\ell$, which gives a better factor.
It is computed as in \eqref{eq:noisymean}, with $\Pi_{U'}$ in place of $\Pi_U$, from $\hat n_\ell$ and the \emph{mapped sum} $\hat S'_\ell\in\R^{d'}$ of the group: the statistic of the fixed bounded query $f_\ell=\varphi_j$ in dimension $d'$, which \cref{cor:queries} releases $\serr{d'}$-accurately.
Second, a copy that privately tracks the counts, sums and second moments of its groups can estimate the cost of each of its clusters by postprocessing.
These statistics involve only the original positions in $U$, so the estimates remain valid even if the map of the copy fails to preserve costs, and the copy can certify its own output.
The second moments of the clusters of a copy add up to $\sum_{x\in X_t}\norm x^2$, which is the same for all copies, so the copies can be compared from the counts and sums of their groups alone, up to noise.
\Cref{alg:kmeans} is the result.
\begin{table}[htbp]
\centering\small
\caption{\Cref{alg:kmeans}, for $k$-means, compared with \cref{alg:cross}.}\label{tab:kmeans}
\renewcommand{\arraystretch}{1.35}
\begin{tabular}{@{}>{\raggedright\arraybackslash}p{0.16\textwidth}>{\raggedright\arraybackslash}p{0.38\textwidth}>{\raggedright\arraybackslash}p{0.38\textwidth}@{}}
\toprule
& \cref{alg:cross}, general $z$ & \cref{alg:kmeans}, $k$-means\\
\midrule
group statistics & count and sum & count, sum and mapped sum\\
representative of group $\ell$ & its center $c_\ell$ & noisy mean $\hat\mu(\varphi_j(E_\ell))$ of the mapped group\\
certificate $H_j$ & median of $\cost^z_{\tilde Y_{j'}}\bigl(\varphi_{j'}(C_j)\bigr)$ over $j'\ne j$ & $\sum_{i\in[k]}\bigl(\hat n_{L_i}\norm{\hat\mu(\bar E_{L_i})}^2-2\langle\hat S_{L_i},\hat\mu(\bar E_{L_i})\rangle\bigr)$\\
computed in & the projections of the other copies & $\R^d$, from the releases of copy $j$\\
guarantee & \cref{thm:cross} & \cref{thm:kmeans}\\
\bottomrule
\end{tabular}
\end{table}

\begin{algorithm}[htbp]
\caption{\textsc{SelfCertifiedCopies}, for $k$-means}\label{alg:kmeans}
\begin{algorithmic}[1]
\Require a stream $X$ in $U$; independent Gaussian maps $\varphi_1,\dots,\varphi_r$; instances $\mathcal M_1,\dots,\mathcal M_r$ of $\mathcal M$; non-private $k$-means algorithm $\Anp$
\For{$t=1,\dots,n$}
    \For{$j=1,\dots,r$}
        \State pass $\varphi_j(u_t)$ to $\mathcal M_j$ (at $t=1$, together with $\varphi_j(X_0)$), and release the counts, sums and mapped sums of the open groups $\mathcal G$ of copy $j$
        \State $\tilde Y_j\gets\{(\hat n^+_\ell, \hat\mu(\varphi_j(E_\ell))):\ell\in\mathcal G\}$, the noisy means of the mapped groups of copy $j$
        \State $C'_j=\{c'_1,\dots,c'_k\}\gets\Anp(\tilde Y_j)$
        \State $\sigma_j(\ell)\gets\argmin_{i\in[k]}\norm{c'_i-\hat\mu(\varphi_j(E_\ell))}$, for each $\ell\in\mathcal G$
        \State $C_j\gets\{\hat\mu(\bar E_{L_1}),\dots,\hat\mu(\bar E_{L_k})\}$, where $L_i=\sigma_j^{-1}(i)$
        \State $H_j\gets\sum_{i\in[k]}\bigl(\hat n_{L_i}\norm{\hat\mu(\bar E_{L_i})}^2-2\langle\hat S_{L_i},\hat\mu(\bar E_{L_i})\rangle\bigr)$
    \EndFor
    \State release $C_{j^*}$ for the smallest $j^*$ that minimizes $H_{j^*}$
\EndFor
\end{algorithmic}
\end{algorithm}

\paragraph{Standing assumptions.}
In the rest of this section, the standing assumptions of \cref{sec:cross} hold with $z=2$, except for the parameter choices
\begin{equation*}
C_{\mathrm{MMR}}\,z^4\alpha^{-2}\ln(8k/\alpha)\le d'\le d,\qquad r=\lceil\log_8(4n/\gamma)\rceil,\qquad\gamma_p=\gamma_1,
\end{equation*}
and the mapped sums of every copy are released like the sums, with error $\serr{d'}$.
These choices are weaker, as no faithful maps are needed.
Accuracy needs only that some map is good at every step (\cref{lem:goodmaps} below), for which \cref{lem:mmr} with $\gamma_\alpha=\frac18$ suffices, rather than $2^{-11}$; $r$ drops the $+1$ that gives \cref{lem:faithful} $r-1$ other copies; and each map is applied only to the positions of the stream, so $\gamma_p$ needs no factor $rk$.
The bound $d'\le d$ only simplifies the time and space bounds.

\begin{theorem}[Self-certified copies for $k$-means]\label{thm:kmeans}
Under the standing assumptions of this section, \cref{alg:kmeans} has the following properties.
\begin{enumerate}[label=(\alph*)]
    \item \emph{Privacy.} It is $(4r\eps,4r\delta)$-DP with respect to item-level neighbors in $\mathcal S$, against adaptive adversaries.
    \item \emph{Clustering.} For every oblivious stream in $\mathcal S$, with probability at least $1-\gamma$, the release $C_{j^*}$ at every step $t$ satisfies
    \begin{equation*}
        \cost^2_{X_t}(C_{j^*})\le\chi\bigl(w(1+\sqrt\Omega)^2+\Omega\bigr)\opt^{k,2}_{X_t}+4\rho^2w\bigl(\psi+4N\serr{d'}\bigr)+3N\serr{d}.
    \end{equation*}
    \item \emph{Time and space.} Besides the time and space of the $r$ instances of $\mathcal M$, it takes amortized time
    \begin{equation*}
        r\bigl(O(dd'+N(kd'+d\log n)+qd)+\Tnp(N,k,d')\bigr)
    \end{equation*}
    per step, and space $O(r(dd'+Nd\log n))$, plus $O(d+rd')$ for every live item and the space of $\Anp$ on $N$ weighted points in $\R^{d'}$.
\end{enumerate}
\end{theorem}

As $\Omega\to1$ and $\alpha\to0$, the factor tends to $4w+1$.
Under the same limits and as $\theta\to0$, the factor of \Cref{thm:cross} for $z=2$ tends to $32(1+w)$, which is $64$ at $w=1$.
The price is maintaining the mapped sums $\hat{S}_\ell'$, in dimension $d'$; on the other hand, the copies no longer evaluate each other's outputs, which removes the term $O(r^2kd'(d+N))$ from the time.

\subsection{Accuracy for one step}\label{sec:kmeans-onestep}

Representing each group by its noisy mean gives tighter bounds than \cref{lem:summarycost}: \cref{fact:mean} splits the cost of serving a group $E$ exactly into its optimal cost and the cost of serving $|E|$ copies of its mean, whereas \cref{fact:power} loses a factor.
We work in the setting of \cref{lem:noisymean}: a finite multiset $X$ partitioned into at most $N$ groups $E_\ell$, $\ell\in\mathcal G$, with counts $n_\ell$ and sums $S_\ell$, whose noisy counts $\hat n_\ell$ and noisy sums $\hat S_\ell$ are within $e$ and $e'$.
The domain is $U$ or $U'$; in the latter case, read $U'$ for $U$ and $\Pi_{U'}$ for $\Pi_U$ below, under which \cref{lem:noisymean} holds verbatim, as its proof only uses that the domain is the ball of radius $\frac12$ around the origin.
Let the \emph{summary by noisy means} $\tilde X^\mu$ be the weighted set of the noisy means $\hat\mu(E_\ell)$ with weights $\hat n^+_\ell=\max\{0,\hat n_\ell\}$ (weights of coinciding points add).
Let $\Wmu=\sum_\ell\opt^{1,2}_{E_\ell}$ be the within-group cost around the means.
For a finite $C\subset U$, let $C(\ell)$ be a point of $C$ nearest to the noisy mean $\hat\mu(E_\ell)$.

Compared with the first bound of \cref{cor:summarycost} at $z=2$, the bound of the next lemma on $\cost^2_X(C)$ loses neither a factor on $\cost^2_{\tilde X^\mu}(C)$ nor one on the within-group cost.
\begin{lemma}[Costs on a summary by noisy means]\label{lem:meansummary}
With $\nu_\mu=4e+2e'$, every finite non-empty $C\subset U$ and every $\theta>0$ satisfy
\begin{align*}
    \cost^2_X(C)\le\sum_\ell\cost^2_{E_\ell}(C(\ell))&\le\cost^2_{\tilde X^\mu}(C)+\Wmu+N\nu_\mu,\\
    \cost^2_{\tilde X^\mu}(C)&\le(1+\theta)\cost^2_X(C)+(1+1/\theta)\Wmu+N\nu_\mu.
\end{align*}
\end{lemma}
\begin{proof}
We first show that every group and every finite non-empty $D\subset U$ satisfy
\begin{equation*}
    \bigl|n_\ell\,\dist(\mu(E_\ell),D)^2-\hat n^+_\ell\,\dist(\hat\mu(E_\ell),D)^2\bigr|\le\nu_\mu.\tag{$\dagger$}
\end{equation*}
As $n_\ell\ge0$, we have $|\hat n^+_\ell-n_\ell|\le e$, and distances in $U$ are at most $1$.
With $a=\dist(\mu(E_\ell),D)$ and $b=\dist(\hat\mu(E_\ell),D)$, the difference is $n_\ell(a^2-b^2)+(n_\ell-\hat n^+_\ell)b^2$, whose second term is at most $e$ in absolute value.
As $|a-b|\le\norm{\mu(E_\ell)-\hat\mu(E_\ell)}$ and $a+b\le2$, the first is at most $2n_\ell\norm{\mu(E_\ell)-\hat\mu(E_\ell)}\le3e+2e'$ by \cref{lem:noisymean}.

The first inequality holds since $\dist(x,C)\le\norm{x-C(\ell)}$ for $x\in E_\ell$.
For the second, \cref{fact:mean} and ($\dagger$) with $D=\{C(\ell)\}$ give
\begin{equation*}
    \cost^2_{E_\ell}(C(\ell))=\opt^{1,2}_{E_\ell}+n_\ell\norm{\mu(E_\ell)-C(\ell)}^2\le\opt^{1,2}_{E_\ell}+\hat n^+_\ell\dist(\hat\mu(E_\ell),C)^2+\nu_\mu,
\end{equation*}
as $\norm{\hat\mu(E_\ell)-C(\ell)}=\dist(\hat\mu(E_\ell),C)$; summing over the groups gives the second inequality.
For the third, let $d_\ell=\dist(\mu(E_\ell),C)$.
Every $x\in E_\ell$ satisfies $d_\ell\le\dist(x,C)+\norm{x-\mu(E_\ell)}$, so \cref{fact:power} at $z=2$, summed over $x\in E_\ell$, gives
\begin{equation*}
    n_\ell d_\ell^2\le(1+\theta)\cost^2_{E_\ell}(C)+(1+1/\theta)\opt^{1,2}_{E_\ell}.
\end{equation*}
Summing over the groups and applying ($\dagger$) with $D=C$ gives the third inequality.
\end{proof}

\begin{lemma}[Solving on a summary by noisy means]\label{lem:solvemeans}
Let $C$ be a $w$-approximate solution for $\tilde X^\mu$, and for $u\in C$ let the induced cluster $\bar E_u$ be the union of the groups $E_\ell$ with $C(\ell)=u$.
Then every $\theta>0$ satisfies
\begin{equation*}
    \max\Bigl\{\cost^2_X(C),\ \sum_{u\in C}\opt^{1,2}_{\bar E_u}\Bigr\}\le\sum_\ell\cost^2_{E_\ell}(C(\ell))\le w(1+\theta)\opt^{k,2}_X+\bigl(w(1+1/\theta)+1\bigr)\Wmu+(w+1)N\nu_\mu.
\end{equation*}
In particular, if $\Wmu\le\Omega\,\opt^{k,2}_X+\psi$, then for $\theta=\sqrt\Omega$ the right side is at most
\begin{equation*}
    \bigl(w(1+\sqrt\Omega)^2+\Omega\bigr)\opt^{k,2}_X+\bigl(w(1+1/\sqrt\Omega)+1\bigr)\psi+(w+1)N\nu_\mu.
\end{equation*}
\end{lemma}
\begin{proof}
As in \cref{lem:summarycost}(b), \cref{lem:meansummary} bounds $\cost^2_X(C)$, and
\begin{equation*}
    \sum_u\opt^{1,2}_{\bar E_u}\le\sum_u\cost^2_{\bar E_u}(u)=\sum_\ell\cost^2_{E_\ell}(C(\ell)).
\end{equation*}
For the upper bound, let $C^*\subset U$ be an optimal solution for $X$, so that $\cost^2_{\tilde X^\mu}(C)\le w\,\cost^2_{\tilde X^\mu}(C^*)$.
The second inequality of \cref{lem:meansummary} for $C$ and the third for $C^*$ give
\begin{align*}
    \sum_\ell\cost^2_{E_\ell}(C(\ell))&\le w\,\cost^2_{\tilde X^\mu}(C^*)+\Wmu+N\nu_\mu\\
    &\le w\bigl((1+\theta)\opt^{k,2}_X+(1+1/\theta)\Wmu+N\nu_\mu\bigr)+\Wmu+N\nu_\mu.
\end{align*}
Finally, $w(1+\theta)+(w(1+1/\theta)+1)\Omega=w(1+\sqrt\Omega)^2+\Omega$ for $\theta=\sqrt\Omega$.
\end{proof}

The one-step guarantee for $k$-means bounds the optimal costs of the clusters, rather than the cost of the output as \cref{lem:onestep} does.
The certificate compares the release with these optimal costs directly (\cref{lem:certificate}), which avoids the factor $2^z=4$ of \cref{fact:meancenter}.
\begin{lemma}[One step for $k$-means]\label{lem:kmonestep}
If step $t$ is accurate for copy $j$, its mapped sums are within $\serr{d'}$ of their true values, and its map is good for $X_t$, then, with $\nu_\mu=4\serr{1}+2\serr{d'}$, its clusters satisfy
\begin{equation*}
    \sum_{i\in[k]}\opt^{1,2}_{\bar E_i}\le\chi\bigl(w(1+\sqrt\Omega)^2+\Omega\bigr)\opt^{k,2}_{X_t}+\frac{\rho^2}{1-\alpha}\Bigl(\bigl(w(1+1/\sqrt\Omega)+1\bigr)\psi+(w+1)N\nu_\mu\Bigr).
\end{equation*}
\end{lemma}
\begin{proof}
Let $Y=\varphi_j(X_t)$.
The open groups of $\mathcal M_j$, with the mapped positions of their members, partition $Y$ into at most $N$ groups whose noisy counts and mapped sums are within $\serr{1}$ and $\serr{d'}$, and $\tilde Y_j$ is their summary by noisy means.
Their within-group cost around the means is at most that around their centers, which is at most $\Omega\,\opt^{k,2}_{Y}+\psi$ by condition (3) of \cref{def:sobs}.
As $\sigma_j$ assigns every group to a point of $C'_j$ nearest to its noisy mean $\hat\mu(\varphi_j(E_\ell))$, the mapped clusters $\varphi_j(\bar E_i)$ are the induced clusters of \cref{lem:solvemeans}, which with $\theta=\sqrt\Omega$ gives
\begin{equation*}
    \sum_i\opt^{1,2}_{\varphi_j(\bar E_i)}\le\bigl(w(1+\sqrt\Omega)^2+\Omega\bigr)\opt^{k,2}_Y+\bigl(w(1+1/\sqrt\Omega)+1\bigr)\psi+(w+1)N\nu_\mu.
\end{equation*}
As $\varphi_j$ is good for $X_t$, its definition applied to the clusters of an optimal solution for $X_t$ gives $\opt^{k,2}_Y\le(1+\alpha)\rho^{-2}\opt^{k,2}_{X_t}$.
Applied to the non-empty clusters $\bar E_i$, which partition $X_t$ into at most $k$ parts, it gives $(1-\alpha)\rho^{-2}\sum_i\opt^{1,2}_{\bar E_i}\le\sum_i\opt^{1,2}_{\varphi_j(\bar E_i)}$.
Combining the three bounds, with $(1+\alpha)/(1-\alpha)=\chi$, proves the claim.
\end{proof}

\subsection{Self-certificates}\label{sec:kmeans-cert}
In the same setting, let $Q_E=\sum_{x\in E}\norm x^2$ be the second moment of a multiset $E$.
For $L\subseteq\mathcal G$, let $n_L=|\bar E_L|$ and $S_L=\sum_{\ell\in L}S_\ell$, let $\hat n_L$, $\hat S_L$ and $\hat\mu(\bar E_L)$ be as in \eqref{eq:noisymean}, and let
\begin{equation*}
    h_L(u)=\hat n_L\norm u^2-2\langle\hat S_L,u\rangle\qquad(u\in U).
\end{equation*}
Since $\cost^2_{\bar E_L}(u)=Q_{\bar E_L}-2\langle S_L,u\rangle+n_L\norm u^2$ by \eqref{eq:cheap-kmeans}, the function $h_L$ is the cost of serving $\bar E_L$ by $u$ minus its second moment, up to noise.
The \emph{certificate} of a partition of $\mathcal G$ into sets $L_1,\dots,L_{k'}$, some possibly empty, is $H=\sum_ih_{L_i}(\hat\mu(\bar E_{L_i}))$.
The second moments of the clusters $\bar E_{L_i}$ add up to $Q_X$, which is the same for all partitions, so certificates compare the costs of different partitions without knowing $Q_X$.
For \cref{lem:noisymean}, the default $0$ of the noisy mean, used when $\hat n_L\le0$, could be any point of $U$; here it matters, as $h_L(0)=0$.

Unlike the median of \cref{alg:cross} (\cref{lem:crosseval}), the bounds of the next lemma need no faithful maps, hold for every copy, and lose nothing beyond noise.

\begin{lemma}[Self-certificates]\label{lem:certificate}
With $\nu_{\mathrm{cert}}=e'+\frac14e$, every partition of $\mathcal G$ into sets $L_1,\dots,L_{k'}$, some possibly empty, with certificate $H$, satisfies
\begin{align*}
    \cost^2_X\bigl(\{\hat\mu(\bar E_{L_1}),\dots,\hat\mu(\bar E_{L_{k'}})\}\bigr)&\le Q_X+H+N\nu_{\mathrm{cert}},\\
    Q_X+H&\le\sum_i\opt^{1,2}_{\bar E_{L_i}}+N\nu_{\mathrm{cert}}.
\end{align*}
\end{lemma}
\begin{proof}
For $L\subseteq\mathcal G$ and $u\in U$,
\begin{equation*}
    h_L(u)-\bigl(\cost^2_{\bar E_L}(u)-Q_{\bar E_L}\bigr)=(\hat n_L-n_L)\norm u^2-2\langle\hat S_L-S_L,u\rangle,
\end{equation*}
which is at most $|L|(\frac14e+e')=|L|\nu_{\mathrm{cert}}$ in absolute value, as $\norm u\le\frac12$ and the errors of $\hat n_L$ and $\hat S_L$ are at most $|L|e$ and $|L|e'$.
Every point lies in one cluster, so $\sum_iQ_{\bar E_{L_i}}=Q_X$ and $\sum_i|L_i|=|\mathcal G|\le N$, and
\begin{align*}
    \cost^2_X\bigl(\{\hat\mu(\bar E_{L_1}),\dots,\hat\mu(\bar E_{L_{k'}})\}\bigr)&\le\sum_i\cost^2_{\bar E_{L_i}}(\hat\mu(\bar E_{L_i}))\\
    &\le\sum_i\bigl(Q_{\bar E_{L_i}}+h_{L_i}(\hat\mu(\bar E_{L_i}))+|L_i|\nu_{\mathrm{cert}}\bigr)\le Q_X+H+N\nu_{\mathrm{cert}}.
\end{align*}
For the second bound, we show that every $L\subseteq\mathcal G$ satisfies
\begin{equation*}
    h_L(\hat\mu(\bar E_L))\le\opt^{1,2}_{\bar E_L}-Q_{\bar E_L}+|L|\nu_{\mathrm{cert}},
\end{equation*}
and sum over the sets $L_i$.
If $\hat n_L>0$, then
\begin{equation*}
    h_L(u)=\hat n_L\norm{u-\hat S_L/\hat n_L}^2-\norm{\hat S_L}^2/\hat n_L,
\end{equation*}
so $\hat\mu(\bar E_L)=\Pi_U(\hat S_L/\hat n_L)$ minimizes $h_L$ over $U$.
With $u=\mu(\bar E_L)$, \cref{fact:mean} gives
\begin{equation*}
    h_L(\hat\mu(\bar E_L))\le h_L(u)\le\cost^2_{\bar E_L}(u)-Q_{\bar E_L}+|L|\nu_{\mathrm{cert}}=\opt^{1,2}_{\bar E_L}-Q_{\bar E_L}+|L|\nu_{\mathrm{cert}}.
\end{equation*}
If $\hat n_L\le0$, then $\hat\mu(\bar E_L)=0$ and $h_L(0)=0$.
Moreover $n_L\le\hat n_L+|L|e\le|L|e$, and \cref{fact:mean} with $c=0$ gives
\begin{equation*}
    Q_{\bar E_L}-\opt^{1,2}_{\bar E_L}=n_L\norm{\mu(\bar E_L)}^2\le n_L/4.
\end{equation*}
Hence
\begin{equation*}
    h_L(\hat\mu(\bar E_L))=0\le\opt^{1,2}_{\bar E_L}-Q_{\bar E_L}+\tfrac14|L|e\le\opt^{1,2}_{\bar E_L}-Q_{\bar E_L}+|L|\nu_{\mathrm{cert}}.\qedhere
\end{equation*}
\end{proof}

\subsection{Privacy}
\begin{proof}[Proof of privacy in \Cref{thm:kmeans}]
The only difference from the proof of privacy in \cref{thm:cross} is one more statistic per copy: the mapped sums, whose query $\varphi_j$ is fixed and bounded (\cref{cor:queries}).
So \cref{lem:copiesprivacy} applies with $s=3$, as the certificates and the output are functions of the releases, the maps and the coins of $\Anp$, if any.
\end{proof}

\subsection{Accuracy}\label{sec:kmeansacc}
As in \cref{sec:crossacc}, the proof has two parts at every step $t$.
First, if the map of copy $j_0$ is good for $X_t$, then the optimal cost $\sum_i\opt^{1,2}_{\bar E_i}$ of its clusters is small (\cref{lem:kmonestep}).
Second, up to noise and a term that is the same for all copies, the certificate $H_j$ of every copy lies between the cost of its output and the optimal cost of its clusters (\cref{lem:certificate}).
As $H_{j^*}\le H_{j_0}$, the release $C_{j^*}$ inherits the bound of the first part.

\paragraph{The good event.}
Fix an oblivious stream in $\mathcal S$; given the maps, the mapped streams are oblivious streams in $\mathcal S$.
Copy $j$ applies $\varphi_j$ only to the positions of the stream, so the set $P_j$ of points it is applied to has at most $n$ points, and $\EProj(P_j;\Phi_j)$ holds with probability at least $1-\gamma_p=1-\gamma_1$ by \cref{lem:mapped}.
Unlike in \cref{sec:cross}, one good map per step suffices.
\begin{lemma}[Some projection is good]\label{lem:goodmaps}
For every oblivious stream in $\mathcal S$, with probability at least $1-\gamma/4$, at every step $t$ some copy $j$ satisfies $\EPart(X_t;\Phi_j)$.
\end{lemma}
\begin{proof}
At a fixed step $t$, the events $\EPart(X_t;\Phi_j)$ are independent over $j$, and each has probability at least $\frac78$ by \cref{lem:mmr} with $\gamma_\alpha=\frac18$, a valid choice for our $d'$.
So none of them holds with probability at most $8^{-r}\le\gamma/(4n)$, and a union bound over the $n$ steps proves the claim.
\end{proof}
We define our good event $\calE$ as the intersection of the events where
\begin{enumerate}
    \item For each copy $j \in [r]$:
    \begin{enumerate}
        \item $\calM_j$ meets the cost bound of \Cref{def:sobs}(3) at every step
        \item the sums $\hat{S} \in \R^d$ are $\serr{d}$-accurate, and the mapped sums $\hat{S}' \in \R^{d'}$ are $\serr{d'}$-accurate
        \item the counts $\hat{n}$ are $\serr{1}$-accurate
        \item $\varphi_j$ does not clip any point of $P_j$
    \end{enumerate}
    \item At every step, some copy satisfies the event of \Cref{lem:goodmaps}
\end{enumerate}
Each event under item 1 fails with probability at most $\gamma_1$, except the sums, which fail with probability at most $2\gamma_1$, and item 2 fails with probability at most $\gamma/4$, so $\calE$ fails with probability at most $5r\gamma_1+\gamma/4<\gamma$.
On $\calE$, every copy $j$ with $\EPart(X_t;\Phi_j)$ has a map that is good for $X_t$ (\cref{sec:proj}), so at every step the map of some copy is good for $X_t$.

\begin{proof}[Proof of accuracy in \Cref{thm:kmeans}]
Fix an oblivious stream in $\mathcal S$, and work on $\mathcal E$, which holds with probability at least $1-\gamma$.
Fix a step $t$, a copy $j_0$ whose map is good for $X_t$, and the released copy $j^*$.
The open groups of every copy partition $X_t$ into at most $N$ groups whose noisy counts and sums are within $\serr{1}$ and $\serr{d}$, and $H_j$ is the certificate of the partition $(L_i)_{i\in[k]}$ of copy $j$.
So \cref{lem:certificate} with $\nu_{\mathrm{cert}}=\serr{d}+\frac14\serr{1}$, for $j^*$ and for $j_0$, gives
\begin{align*}
    \cost^2_{X_t}(C_{j^*})&\le Q_{X_t}+H_{j^*}+N\nu_{\mathrm{cert}}\le Q_{X_t}+H_{j_0}+N\nu_{\mathrm{cert}}\\
    &\le\sum_{i\in[k]}\opt^{1,2}_{\bar E_i}+2N\nu_{\mathrm{cert}},
\end{align*}
where $\bar E_1,\dots,\bar E_k$ are the clusters of copy $j_0$.
Inserting \cref{lem:kmonestep} for $j_0$ gives the factor.
The remaining terms are at most $4\rho^2w(\psi+4N\serr{d'})+3N\serr{d}$, as
\begin{equation*}
    \frac{\rho^2}{1-\alpha}\le\frac43\rho^2,\quad w\Bigl(1+\frac1{\sqrt\Omega}\Bigr)+1\le3w,\quad w+1\le2w,\quad\nu_\mu\le6\serr{d'},\quad2\nu_{\mathrm{cert}}\le3\serr{d},
\end{equation*}
since $\alpha<\frac14$, $w,\Omega\ge1$ and $\serr{1}\le\serr{d'},\serr{d}$.
\end{proof}

\subsection{Time and space}
\begin{proof}[Proof of time and space in \Cref{thm:kmeans}]
The positions of the live items are stored once, in space $O(d)$ each.
Every copy stores its matrix, in space $O(dd')$, and the group and the mapped position of every live item, in space $O(d')$, updating the groups from the joins and leaves that $\mathcal M$ computes.
It maps every position in time $O(dd')$, which is amortized time $O(dd')$ per step, as a stream has at most $n$ items.
By \cref{lem:accurate}(c), as $d'\le d$, its three group-statistics mechanisms take time and space $O(Nd\log n)$ per step, plus $O(d)$ per join and leave of a group; as every item joins at most $q$ groups and leaves each at most once, there are at most $2nq$ of these.
The call of $\Anp$ takes time $\Tnp(N,k,d')$, the noisy means of the mapped groups time $O(Nd')$, finding $\sigma_j$ time $O(Nkd')$, and the noisy means of the clusters and the certificate time $O(Nd)$.
Unlike in \cref{alg:cross}, the copies do not evaluate each other's outputs.
\end{proof}
 \section{Main theorems}\label{sec:theorems}

Fix $z,w\ge1$ and a polynomial-time weighted $w$-approximation algorithm $\Anp$ as in \cref{sec:clustering}, with independent randomness at each call.
Resource bounds use the model of \cref{sec:cover-time-details}; the polynomials in the time and space bounds may depend on $\Anp$.
We first instantiate the stable bicriteria construction using pure DP.

\begin{proposition}
\label{prop:fully-dynamic-bicriteria-instantiated}
Let $n,k,d'\ge1$ be integers, $\xi\in(0,1]$, and $\eps_b,\gamma_b\in(0,1)$.
For fully-dynamic streams of at most $n$ updates in $\Ball_{d'}(0,1/2)$, there is an $\eps_b$-DP stable bicriteria clustering with simultaneous failure probability $\gamma_b$ and parameters
\[
N=O_{w,z,\xi}(kH^2),\quad q=O(H^2),\quad
\Omega\le1+\xi,\quad
\psi=\Otilde_{w,z,\xi}\left(\frac{kd'}{\eps_b}\right),
\qquad H=1+\lceil\log_2 n\rceil.
\]
Also, $N\le H(n+2)=n^{O(1)}$, as \cref{sec:cross} requires.
Privacy holds against adaptive adversaries, and accuracy holds for every oblivious stream.
For $K=O(z/\xi)$, expected amortized update time is $K^{d'}\poly_{w,z,\xi}(k,d',\log(n/\gamma_b))$; with at most $m$ live items, space is at most $m+1$ times this bound.
The suppressed logarithmic factors are in $nkd'/\gamma_b$.
\end{proposition}

\begin{proof}
Use \cref{thm:subset-robust-cover} with $\alpha_c=\xi/2$ and $\eta=\xi/(12c_z)$, where $c_z=2^{z-1}(1+2^{z-1}w)$.
Apply \cref{thm:deletion-only} and the pure-DP part of \cref{thm:fd}, with per-instance budgets $\eps_b/H$ and $\gamma_b/n$, using the Laplace statistics of \cref{sec:groups} and the budget allocation of \cref{thm:deletion-only}.
A common public size bound $n$ gives $V\le n+2$ by the cap on $V_{\max}$ in \cref{def:cover-alg} and $V=O_{w,z,\xi}(kH)$.
The cited theorems yield $N=HV$, $q\le H(H+1)/2$, and
\[
\Omega=\frac{1+2\xi/3}{1-\xi/6}\le1+\xi,
\qquad
\psi=\sum_{\ell<H}\Otilde_{w,z,\xi}\left(
\frac{kd'H(\ell+1)}{\eps_b}\right)
=\Otilde_{w,z,\xi}\left(\frac{kd'}{\eps_b}\right).
\]
At most $n$ instances start, giving failure probability at most $\gamma_b$.

For resources, a level-$\ell$ block has at most $2^\ell$ initial items and $\ell+1$ builds.
Thus the sum of the input sizes of cover calls is at most $n\sum_{\ell<H}(\ell+1)=O(nH^2)$.
Together with the $O(n)$ builds of \cref{rem:fd-time} and $O(nH)$ instance updates, summing \cref{thm:subset-robust-cover,thm:deletion-only} gives the time bound, also for every prefix.
For space, the active blocks partition the live items; reuse the $O_{z,\xi}(md'K^{d'})$ cover workspace and the polynomial workspace of non-private calls, retaining only active instances and live items.
\end{proof}

\begin{theorem}
\label{thm:fully-dynamic-clustering-main}
Let $n,k,d\ge1$ be integers, $\eps,\gamma\in(0,1)$, $\delta\in[0,1/2)$, and $\alpha\in(0,1]$.
There is an $(\eps,\delta)$-DP fully-dynamic algorithm releasing at most $k$ centers $C_t\subseteq U=\Ball_d(0,1/2)$ after each of at most $n$ updates.
Privacy holds for item-level neighbors against adaptive adversaries.
For every oblivious stream, with probability at least $1-\gamma$, simultaneously for all $t$,
\[
\cost_{X_t}^z(C_t)
\le (1+\alpha)a_z\opt_{X_t}^{k,z}+B,
\qquad
a_z=\begin{cases}4w+1,&z=2,\\2^{3z-1}(1+w),&z\ne2,\end{cases}
\]
so $a_1=4w+4$, and
\[
B=\begin{cases}
\displaystyle\Otilde_{w,z,\alpha}\left(
\frac{k\sqrt{d\log(1/\delta)}}{\eps}\right),&\delta>0,\\[4pt]
\displaystyle\Otilde_{w,z,\alpha}\left(
\frac{kd}{\eps}\right),&\delta=0.
\end{cases}
\]
The suppressed factors are polylogarithmic in $nkd/\gamma$.
Expected amortized update time is $\poly_{w,z,\alpha}(k,d,\log(n/\gamma))$; with at most $m$ live items, space is $(m+1)$ times such a polynomial.
\end{theorem}

\begin{proof}
Apply \cref{thm:cross} for $z\ne2$ and \cref{thm:kmeans} for $z=2$, using \cref{prop:fully-dynamic-bicriteria-instantiated} with $\xi=\alpha/4$.
Set the projection distortion to $a=\alpha/32$ (the parameter called $\alpha$ there), $\theta=\alpha/(8z)$, and
\[
d'=\left\lceil C_{\mathrm{MMR}}z^4a^{-2}
\ln(2^{11}k/a)\right\rceil=O_{z,\alpha}(\log(k)).
\]
Pad to dimension $\bar d=\max\{d,d'\}$ when necessary; projecting the output back preserves privacy and cannot increase cost.
Take $r,\gamma_p,\rho$ as prescribed in the corresponding theorem, with $\gamma_b=\gamma/(10r)$ and component budgets $\eps_b=\eps/(sr)$, $\delta_b=\delta/(sr)$, where $s=3$ for $z\ne2$ and $s=4$ for $z=2$.
Use Gaussian group-statistics mechanisms for $\delta>0$ and Laplace statistics (\cref{sec:groups}) for $\delta=0$, each with failure probability $\gamma_b$.
The cited composition and good-event arguments give the claimed privacy and success probability; the accuracy proofs use the statistics only through their error bounds $\serr{D}$ (\cref{cor:queries}), so they apply to both choices of noise.

Writing $\chi=(1+a)/(1-a)$, we have $\Omega,\chi^2,(1+\theta)^{z-1}\le1+\alpha/4$ and $(1+\alpha/4)^3\le1+\alpha$.
For $k$-means, also $w(1+\sqrt\Omega)^2+\Omega\le(4w+1)\Omega$.
Substitution into \cref{thm:cross}(b) and \cref{thm:kmeans}(b) gives the stated multiplicative factors.

The proposition gives $N=\Otilde(k)$ and $\psi=\Otilde(kd'/\eps)$, while $\rho^z=\polylog_{z,\alpha}(nk/\gamma)$.
\cref{cor:queries} gives group-statistic errors $\serr{D}=\Otilde(\sqrt{D\log(1/\delta)}/\eps)$ for $\delta>0$ and $\serr{D}=\Otilde(D/\eps)$ for $\delta=0$, in dimension $D$.
Consequently, the additive bounds in both theorems are
\[
\begin{cases}
\Otilde_{w,z,\alpha}\left(
k(d'+\sqrt{\bar d\log(1/\delta)})/\eps\right),&\delta>0,\\
\Otilde_{w,z,\alpha}\left(k(d'+\bar d)/\eps\right),&\delta=0,
\end{cases}
\]
which simplify to the claimed bounds.
Here $\ln(1/\delta_b)=\ln(1/\delta)+\ln(sr)$, so no additional privacy logarithms are suppressed.
Finally, the resource bounds follow from \cref{prop:fully-dynamic-bicriteria-instantiated} and \cref{thm:cross}(c) and \cref{thm:kmeans}(c), since $K^{d'}=(2k)^{O_{z,\alpha}(1)}$ and $r=O(\log(n/\gamma))$.
\end{proof}

Taking $\gamma=n^{-c}$ for fixed $c>0$ and $n\ge2$ gives \cref{thm:main}.
If exactly $k$ centers are required, pad with points from a fixed public sequence, skipping existing centers; this is postprocessing and cannot increase cost.
 \section{Related work}\label{sec:related}

\paragraph{Private clustering in the batch setting.}
Private clustering has a long line of work~\cite{blum2005practical,GuptaLMRT10,NissimSV16,feldman2017coresets,BalcanDLMZ17,NissimS18,huang2018optimal,Stemmer20,GhaziKM20,NguyenCX21,TourHS24}.
Polynomial-time algorithms with small additive error first compute a small set of candidate centers, for example by repeatedly locating a dense ball of points in the input and removing the points near it~\cite{NissimSV16,feldman2017coresets,NissimS18,GhaziKM20}, or by greedy maximum coverage with the exponential mechanism~\cite{DBLP:conf/aaai/JonesNN21,NguyenCX21}, and then cluster a private summary of the data.
Our subset-robust covers build on the latter.
Assuming the existence of one-way functions, polynomial-time private coresets for $k$-means in $d$-dimensional space cannot have multiplicative approximation better than $1+\Theta(1/d^2)$~\cite{ghazi26coreset}.

\paragraph{Privacy under continual observation.}
Continual observation was introduced by \citet{DworkNPR10} and \citet{ChanSS11}, with the first canonical problem being that of maintaining sums over bit streams, so-called \emph{continual counting}.
Continual counting is by now well understood~\cite{HenzingerUU23,AnderssonP23,DvijothamMP0T24,BairaktariDL26} with the precise polylogarithmic error for some problem variants known down to the leading constant.
\citet{Jain23} show that there exist problems which require polynomially greater additive error under continual observation compared to the batch setting, specifically: releasing the largest value of a set of sums or its index.
Clustering can be viewed as a selection problem over all sets of $k$ centers, but with a constant-factor multiplicative approximation our additive error is only larger by a polylogarithmic factor compared to the batch setting.
In related work, \citet{AamandCS26} circumvent the polynomial additive error lower bound of \citet{JainKRSS23} for counting distinct elements in fully-dynamic streams by allowing a larger multiplicative error.
Our private algorithms require feeding the output of some continual mechanisms to others, and running several such instances concurrently; for the privacy analysis we rely on the composition results of \citet{HSV24}, which extend those of~\cite{VadhanZ23,Lyu22}.

\paragraph{Non-private streaming, dynamic and consistent clustering.}
Clustering on insertion-only streams goes back to~\cite{GuhaMMO00,CharikarOP03,HarPeledM04}.
With deletions, streams of points from a finite grid in $\R^d$ admit small-space coresets~\cite{FrahlingS05,BravermanFLSY17}, but linear space is necessary for algorithms that choose centers among the input points against adaptive adversaries~\cite{HenzingerK20}.
In general metric spaces, fully-dynamic algorithms maintain constant-factor approximations for $k$-median and $k$-means with amortized update time $\tilde{O}(k)$~\cite{BhattacharyaCF25}.
\emph{Consistent} clustering asks that the centers change little over time~\cite{LattanziV17,FichtenbergerLN21,GuoKLX21,ChanJWZ25}, and \citet{CDGK26} design a private algorithm for insertion-only streams that changes its output centers $\tilde{O}(k)$ times.
In the fully-dynamic case, the total number of center changes has to grow linearly in the length of worst-case streams, even without privacy, and such algorithms instead bound the number of changes per update~\cite{CohenAddadHPSS19,LackiHGJR24,BhattacharyaCF25}.
Our algorithms do assign every item to a group that changes rarely, but this stability is internal and does not constrain the released centers. \end{document}